\documentclass[fleqn,usenatbib]{mnras}

\usepackage[switch]{lineno}
\newcommand*\patchAmsMathEnvironmentForLineno[1]{%
  \expandafter\let\csname old#1\expandafter\endcsname\csname #1\endcsname
  \expandafter\let\csname oldend#1\expandafter\endcsname\csname end#1\endcsname
  \renewenvironment{#1}%
    {\linenomath\csname old#1\endcsname}%
    {\csname oldend#1\endcsname\endlinenomath}}%
\newcommand*\patchBothAmsMathEnvironmentsForLineno[1]{%
  \patchAmsMathEnvironmentForLineno{#1}%
  \patchAmsMathEnvironmentForLineno{#1*}}%
\AtBeginDocument{%
  \patchBothAmsMathEnvironmentsForLineno{equation}%
  \patchBothAmsMathEnvironmentsForLineno{align}%
  \patchBothAmsMathEnvironmentsForLineno{flalign}%
  \patchBothAmsMathEnvironmentsForLineno{alignat}%
  \patchBothAmsMathEnvironmentsForLineno{gather}%
  \patchBothAmsMathEnvironmentsForLineno{multline}}
  
\usepackage{newtxtext,newtxmath}
\usepackage{tablefootnote}
\usepackage[T1]{fontenc}

\DeclareRobustCommand{\VAN}[3]{#2}
\let\VANthebibliography\thebibliography
\def\thebibliography{\DeclareRobustCommand{\VAN}[3]{##3}\VANthebibliography}

\usepackage{graphicx}

\usepackage{lipsum}
\usepackage{subcaption}          
\usepackage{lscape}              
\usepackage{placeins}           
                               
\usepackage{xspace}

\newcommand{\betapic}{\textsc{$\beta$} Pictoris\xspace}
\newcommand{\bpic}{\textsc{$\beta$} Pic\xspace}
\newcommand{\kmin}{$k_{\rm{min}}$\xspace}
\newcommand{\kmax}{$k_{\rm{max}}$\xspace}
\newcommand{\alfa}{$\alpha$\xspace}

\newcommand{\MassBnohip}{$12.6^{+3.2}_{-2.1}$~M$_{\rm{Jup}}$\xspace} 
\newcommand{\MassBhip}{$12.69^{+0.56}_{-0.57}$~M$_{\rm{Jup}}$\xspace} 
\newcommand{\MassBRV}{$12.59^{+0.53}_{-0.51}$~M$_{\rm{Jup}}$\xspace}

\newcommand{\MassChip}
{$8.34^{+0.68}_{-0.68}$~M$_{\rm{Jup}}$\xspace} 

\newcommand{\MassCRV}{$8.45^{+0.58}_{-0.5}$~M$_{\rm{Jup}}$\xspace} 

\newcommand{\periodBhip}{$8605^{+67}_{-65}$~days\xspace} 
\newcommand{\periodBRV}{$8629^{+65}_{-65}$~days\xspace}  

\newcommand{\eccentricityBhip}{$0.1019^{+0.0039}_{-0.0034}$\xspace} 
\newcommand{\eccentricityBRV}{$0.1032^{+0.0038}_{-0.0036}$\xspace} 

\newcommand{\periodChip}{$1237.5^{+9.5}_{-8.0}$~days\xspace}

\newcommand{\periodCRV}{$1234.1^{+7.5}_{-7.3}$~days\xspace}

\newcommand{\eccentricityChip}{$0.469^{+0.072}_{-0.075}$\xspace}

\newcommand{\eccentricityCRV}{$0.450^{+0.055}_{-0.061}$\xspace}

\newcommand{\MassStarRV}{$1.76^{+0.02}_{-0.02}$~M$_\odot$\xspace}

\title[Astrometry of \betapic]{Gaia time-series astrometry of the Beta Pictoris system}

\author[Jaworska et al.]{
Klaudia P. Jaworska,$^{1}$\thanks{E-mail: klaudia.jaworska@fysik.lu.se}
H. Jens Hoeijmakers,$^{1}$\thanks{E-mail: jens.hoeijmakers@fysik.lu.se}
David Hobbs,$^{1}$
Philipp Siebold,$^{1,2}$
Adrien Simonnin,$^{1}$
\newauthor Aline Novais,$^{1}$
Brian Thorsbro$^{1,3}$
and Anders Johansen$^{1,4}$
\\
$^{1}$Lund Observatory, Division of Astrophysics, Department of Physics, Lund University, Box 118, 221 00 Lund, Sweden\\
$^{2}$Universität Bonn, Argelander-Institut für Astronomie, Auf dem Hügel 71, 53121 Bonn, Germany\\
$^{3}$Universit\'{e} C\^{o}te d'Azur, Observatoire de la C\^{o}te d'Azur, Laboratoire Lagrange, CNRS, Blvd de l'Observatoire, 06304 Nice, France \\
$^{4}$Center for Star and Planet Formation, Globe Institute, University of Copenhagen, Øster
Voldgade 5-7, 1350 Copenhagen, Denmark
}

\date{Accepted XXX. Received YYY; in original form ZZZ}

\pubyear{\the\year{}}

\begin{document}

\label{firstpage}
\pagerange{\pageref{firstpage}--\pageref{lastpage}}
\maketitle

\begin{abstract}
Gaia Data Release 4 enables the detection of nearby exoplanets through their stars' reflex motion with unprecedented precision and on an unprecedented scale. We have analyzed Gaia's newly released time-series astrometry of the \betapic system in combination with previously obtained high-contrast imaging, radial velocity observations and Hipparcos astrometry to refine the orbital parameters of the inner two giant exoplanets b and c, and to obtain dynamical mass measurements of the planets and the host star. To measure the stellar radial velocities, we implemented a Fourier interspectrum method previously developed for fast-rotators and early-type stars, as well as a Gaussian Process method to correct the time-series from the effect of the stars' $\delta$~Scuti pulsations. We evaluate the effects of including Hipparcos astrometry as well as systematic uncertainties resulting from parameter choices inherent to the RV fitting method and the Hipparcos-Gaia calibration. We find that the inclusion of Hipparcos data meaningfully narrows the uncertainty on the mass of planet b. We find a mass of \MassBRV and conclude that there is substantial probability that \bpic b exceeds the deuterium-burning limit. We find an eccentricity of \eccentricityCRV for \bpic c, marginally higher than previously reported with implications for the dynamical evolution of exocomets. Fitting the recently discovered planet d as a third companion gives a first dynamical estimate of its mass, $1.7^{+0.9} _{-0.6}$~M$_{\text{Jup}}$, while changing the inferred mass of \bpic b by less than 0.2 M$_{\text{Jup}}$. This detection is marginally significant and reliant on the extended baseline offered by Hipparcos. Our results demonstrate that giant planet formation processes around A-type stars can produce objects with masses at or above the deuterium-burning limit.
\end{abstract}


\section{Introduction}

With Gaia Data Release 3 (DR3), it has been proven that Gaia is capable of detecting a star's sky-projected orbital motion induced by giant planet companions \citep{DR3}, leading to the discovery of previously unknown planetary mass objects Gaia-3b \citep{Sozzetti2023,Fitzmaurice2026} and Gaia-4b \citep{Stefansson2025}. Whereas the DR3 dataproducts allowed the detection of exoplanets through published best-fit orbital solutions and the magnitude of the residual astrometric noise, DR4 allows the community to directly investigate Gaia's time-series astrometry in detail, making it possible to constrain the properties of planets in multi-planet systems in combination with other types of observations. Importantly, the joining of astrometric observations that detect the sky-plane motion of a star with the variation of the star's velocity in the radial direction (radial velocity, RV), provide much stronger constraints on the planet's orbital elements \citep[e.g.][]{Winn2022}. For planets previously discovered with the RV method, the astrometric motion resolves the unknown inclination angle, lifting the $m \sin i$ degeneracy that is inherent to radial velocity measurements of non-transiting exoplanet systems \citep[achieved for the first time for an exoplanet mass determination by][]{Benedict2002}.\\

Although this combination of observables is powerful, measuring the exoplanet mass using the stellar reflex motion requires an assumption on the mass of the star, because both RV and astrometry measure components of the same orbital motion \citep{Andrews2019}. Including the relative astrometric position of the planet as obtained via high-contrast imaging (HCI) constrains the true orbital separation of the planet, allowing Kepler's third law to be solved and yielding a dynamical mass measurement of the host star and with it, the planets \citep{Brandt2019,Rickmann2022}. This combination of observables is a well-established technique in binary-star astronomy where both companions can be resolved and where the astrometric signals are typically orders of magnitude larger than for exoplanets \citep{Strand1951,Morbey1975,Irwin1992}.\\

The star \betapic (\bpic) is bright \citep[V$_{\text{mag}} = 3.86$,][]{Ducati2002}, of type A6V \citep{Gray2006} and located just $19.50 \pm 0.022$~pc away \citep{GaiaCollaboration2026}. The system has been the target of intensive observational study ever since the detection of its edge-on oriented circumstellar debris disk through its infra-red excess, observed by the Infrared Astronomy Satellite (IRAS) \citep{Aumann1985}. The disk was later also directly imaged \citep{SmithandTerrile1984}. Through the warped structure of the circumstellar disk of \bpic \citep{Burrows1995}, the presence of at least one giant planet in the system was predicted \citep{Mouillet1997} a decade before the discovery of \bpic b.\\  

The planet \bpic b was discovered through HCI with the NACO instrument at the Very Large Telescope  \citep{Lagrange2009, Lagrange2010} and its mass and orbital parameters have since been constrained by joint analyses of RV's and direct imaging \citep{Lagrange2019, Nielsen2020, Lagrange2020,  Vandal2020,Nowak2020,Gravity2020, Brandt2021,Lacour2021, Feng2022}. It is a long-period giant planet, however its mass has not been consistently determined. The before-mentioned studies find mass estimates ranging from $\sim 8$ M$_\text{Jup}$, to as big as $\sim 12$ M$_\text{Jup}$. The measured planetary mass varies depending on what approach is used, for example \cite{Lagrange2020} find that different priors used for the Bayesian inference of the Keplerian orbit result in different mass estimates for this planet. \cite{Feng2022} note a large difference in the estimated planetary mass, depending on what approach is used to determine the stellar mass.\\

In addition to \bpic b, RV monitoring revealed the presence of a second giant planet in the system, \bpic c \citep{Lagrange2019}. It was rapidly followed up using interferometric imaging \citep{Nowak2020} and planet c was found to have an eccentric orbit ($e=0.37 \pm 0.12$) with a semi-major axis of $2.72 \pm 0.02$~AU and a period of $1246 \pm 13$~days ($3.448 \pm 0.038)$~years \citep{Nowak2020}. The mass of \bpic c has consistently been measured to lie around $\sim 9$~M$_\text{Jup}$, even though there still is a spread in the measured values. \\ 

Time-series astrometry was first used to constrain the orbital parameters of \bpic b by \citet{Snellen2018}, who used Hipparcos measurements to constrain the curvature of the star's reflex motion in combination with the proper motion constrained by the long-time baseline between Hipparcos and Gaia DR2, leading to an estimated orbital period of  >22.2~years and a mass of $11 \pm 2$~M$_{\text{Jup}}$. Later studies have used Gaia astrometry to refine these parameters \citep[e.g.][]{Feng2022}.\\

A third planet was recently discovered exterior to \bpic b using VLT/ERIS, VLT/SPHERE \citep{Sutlieff2026} as well as JWST/NIRSpec \citep{Gibbs2026}. Its lower temperature suggests that it is likely significantly less massive than planets b and c, but the planet as well as its orbital parameters remain poorly constrained. Due to its large orbital separation, it may induce significant astrometric reflex motion in the host star, but the long orbital period estimated as $91^{+18}_{-27}$~years \citep{Sutlieff2026} causes Gaia DR4 time-series astrometry to remain largely insensitive to its gravitational influence.\\

Additionally to the three giant planets discovered in the system, spectroscopic observations of \bpic have revealed the presence of Doppler-shifted, stochastically time-variable absorption features, attributed to exocomets \citep{Ferlet1987}. They have most commonly been observed in the calcium two K and H doublet \citep{Kiefer2014}, but have also been detected in other elements such as iron \citep{Kondo1985, Lagrange1987, Vidal-Madjar2017}, aluminum \citep{Deleuil1993A}, carbon \citep{Deleuil1993A, Roberge2000, Vrignaud2026} and sodium \citep{Hoeijmakers2025} among other species. Since their discovery, thousands of spectroscopic exocomet observations have been obtained revealing two distinct exocomet populations, characterized by among other factors their absorption depth and observed RV distributions (Doppler-shift) \citep{Kiefer2014}. Exocomet transits have additionally been observed photometrically \citep{Zieba2029}. Recent studies have performed dynamical simulations to try to better understand possible origins and creation mechanisms of these bodies \citep{Rodet2024, Beust2024, Jaworska2026, Torres2026}, finding that the planets are responsible for scattering planetesimals toward the star. These simulations rely on estimates of the masses and orbital parameters of the planets as well as the mass of the star. Thus, constraining these parameters using Gaia astrometry has a potential impact on our understanding of the exocomet phenomenon.\\ 

Measurements of the stellar RV due to the reflex motion induced by the planets are hindered by the star's high equatorial rotation velocity of $v \sin i \approx 124$ km/s as well as $\delta$ Scuti pulsations that distort the disk-integrated photospheric line shape on timescales of $\lesssim 1$ hour \citep{Koen2003}. In this work, we derive a new RV time-series spanning over two decades of observations with the HARPS spectrograph, extracting RV measurements following methods previously established by \citet{Lagrange2019}. In Section \ref{sec:methods} we proceed to describe our analysis methods of the Gaia time-series astrometry (\ref{sec:astrometrymethods}), measuring radial velocities from the HARPS spectra including pulsation correction (\ref{sec:rvmethods} as well as Appendices \ref{app:interspectrum} and \ref{app:GP}), the statistical inference method (\ref{sec:fitting}) and the derivation of astrometric masses (\ref{sec:meth_astrometric_mass}). In Section \ref{sec:results}, we compare the posterior parameter distributions for various cases of including or excluding Hipparcos astrometry and the RV time-series, and we evaluate the systematic effects of assumptions on parameters associated with the RV extraction method, which can cause offsets at the level of $\sim50$ m/s \citep{Lagrange2019}. Throughout our analysis, we make extensive use of \verb|Numpy| \citep{harris2020}, \verb|Astropy| \citep{astropy2013,astropy2018,astropy2022} and \verb|Scipy| \citep{Virtanen2020}.\\

\section{Methods}\label{sec:methods}

\begin{figure}
	\includegraphics[width=0.95\columnwidth]{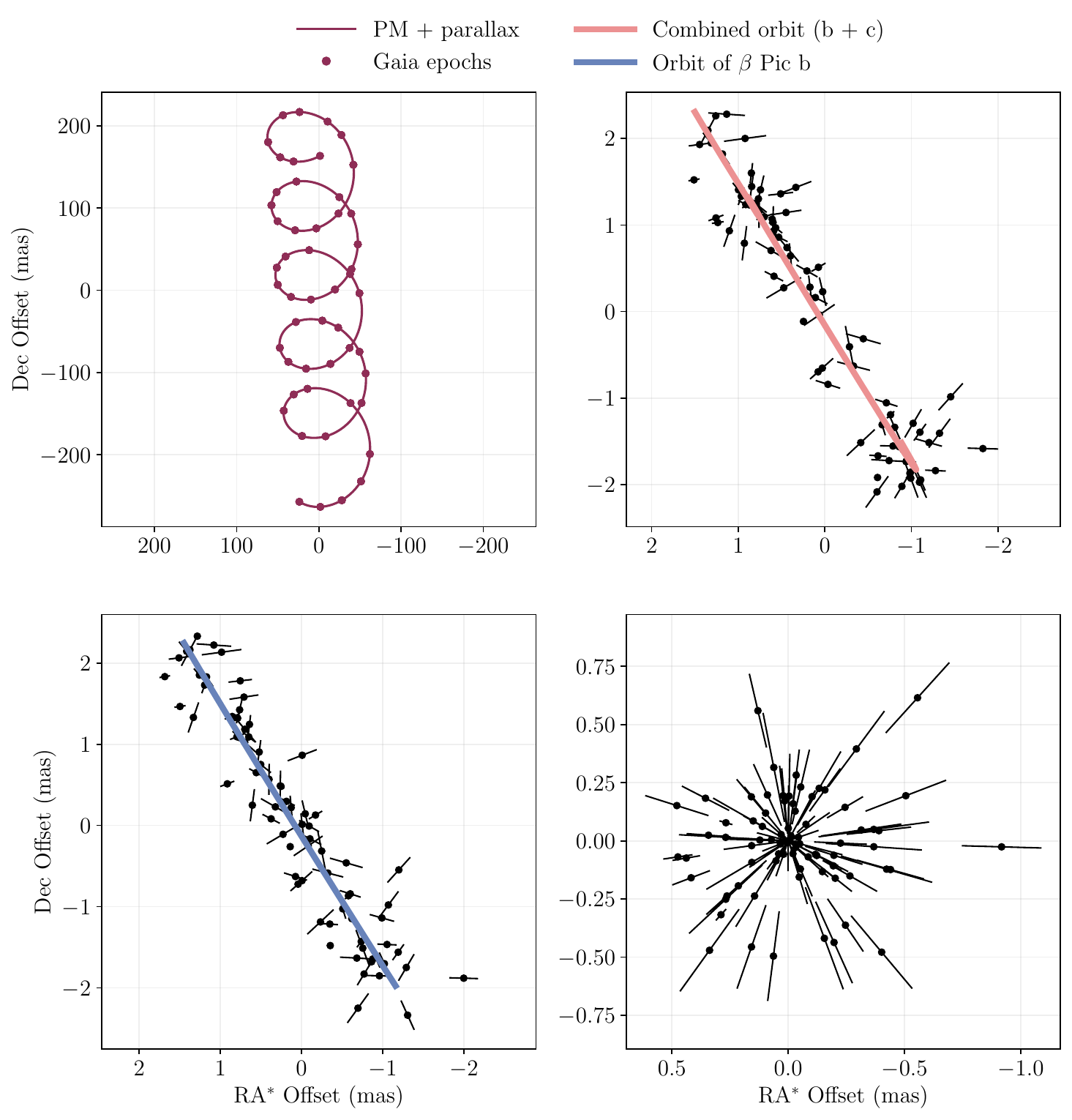}
    \caption{The Gaia DR4 astrometric motion of \betapic in sky-plane coordinates, shown in four stages. \textbf{Top-left panel:} The modeled proper motion and parallax of the \bpic star. The model shown is the posterior median. \textbf{Top-right panel:} The residual astrometric positions after subtraction of the modeled proper motion and parallax motion. An orbital model with the contributions of the two planets (b and c) is shown in pink. \textbf{Bottom-left panel:} The residual astrometric positions after further subtraction of the modeled orbital motion of \bpic c, a model of the motion of \bpic b is shown in blue. \textbf{Bottom-right panel:} The residual astrometric positions after additional subtraction of the modeled orbital motion of \bpic~b. }
    \label{fig:meth_Gaia_data}
\end{figure}

\subsection{Astrometric time-series}\label{sec:astrometrymethods}
The astrometric precision of Gaia deteriorates for stars brighter than Gaia's designed magnitude limit G $\leq 5.7$ mag \citep{Gaia2016} due to limitations in instrumental calibration \citep{Lindegren2018,Kiefer2021}. With a G-magnitude of $\sim 3.82$ mag \citep{GaiaCollaboration2023}, \betapic is near the bright limit where Gaia provides reliable astrometry, resulting in significantly increased astrometric uncertainty compared to fainter stars. Despite the stars' brightness, \cite{Sahlmann2026} were able to use the DR4 time-series astrometric signal to recover the orbit of \bpic c, proving that DR4 data is sensitive to the reflex motion of \betapic as well as planetary companions of similarly bright stars.\\

We downloaded the data from the Gaia archive \citep{Gaia2016, GaiaCollaboration2026} using the DR4 ID 4792774797545800832, corresponding to \betapic. Gaia measures one-dimensional along-scan angles $\psi_i$ for each transit epoch $i$. These can be translated into sky-positions, offsets in right ascension (RA) and declination (Dec) by using two components, the along scan (AL) and across scan (AC) components of the stellar displacement. The AL component can be written in terms of sky-coordinates as:
\begin{align}
    \text{AL}_i = \Delta \text{RA}_i^{*} \sin{\psi_i} + \Delta \text{Dec}_i \cos{\psi_i}, 
\end{align}
where $\text{RA}_i^{*} = \text{RA}_i \cdot \cos{\text{Dec}_i}$. The photocentre displacement is $\textbf{p}(t) = (\text{RA}_i^{*}, \text{Dec}_i)$ \citep{Hobbs2026}. In contrast to AL, the perpendicular AC component is not determined from Gaia measurements alone, and can only be determined after a model for the orbital motion of the companion is established. The two-dimensional motion of the star in the sky is resolved because each source is observed with a variety of scan angles over the duration of the mission. Figure \ref{fig:meth_Gaia_data} shows the modeled motion of \bpic due to the proper motion and parallax in the top-left panel. The top-right panel shows the residual astrometric positions in sky coordinates after removal of the single star model (PM and parallax) revealing the astrometric signal of both planets, while the bottom-left panel shows the signal of \bpic b only. Note that the astrometric signal of \bpic b looks similar to the signal obtained from both planets b and c because the astrometric signal caused by planet c is overlapping with the signal from planet b, as a consequence of this system's edge-on geometry. The curvature caused by \bpic c is discernible in the bottom right edge of the combined signal in the top-right panel of Figure \ref{fig:meth_Gaia_data}. The bottom-right panel of this figure shows the residual signal after subtraction of the single-star signal as well as the two planets. \\

We analyzed the Gaia astrometric time-series data jointly with stellar radial velocities, HCI astrometric measurements of \bpic c and b as well as Hipparcos astrometry (see below). The RVs were obtained from two decades of HARPS observations as described in section \ref{sec:rvmethods}. The relative HCI astrometric measurements were sourced from \cite{Nielsen2020} (their Table 1) and \cite{Lacour2021} (their Table 1). The analysis was performed using the \verb|ExoPlanetLab| package for Bayesian inference of Keplerian orbits developed specifically for the purpose of analyzing Gaia astrometric time-series \citep{Hobbs2026}. Details regarding the fitting parameters are provided in section \ref{sec:fitting}. To test for the effect of \bpic d, we also fit it as a third companion, with six relative astrometric measurements  \citep[see Table 1 of ][]{Sutlieff2026}. We do not use the two JWST/NIRSpec positions of \citet{Gibbs2026} whose position angle differs by 2.7$\sigma$ from the contemporaneous VLT/ERIS measurement.\\

We downloaded the Hipparcos intermediate astrometric data (IAD) from the 2007 re-reduction \citep{vanLeeuwen2007} from the ESA archive Hipparcos-2 Catalog using the Hipparcos-2 Java tool\footnote{\url{https://www.cosmos.esa.int/web/hipparcos/interactive-data-access}}. Including Hipparcos IAD vastly extends the available baseline of the astrometric measurements from 5.5 years to 26.25 years, providing a better constraint on the proper motion. However, there are systematic differences between the astrometric solutions of Gaia and Hipparcos, and for DR4 these have not yet been calibrated as they have been previously for DR3 \citep{Brandt2021b,Brandt2023}. \verb|ExoPlanetLab| drops rejected records, undoes the per-star rescaling of the uncertainties applied in the catalog \citep{Nielsen2020}, and removes satellite orbits affected by duplicated records. Adding the catalog solution back to the residuals gives the measured along-scan positions which are modeled with the same position, parallax and proper motion as the Gaia DR4 data, propagated from J2017.5 to J1991.25. The reflex orbits of both planets are also included. The residuals follow their own Student-t distribution, with the error scale and degrees of freedom fitted as free parameters in order to account for unmodeled systematics. Since the Hipparcos frame is aligned with the ICRS only to 0.6 mas at J1991.25 and 0.25 mas/year in spin per axis \citep{Kovalevsky1997}, we fit a position offset and a spin for each axis with Gaussian priors of these widths, and marginalize over them.\\

\subsection{Radial velocity time-series}\label{sec:rvmethods}

\subsubsection{HARPS observations of \bpic}
The ESO raw data archive contains a total of 9358 science exposures associated with \betapic obtained with HARPS, spanning from October 28, 2003 to October 11, 2025. The vast majority of these spectra were analyzed by \citet{Lagrange2020}, but they did not include data prior to 2008 that was obtained more sparsely. Additionally, 225 spectra have been newly taken in 2024 and 2025. Combining the spectra from before 2008 and after 2020 provides significant additional time-support for the radial velocity baseline, spanning a full additional orbit of \bpic c and a quarter of the orbit of \bpic b since the work of \citet{Lagrange2020}. We therefore decided to carry out a new, independent analysis of the spectra in the HARPS archive.\\

The HARPS DRS produces radial velocity measurements via cross-correlation with binary masks \citep{Baranne1996,Pepe2002}, but this method is not reliable in the case of fast-rotating early type stars such as \betapic. \citet{Lagrange2019}, \citet{Lagrange2020} and \citet{Lagrange2012} before, have relied on a methodology based on template matching in Fourier space formalized by \citet{CHELLO} and implemented in a proprietary code by \citet{Galland2005}. To our knowledge, this method has not been independently reproduced for the observations of \betapic.\\

Besides the high rotation velocity, \betapic exhibits $\delta$ Scuti \citep{Koen2003} that alter the disk-integrated line-shape on short timescales, biasing radial velocity measurements by hundreds of m/s. \citet{Lagrange2019} modeled this variability as a superposition of sinusoidal oscillations. They grouped individual HARPS measurements into observing sequences, fitting each group independently with a series of sinusoidal components and a constant velocity offset representing the stars' reflex velocity. They required continuous observations for 1.5 to 2 hours to cover several pulsation maxima, and grouped all observations that were separated by no more than 8 days. In this way, they defined 28 observing epochs at which the stars' radial velocity could be measured. This methodology was adapted by \citet{Vandal2020}, who obtained the radial velocity measurements from \citet{Lagrange2019}, and implemented a Gaussian Process (GP) method that allowed them to add eight additional groups of spectra taken between 2003 and 2008. The near-simultaneous work by \citet{Lagrange2020} incorporated over 1900 additional HARPS measurements grouped in four additional epochs, but they could not include the pre-2008 groups as their work pre-dated that of \citet{Vandal2020}. In 2024 and 2025, 225 new spectra were observed with HARPS, which, to our knowledge have not been analyzed together with the previous dataset. We therefore chose to also reproduce the GP method \citet{Vandal2020} to be able to extend the radial velocity curve from 2003 to 2025 covering approximately a complete orbit of \bpic b.\\

We downloaded the reduced data products associated with the raw data from the ESO raw data archive, including the extracted echelle orders (E2DS) as well as the one-dimensional spectra produced from the merger of the individual, blaze-corrected orders\footnote{Based on observations collected at the European Southern Observatory under ESO programmes  60.A-9036(A), 072.C-0636(A), 072.C-0636(B), 075.C-0234(A), 075.C-0234(B), 076.C-0073(A), 076.C-0279(A), 078.C-0209(A), 078.C-0209(B), 079.C-0170(A), 080.C-0032(A), 080.C-0032(B), 080.C-0664(A), 080.C-0712(A), 081.C-0034(B), 082.C-0308(A), 082.C-0412(A), 084.C-1039(A), 089.C-0739(A), 091.C-0456, 094.C-0946(A), 098.C-0739(A), 099.C-0205(A), 099.C-0599(A), 0100.C-0487(A), 0102.C-0584(A), 0103.C-0206(A), 0104.C-0418(A), 0104.C-0418(C), 112.25P3.001, 112.26ZF.001, 115.282N.002, 115.282N.003, 115.282N.004, 184.C-0815(C), 184.C-0815(E), 184.C-0815(F), 192.C-0224, 192.C-0224(B), 192.C-0224(C), 192.C-0224(G), obtained from the ESO Science Archive Facility with DOI: \url{https://doi.eso.org/10.18727/archive/33.}}. Of this sample, we rejected 203 spectra that were of particularly poor quality or that were incorrectly associated with the \betapic system in the archive. All spectra obtained before the June 2015 fiber link upgrade \citep{LoCurto2015} were provided reduced with version 3.5 of the Data Reduction Software (DRS), while all data obtained after were provided reduced with version 3.8. The Fibre link upgrade is known to not to bias the radial velocities by more than 10 -- 20 m/s \citep{Lagrange2019}. All spectra were Doppler shifted to the barycentric rest-frame by removing the known barycentric radial velocity (BERV) at the time of each observation. Telluric correction was not applied, because we disregard telluric-contaminated echelle orders later in the analysis.\\

\subsubsection{The Fourier interspectrum method}
\citet{Lagrange2012}, \citet{Lagrange2019} and \citet{Lagrange2020} measured the radial velocities of \betapic using a proprietary code based on the Fourier interspectrum method \citep{CHELLO}. This method works by obtaining a template spectrum of the target star by averaging the spectra of the spectral time-series, correlating this template with the individual exposures of the time-series in Fourier space, rejecting Fourier modes associated with spectral feature scales that are smaller or larger than the spectral features of the star that carry the relevant RV information \citep{Lagrange2019}, and minimizing the complex phase-delay between the retained modes of the target exposure and the template to find the best-matching radial velocity, as per the Fourier shift theorem \citep{CHELLO}.\\

A detailed explanation of our reconstruction of this method is provided in Appendix \ref{app:interspectrum}, which largely follows the theory and practice established by \citet{CHELLO}, \citet{Galland2005} and \citet{Lagrange2019}. In summary, we blaze and continuum corrected the spectra making use of the one-dimensional stitched spectra that are also provided in the reduced data archive, and constructed a template from all spectra that were taken without the simultaneous wavelength calibration light source on fibre B, as we found that those may cause cross-order contamination that could affect the inferred radial velocities. To establish RV uncertainties, we calibrated the interspectrum method using a Monte Carlo simulation, mapping the scatter in the recovered RV's onto the noise scale in an empirical noise model of the data. Like \citet{Galland2005}, we reject Fourier modes at large and small feature scales parameterized by cutoff parameters \kmin and \kmax, but we also implemented an apodizing Tukey window to avoid spectral leakage due to discontinuities at the order edges. This introduces an additional free parameter \alfa that controls the window width. We investigated appropriate settings of the Fourier interspectrum parameters via comparisons of the recovered pulsations, SNR realisations and injection-recovery tests in Appendix \ref{app:interspectrum}. We chose to retain \kmin = 200 km/s, \kmax = 750 km/s and \alfa = 0.5 as default parameters in this work, and we found that this parameter combination results in RV measurements that closely match those shown in \citet{Vandal2020} (see below). However, we also quantify how variations of these parameters affect the recovered RVs and the joint fits in Section \ref{sec:results} and Appendix \ref{app:fourierparametersweeps}.\\

\begin{figure}
	\includegraphics[width=\columnwidth]{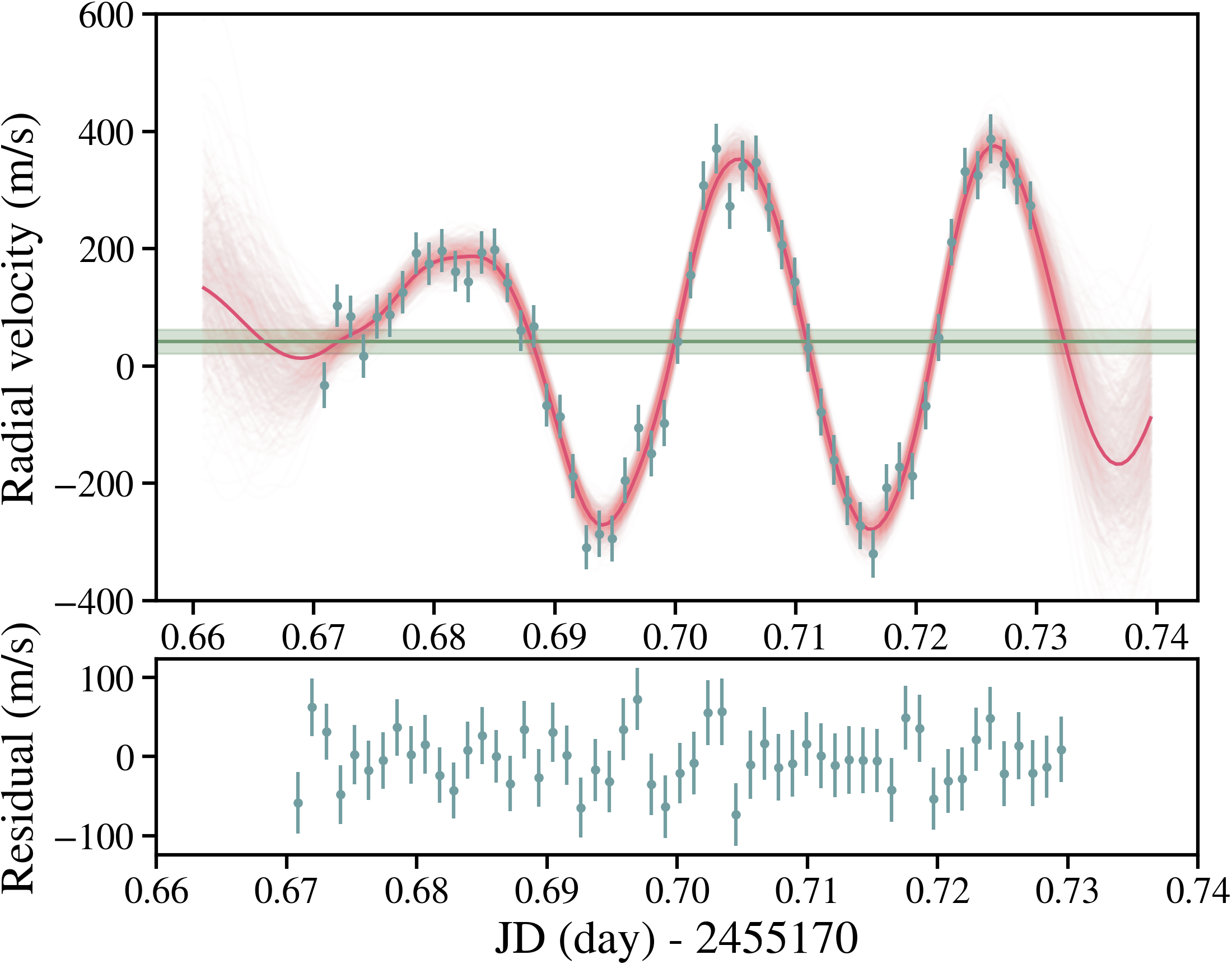}
    \caption{RV's measured for group \#15 (MJD 55170) using the Fourier interspectrum method, with parameters \kmin, \kmax and \alfa set to 200 km/s, 750 km/s and 0.5 respectively. 500 posterior Gaussian-Process realizations and their mean are overplot in red. The group velocity is $41.5^{+20.0}_{-20.7}$ m/s, shown in green. The extent of the vertical scale is identical to that of Fig. 5 in \citet{Vandal2020} to allow for straightforward comparison.}
    \label{fig:Pulsation}
\end{figure}

Fig. \ref{fig:Pulsation} shows an example of the RV's extracted for spectra obtained in group $\#15$ (MJD 55170) that are also shown in Fig. 5 of \citet{Vandal2020}. Comparing after pulsation correction (see Section \ref{sec:GP}), we notice that our median group velocity is offset by theirs by 20.3 m/s. Such an offset is expected because radial velocity shifts are measured relative to the template, and our template uses a different selection of spectra than \citet{Lagrange2019}, each of which experiences a small shift due to the orbital motion of the planets and pulsations. We also notice that our uncertainty (approximately $\pm 20.4$ m/s) is only marginally smaller than approximately $21.7$ m/s reported by \citet{Vandal2020}, and we interpret this as a difference in noise calibration, spectral orders included or the effect of Fourier interspectrum parameters in weighing the Fourier modes. We expect that these formal uncertainties significantly under-estimate the true uncertainty, and \citet{Lagrange2019} \citet{Lagrange2020} and \citet{Brandt2021} have previously inflated their formal uncertainties when fitting the RV time-series of this system. In our statistical analysis (see Section \ref{sec:fitting}), we similarly included a free jitter term $\sigma_{\rm{jitter}}$, added to these uncertainties in squares. Finally, our pulsation peak-to-trough amplitude nearly exactly matches that of \citet{Vandal2020}, but we observed that the method's sensitivity to the pulsation amplitude depends on how \kmin, \kmax and \alfa are chosen. However in general, we find that changes in \kmin, \kmax and \alfa cause only small offsets of the group mean (on the order of 10 m/s), even if the change in sensitivity to the pulsation signal can be much larger for some groups (see Fig. \ref{fig:sweep_kmin}).\\

\subsubsection{Pulsation correction}\label{sec:GP}
\citet{Vandal2020} implemented a Gaussian Process (GP) method trained on a photometric time-series obtained in 2017 by the ASTEP400 telescope at Concordia station on Antarctica \citep{Daban2010,Mekarnia2017}. The inferred pulsation frequency and coherence timescale (GP hyper-parameters) from the light-curve were subsequently used as priors in a separate GP model of the RV variability in each observation group. \citet{Vandal2020} demonstrated that this method successfully infers the stellar radial velocity even in groups of observations that do not fully time-resolve individual pulsation modes. This allowed them to extend the analysis to eight additional, sparsely sampled groups obtained before 2008, while retaining the 28 groups defined by \citet{Lagrange2019}, significantly extending the baseline of the radial velocity time-series. \citet{Vandal2020} demonstrated that their pulsation corrections were in excellent agreement with those of \citet{Lagrange2019}, but with significantly smaller uncertainties on the group velocity offsets.\\

A detailed explanation of our reconstruction of this method is provided in Appendix \ref{app:GP}. In summary, we trained the GP method on the same ASTEP400 photometry \citep{Kenworthy2021} using two components of a stochastically driven, damped simple harmonic oscillator (SHO), finding nearly identical GP hyper-parameters to describe the pulsation behavior as did \citet{Vandal2020}. We modeled the hyper-parameter posterior distributions of the quality factor $Q$ and the characteristic pulsation frequency $\omega_0$ using a 2D Gaussian KDE, forming the prior distributions for $Q$ and $\omega_0$ when fitting the RV time-series. We retained the same epochs as \citet{Vandal2020} (shown in Table \ref{tab:groups}), while adding over 25 groups of our own, both prior to 2020 as well as the observations added in 2024 and 2025, shown in Table \ref{tab:groups2}. An example of a GP fit for group \#15 has already been shown in Fig. \ref{fig:Pulsation}.

\subsection{Statistical inference}\label{sec:fitting}
\begin{table}
  \caption[]{Priors adopted for the Bayesian fit of the orbital parameters for fits excluding \bpic d. The same wide priors were used for both \bpic b and c. $T_0$ is defined relative to the Gaia reference of time 2017.5 years and the prior edges were here rounded to the first integer. Note that fits that also include Hipparcos IAD had wider $P_\text{HIP}$ and thus also $T_{0,\text{HIP}}$ priors as well as additional error terms. ExoPlanetLab uses Thiele–Innes constants A, B, F, G that are later converted to orbital parameters (see Section \ref{sec:meth_astrometric_mass}).}
    \label{tab:priors}
    \renewcommand{\arraystretch}{1.3}
     \begin{tabular}{p{0.23\linewidth}ccc}
        \hline
        \hline
        \noalign{\smallskip}
        Parameter & Symbol & Prior Distribution & Unit  \\
        \noalign{\smallskip}
        \hline
        \noalign{\smallskip}
        Period & $P$  & log $\mathcal{U} \left( 1, 10958 \right)$ & days \\ 
        & $P_\text{HIP}$& log $\mathcal{U} \left( 1, 21985 \right)$ & days \\
        Eccentricity & $e$ & $\mathcal{U} \left( 10^{-4} , 1 - 10^{-4} \right)$ & \\ 
        Periastron epoch & $T_0$ &$\mathcal{U} \left( -11930, 11873\right)$  & days \\
        & $T_{0,\text{HIP}}$ & $\mathcal{U} \left( -22957, 22901 \right)$  & days \\
        Thiele–Innes constants & $A, B, F, G$  &  Isotropic$^{a}$ &  mas \\ 
        Scale factor & $s$ & log $\mathcal{U} \left( 1, 10^6 \right)$ & \\ 
        RV offset & $\gamma$ & $\mathcal{U} \left( -50466, 50318 \right)$ & m/s \\ 
        RV jitter & $\sigma_{\text{jitter, RV}}$ & log $\mathcal{U} \left( 0.01, 1000\right)$ & m/s \\ 
        HCI jitter & $\sigma_{\text{jitter, HCI}}$ & log $\mathcal{U} \left( 0.001, 3.265\right)$ & mas \\ 
         Student-$t$ errors$^{b}$  & $\nu$ & log $\mathcal{U} \left( 1, 100 \right)$  & \\ 
        & $f$ & log $\mathcal{U} \left( 0.1, 10 \right)$ & \\ 
        & $\nu_\text{HIP}$ & log $\mathcal{U} \left( 1, 100 \right)$ & \\ 
        & $f_\text{HIP}$ & log $\mathcal{U} \left( 0.1, 10 \right)$ & \\
        HIP frame offset & & $\mathcal{N} \left(0, 0.6 \right)$ & mas \\ 
        HIP frame spin & & $\mathcal{N} \left(0, 0.25 \right)$ & mas/year \\ 
     \end{tabular}\vspace{3mm}
     \footnotesize{$^{a}$ Uniform in $\cos i$ on $(-1, 1)$, in $\Omega$ and
      $\omega$ on $(0, 360^\circ)$, and log-uniform in $a_0$ above $0.001$\,mas, truncated at $|A|, |B|, |F|, |G| < 10$\,mas.}\vspace{2mm} \\ 
    \footnotesize{$^b$ See detailed description of the Student-$t$ noise model in \cite{Hobbs2026}.}
\end{table}

We used \verb|ExoPlanetLab| \citep{Hobbs2026} to fit the Gaia time-series astrometry, the HCI relative astrometry and the stellar RV time-series. \verb|ExoPlanetLab| finds posterior distributions for the period, eccentricity, $T_0$ and the Thiele–Innes coefficients ($A,B,F$ and $G$), defined in terms of the orbital inclination $i$, the longitude of the ascending node $\Omega$ and the argument of periastron $\omega$ as: 
 \begin{align} \label{eq:TI_coeff}
     A_j &= a_{\star,j} \left( \cos{\omega_j} \cos{\Omega_j} - \sin{\omega_j}\sin{\Omega_j}\cos{i_j} \right), \\ 
     B_j &= a_{\star,j} \left( \cos{\omega_j} \sin{\Omega_j} + \sin{\omega_j}\cos{\Omega_j}\cos{i_j} \right), \\ 
     F_j &= - a_{\star,j} \left( \sin{\omega_j} \cos{\Omega_j} + \cos{\omega_j}\sin{\Omega_j}\cos{i_j} \right), \\ 
     G_j &= - a_{\star,j} \left( \sin{\omega_j} \sin{\Omega_j} - \cos{\omega_j}\cos{\Omega_j}\cos{i_j} \right), 
 \end{align}
 where $j$ is the index of the planet \citep{Thiele1883, vandenBos1926}. $a_{\star}$ is the barycentric stellar semi-major axis under the dark companion approximation when the semi-major axis of the photocenter is assumed to be equal to the stellar semi-major axis.\\ 

We estimate the detectability of planets \bpic b and c via the amplitude of the astrometric signature $\alpha$ induced by a planet on a circular orbit as: 
\begin{align} \label{eq:astrometric_signature}
    \alpha = \left(\frac{M_\text{p}}{M_\star} \right) \left( \frac{a_\text{p}}{1 \, \text{AU}} \right) \left( \frac{d}{1 \, \text{pc}} \right)^{-1} \, \, \text{arcsec},
\end{align}
where $M_\text{p}$ and $M_\star$ are in common mass units, $d$ is the distance to the system and $a_\text{p}$ is the semi-major axis of the planetary orbit with respect to the barycentre of the system, and $\alpha_j = a_{\star, j}$ \citep{Perryman2014}.  This definition is valid for planets on circular orbits, and the detectability of planets on eccentric orbits additionally depends on orbital phase \citep{Perryman2014}, yet we use Equation \eqref{eq:astrometric_signature} to approximate an expected astrometric signature for \bpic c and b.  Using literature values from \cite{Lacour2021} for the star ($M_\star = 1.75$~M$_\odot$) and the two \bpic planets ($M_\text{c} = 8.89$~M$_{\text{Jup}}$, $a_\text{c} = 2.68$~AU, $M_\text{b} = 11.90$~M$_{\text{Jup}}$, $a_\text{b} = 9.93$~AU) as well as $d=19$~pc \citep{Crifo1997} we predict astrometric signals for the planets to be $\alpha_\text{c} \approx 0.7$~mas and $\alpha_\text{b} \approx 3.4$~mas. The prior for the Thiele–Innes constants was therefore chosen to range from -10 to 10~mas widely encompassing the expected astrometric signal. Following the default settings of \verb|ExoPlanetLab|, equal priors were adopted for the fit of the orbital parameters of both planets, and these are listed in Table \ref{tab:priors}. The prior for the period ranges between 1 day and $P_\text{max}$, while the prior on the epoch of periastron passage $T_0$ ranges between $t_{\text{min}} - P_\text{max}$ days and $t_{\text{max}} - P_\text{max}$ days, where $P_\text{max}$ depends on the type of run and differs for example for fits with and without Hipparcos IAD, see Table \ref{tab:priors}. $t_{\text{min}}$ and $t_{\text{max}}$ are the first and last time of the Gaia DR4 time-span. The walkers were initialized close to orbital parameters inferred from the HCI positions alone using planet masses from \cite{Lacour2021}.\\

In this study, we performed three main analyses. Firstly, we used \verb|ExoPlanetLab| to fit only Gaia DR4 astrometry and HCI relative astrometry. This approach allowed us to measure an astrometric mass for the \bpic star and planets. Secondly, we included Hipparcos intermediate astrometric data (IAD) to extend the astrometric baseline, and evaluate how the addition affects the constraints of the orbital elements and masses. Note that the range of the $T_0$ prior was increased for fits including astrometric measurements from Hipparcos. Table \ref{tab:priors} presents a list of all of the free parameters used in the fitting procedures and parameters with the 'HIP' subscript were only relevant for fits using Hipparcos data. The results of these two analyses are presented in Section \ref{sec:res_hipparcos}. \\ 

Thirdly, we included the stellar RV measurements. In particular, we were interested in the effect on the inferred mass of \bpic b, given that the RV time-series spans a full orbit. We quantified the effect of varying the Fourier interspectrum parameters k$_{\rm{min}}$ , k$_{\rm{max}}$ and $\alpha$ using several different combinations. Priors of fitting parameters relevant to fits that include the RV time-series are included in Table \ref{tab:priors}. The results of this analysis are presented in Section \ref{sec:res_RV}.

\subsection{Astrometric mass estimation}\label{sec:meth_astrometric_mass}
Because \verb|ExoPlanetLab| provides posterior distributions of parameters $s$, $\varpi$ and the Thiele–Innes coefficients, these need to be converted to obtain orbital elements and astrometric masses. Orbital parameters were calculated from the Thiele–Innes coefficients following the definition of \cite{Green1985}. The angular stellar reflex semi-major axis $a_\star$ measured by Gaia can be converted into an orbital distance by division with the parallax \citep{Perryman2014}. We calculated the astrometric masses for \bpic, \bpic b and \bpic c as follows. The scaling factor $s$, defined as: 
\begin{align} \label{eq:s_factor}
    \frac{1}{s} = \frac{M_p}{M_\text{tot}},
\end{align}
where $M_\text{tot}$ is the total mass of the system including the mass of the host star $M_\star$, the mass of the companion planet $M_p$ and the masses of any planets interior to the orbit of this planet. $s$ is a scaling factor that relates the orbit of the photocentre and the relative orbit of the star and the planet $a_\text{rel}$.  The relative semi-major axis is defined as the sum of the planetary barycentric semi-major axis $a_\text{p}$ and the stellar barycentric semi-major axis $a_\star$: 
\begin{align}
    a_{\text{rel}} = a_\star + a_\text{p} = \frac{s a_\star}{\varpi},
\end{align} 
where $\varpi$ is the parallax. $a_\star$ follows from the Thiele–Innes coefficients, see Equations \eqref{eq:TI_coeff}. The astrometric mass of the planet and the star are constrained through the combination Gaia astrometry and HCI astrometry simultaneously. The parallax $\varpi$ is measured from Gaia astrometry, so the relative semi-major axis and scaling factor $s$ are determined directly from the measured separation between the star and planet through HCI. By using Kepler's third law: 
\begin{align}
    M_\text{tot}= \frac{ a_{\text{rel}}^3 } {P^2}, 
\end{align}
where $P$ is the planet’s barycentric orbital period \citep{Leclerc2023}, the astrometric mass of the planet $M_p$ can then be recovered from Equation \eqref{eq:s_factor}. Note that the relative HCI astrometry of \bpic b includes the displacement of the star due to the inner planet c. Therefore, the total mass derived from the orbit of planet b is $M_\star$ + $M_c$ + $M_b$. \\

Because $s$, $a_\star$, $a_\text{rel}$ and $\varpi$ are fit separately for both planets, two sets of stellar masses can be extracted, one using the HCI measurements of \bpic c and another using the HCI of \bpic b. We found that the relative astrometry of \bpic b constrained the stellar mass more precisely and we therefore adopted this stellar mass to calculate the astrometric masses of both planets. 

\section{Results}\label{sec:results}
We carried out fits to combinations of the available data types (astrometry, HCI relative astrometry and RV's) to compare their mutual constraints. In all cases, we use Gaia DR4 time-series astrometry combined with HCI relative astrometry. Tables in this section provide 16\% to 84\% confidence intervals on the marginalized posteriors of all fitted parameters, but we focus our discussion on the dynamical masses of the planets and the host star, as well as the orbital periods and eccentricities.\\

\subsection{Astrometry} \label{sec:res_hipparcos}
\begin{figure*}
	\includegraphics[width=0.8\paperwidth]{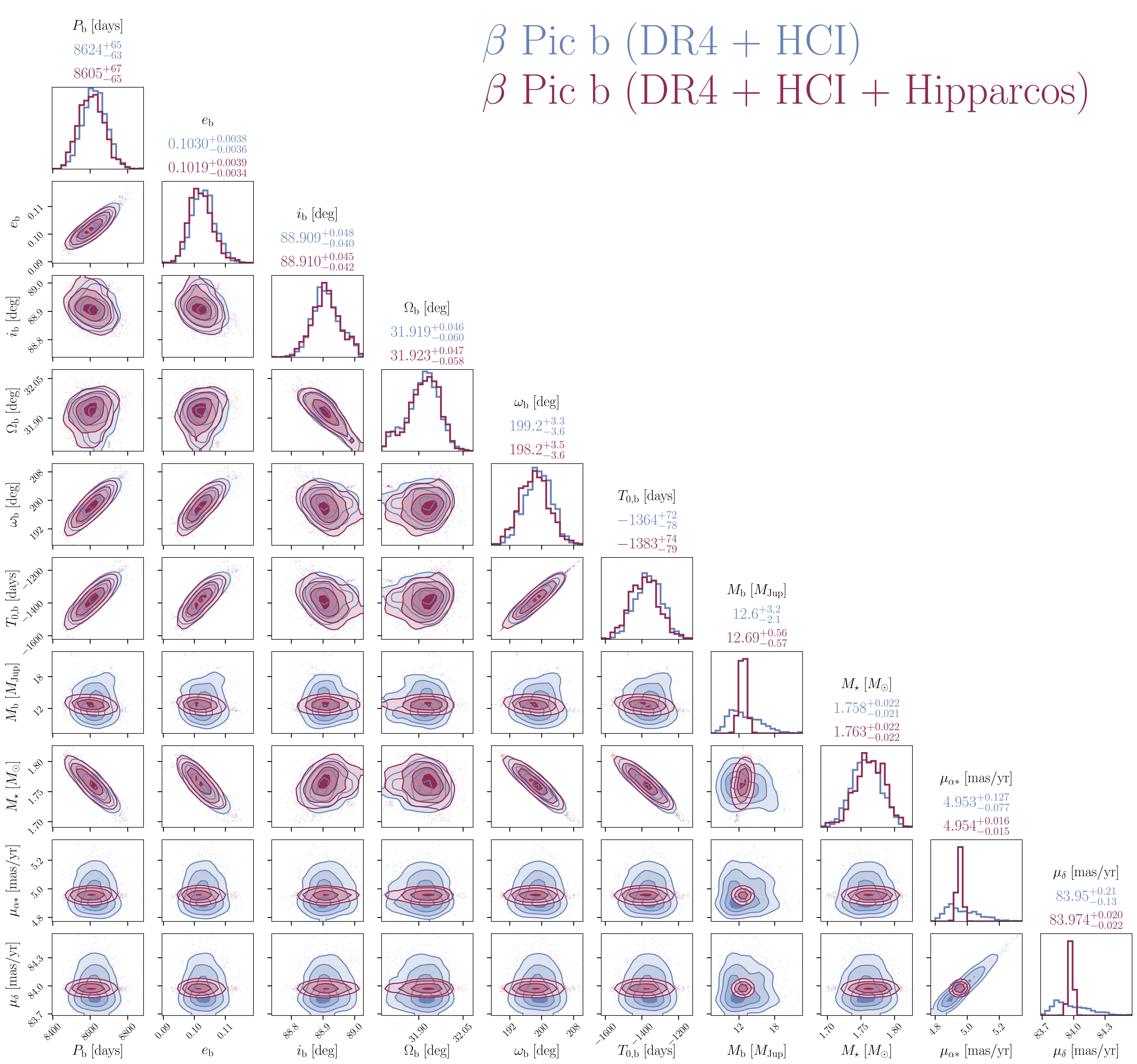}
    \caption{Joint posterior distributions of the orbital parameters and masses of \bpic b and the star, through fitting of the Gaia DR4 astrometric time-series together with HCI relative astrometry. The blue posteriors correspond to a fit that included only Gaia DR4 and HCI astrometry, while the posteriors shown in pink from a fit additionally containing Hipparcos IAD. The mass of planet \bpic b and the proper motion are constrained significantly more precisely due to the longer baseline obtained by the inclusion of Hipparcos IAD. The mass estimates presented here are astrometric masses as explained in Section \ref{sec:meth_astrometric_mass}.}
    \label{fig:res_Corner_b_hip}
\end{figure*}

Our first test was to assess the effect of adding Hipparcos astrometry on the derived masses and orbital parameters of the bodies in \bpic. Posterior parameter distributions resulting from our analysis of Gaia DR4 astrometric time-series jointly with the astrometry obtained through HCI from \cite{Nielsen2020} and \cite{Lacour2021} are shown in blue in Fig. \ref{fig:res_Corner_b_hip} for \bpic b. Similar posteriors for \bpic c are shown in the appendix in Fig. \ref{fig:res_Corner_c_hip}.  The posterior distribution for the dynamical mass of \bpic b is strongly correlated with the proper motion, as expected for a long-period planet \citep{Black1982,Sozzetti2005}.\\

\begin{table*}
  \caption[]{Marginalized posterior credible intervals for planetary and stellar properties produced from fitting the HCI relative astrometry and the RV measurements of \bpic together with Gaia DR4 time-series astrometry as well as Hipparcos astrometry. The mass estimates presented here are astrometric dynamical masses, derived from Gaia DR4, Hipparcos and HCI (see Section \ref{sec:meth_astrometric_mass}). The mass of the \bpic star was estimated from astrometric measurements of \bpic b. The statistics are reported as: 50th [16th, 84th] percentiles. }
    \label{tab:res_posteriors}
    \centering
    \renewcommand{\arraystretch}{1.6}
     \begin{tabular}{p{0.1\linewidth}llll}
        \hline
        \hline
        \noalign{\smallskip}
        Object & Parameter      &Gaia DR4 &  Gaia DR4 + Hipparcos & Gaia DR4 + Hipparcos + Best RV\\
        \noalign{\smallskip}
        \hline
        \noalign{\smallskip} 
         \boldmath{$\beta$} \textbf{ Pic} &  $ M_\star$ $(M_{\odot})$ & 1.76 [1.74, 1.78] & 1.76 [1.74, 1.79] & 1.76 [1.74, 1.78]\\ \hline 
        \boldmath{$\beta$} \textbf{ Pic c} &  $M_\text{c}$ $(M_{\text{Jup}})$ & 8.35 [7.66, 9.04]  & 8.34 [7.66, 9.02]  & 8.45 [7.90, 9.02]  \\
          &  $P_\text{c}$ (days) & 1241 [1217, 1263]  & 1237.5 [1229.5, 1247.0]  & 1234.1 [1226.8, 1241.6] \\
          &  $e_\text{c}$ & 0.465 [0.346, 0.559] & 0.469 [0.393, 0.540] & 0.450 [0.389, 0.505] \\ 
          & $i_\text{c}$ (deg) & 89.03 [88.87, 89.18]  & 89.03 [88.88, 89.18]   & 89.03 [88.89, 89.15] \\ 
          &  $\Omega_\text{c}$ (deg) & 30.86 [30.69, 31.05] & 30.84 [30.70, 30.98]  &  30.87 [30.75, 30.98] \\
         &  $\omega_\text{c}$ (deg) & 77.7 [69.7, 81.8] & 77.7 [74.1, 80.4] & 76.8 [73.8, 79.2] \\
         &  $T_{0,\text{c}}$ (days) & -461 [-485, -443] & -455 [-477, -439]  & -455 [-471, -442] \\ \hline
         \boldmath{$\beta$} \textbf{ Pic b} &  $M_\text{b}$ $(M_{\text{Jup}})$ & 12.6 [10.5, 15.8] & 12.69 [12.12, 13.25]  & 12.59 [12.08, 13.12] \\
         &  $P_\text{b}$ (days)& 8624 [8561, 8689]  & 8605 [8540, 8672] & 8629 [8564, 8694] \\
          &  $e_\text{b}$ & 0.1030 [0.0993, 0.1067] & 0.1019 [0.0985, 0.1058] & 0.1032 [0.0996, 0.1070] \\
          & $i_\text{b}$ (deg) & 88.909 [88.869, 88.957]  & 88.910 [88.868, 88.956] &  88.914 [88.871, 88.962] \\ 
          &  $\Omega_\text{b}$ (deg) & 31.919 [31.859, 31.965] & 31.923 [31.865, 31.970]  & 31.911 [31.852, 31.961] \\
         &  $\omega_\text{b}$ (deg) & 199.2 [195.6, 202.5] & 198.2 [194.6, 201.7]  &199.6 [195.9, 202.9] \\
         &  $T_{0,\text{b}}$ (days) & -1364 [-1442, -1291] & -1383 [-1462, -1309] & -1356 [-1435, -1282]  \\ 
     \end{tabular}

\end{table*}

The joint posterior distributions obtained when including the Hipparcos IAD  for \bpic b are included in Figure \ref{fig:res_Corner_b_hip}. A selection of marginalized posterior statistics is also shown in Table \ref{tab:res_posteriors}. All joint posterior distributions obtained when including the Hipparcos IAD are consistent with those obtained with Gaia DR4 alone, while realising a significantly improved constraint on the mass of \bpic b, by anchoring the proper motion. The astrometric mass of this planet is measured to be \MassBnohip when including only the astrometric time-series from Gaia DR4 and \MassBhip when additionally including Hipparcos IAD. In addition to a more precise constraint on the mass of \bpic b, we find that including Hipparcos IAD also narrows the posterior distribution of the period of \bpic c, reducing the uncertainty from $\sim 24$ days to $\sim 9$ days. Motivated by the more precise and consistent constraints obtained when including Hipparcos IAD, we decided to retain these in the remainder of our analysis.\\

The value of the period of \bpic c of \periodChip is consistent with previous HCI measurements which constrained the period to $1170 \pm 40$~days \citep{Lacour2021}. \cite{Sahlmann2026} used Gaia DR4 astrometric time-series alone to measure $P_\text{c} = 1313 \pm 54$~days, using a one-planet fit. Their value is largely consistent with ours, however with much larger uncertainties. We measure the eccentricity of \bpic c to be larger than previously reported, \eccentricityChip compared to the previous estimates of $0.32^{+0.03}_{-0.02}$ \citep{Lacour2021}, discrepant at the $1.8 \sigma$ level. Interestingly, it is not possible to constrain the eccentricity of \bpic c with Gaia DR4 data alone, as \cite{Sozzetti2026} measured it to be $0.33 \pm 0.32 $. \\ 

\begin{figure*}
	\includegraphics[width=0.85\paperwidth]{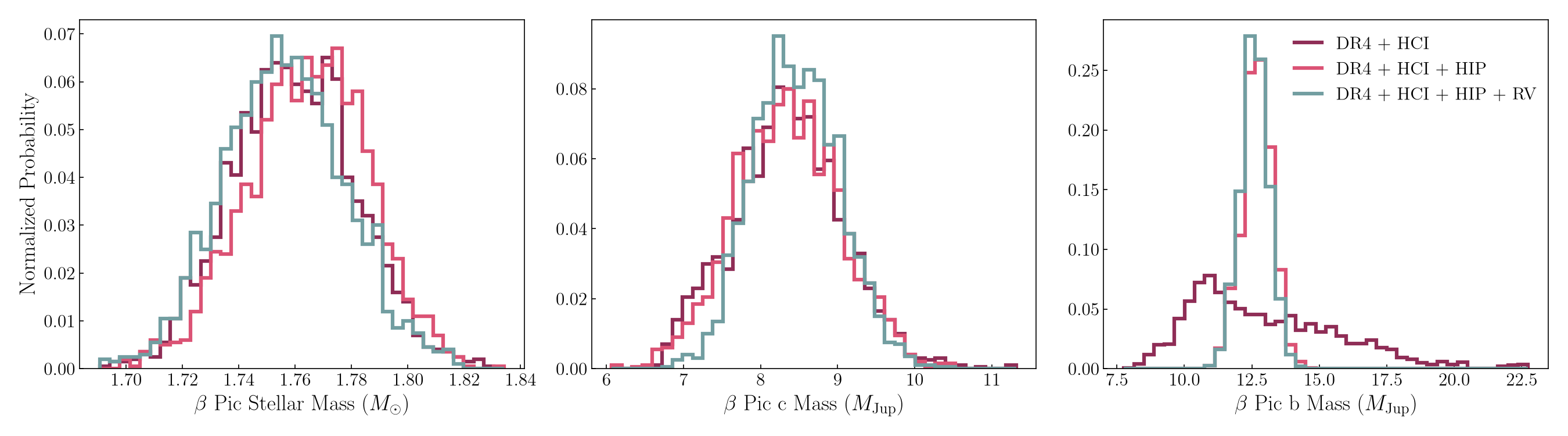}
    \caption{Marginalized posteriors of the stellar mass and the masses of \bpic c and b, shown for different cases. Note that the stellar mass presented here was derived from the astrometric measurements of \bpic b and the mass of \bpic c was calculated by sampling from the posterior distribution of the stellar mass derived from \bpic b. \textbf{Case 1 (purple):} Including only Gaia DR4 together with HCI relative astrometry. \textbf{Case 2 (pink):} Including Hipparcos IAD. \textbf{Case 3 (green):} Additionally including RV measurements shown in Figure \ref{fig:res_RV_median}. }
    \label{fig:res_mass_hist}
\end{figure*}

Finally, we measured the astrometric mass of \bpic c to be \MassChip which is slightly lower, yet also consistent with the astrometric mass measurement of \cite{Lacour2021} who found $9.15^{+1.08}_{-1.06}$~M$_{\text{Jup}}$. Note that to calculate this mass, we used the posterior distribution for the stellar mass as dependent on the HCI relative astrometry of \bpic b, which provides a much narrower constraint (as can be seen in Figure \ref{fig:res_Corner_b_hip}) because the temporal baseline of relative astrometry of \bpic b is much longer than that of \bpic c. The reported astrometric mass of \bpic c was thus calculated using $M_c = (M_{\star, \text{b}}-M_\text{b})/s_c$, where $s_c$ is the scaling factor derived from the fitted orbit of \bpic c and $M_{\star,b}$ is the stellar mass derived from the fitted orbit of \bpic b. The marginalized posteriors of the mass of \bpic c are shown in Figure \ref{fig:res_mass_hist} and in Table \ref{tab:res_posteriors}. Note that the masses presented in Figure \ref{fig:res_Corner_c_hip} are the astrometric masses determined from the HCI of \bpic c and thus differ from the mass presented in Figure \ref{fig:res_mass_hist} and Table \ref{tab:res_posteriors} which was calculated as described here.\\ 

We measure the period of \bpic b to be \periodBhip, a slightly shorter orbit compared to the \cite{Lacour2021} astrometric measurement of $8716^{+39}_{-26}$~days, discrepant at the $1.5 \sigma$ level. The eccentricity is consistent within the uncertainties with the measurement of \cite{Lacour2021}, as we find an eccentricity of \eccentricityBhip compared to their $0.106 \pm 0.004$. Other studies using astrometry find similar values of $P_\text{b}$=$8217 \pm 51$~days and  $e_\text{b}$=$0.07 \pm 0.01$ \citep{Lagrange2020} and $P_\text{b}$=$8943^{+531}_{-398}$~days and  $e_\text{b}$=$0.12^{+0.04}_{-0.03}$ \citep{Nielsen2020}. We find the astrometric mass of \bpic b to be $M_\text{b, astrom}$~=~\MassBhip. This is in line with previous astrometric estimates of \cite{Nielsen2020} who find an astrometric mass of $12.8^{+5.5}_{-3.2}$~M$_\text{Jup}$. We are here able to use the astrometric time-series from Gaia DR4 and Hipparcos IAD in order to obtain a much narrower uncertainty on this mass measurement. Interestingly, when including stellar RV measurements, \citet{Nielsen2020} find that the estimated planetary mass of \bpic b decreases to $8.0 \pm 2.6$~M$_\text{Jup}$.\\

\subsection{Including Radial Velocity} \label{sec:res_RV}
Several previous studies have produced mass estimates for \bpic b using various combinations of HCI astrometry, Gaia DR2 and DR3 astrometry and radial velocities \citep[see summary Table 4 of][]{Feng2022}, which have ranged between low estimates of $\sim 7 - 9$ M$_{\text{Jup}}$ \citep{Nielsen2020, Nowak2020, Brandt2021,Feng2022} to higher values of $\sim 11-12$ M$_{\text{Jup}}$ \citep{Snellen2018,Lagrange2020, Vandal2020, Lacour2021, Feng2022}. Most of these mass estimates have uncertainties on the order of $\sim 2$~M$_{\text{Jup}}$. \cite{Lagrange2020} provided a more precise estimate of $11.1 \pm 0.8$~M$_\text{Jup}$, however they found it necessary to use an informative prior and determined that the derived mass was dependent on this choice of prior, indicating that the mass was not fully constrained. The comprehensive comparison by \citet{Feng2022} uses combined HCI and Hipparcos + Gaia astrometry together with the two main sources of the RV measurements by \citet{Vandal2020} and \citet{Lagrange2020}, and establishes that the choice of RV dataset has a significant impact on the resulting mass measurement. \citet{Feng2022} attributes this to differences in processing of the $\delta$ Scuti pulsations, however \citet{Vandal2020} demonstrated good agreement between their RV's and those of \citet{Lagrange2019}. The principal difference between these three RV datasets is the temporal coverage. \citep{Vandal2020} was able to include epochs prior to 2008 because their GP de-trending algorithm was able to operate using sparser data, while \citet{Lagrange2019} could not include these. \citet{Lagrange2020} then extended the RV baseline with 1900 spectra taken at four epochs after their 2019 discovery of \bpic c, but still without including the data prior 2008. These differences in baseline lead \citet{Feng2022} to find a mass of either $7.56^{+1.35}_{-1.69}$~M$_{\text{Jup}}$ using the \citet{Lagrange2020} RV data, but $11.73^{+2.34}_{-2.14}$~M$_{\text{Jup}}$ when using \citet{Vandal2020}. \\

In this study we have re-analyzed the HARPS spectra to include both the timespans that were previously uniquely covered by \citet{Vandal2020} and \citet{Lagrange2020}, with an addition of several epochs in 2024 and 2025. The RV measurements using our adopted combination of interspectrum parameters (see below) are plotted in Fig. \ref{fig:res_RV_median} together with a best fit model and a 68\% credible interval found from a joint fit using HCI relative astrometry, Gaia DR4 time-series astrometry, Hipparcos IAD. The RV measurements are also listed in Tables \ref{tab:RVs_1} and \ref{tab:RVs_1}. Table \ref{tab:res_posteriors_RV} shows the marginalized posteriors of the RV semi-amplitudes $K_\text{c}$ and $K_\text{b}$ as well as the RV jitter term $\sigma_{\rm{jitter}}$ obtained from a series of fits that include these RV measurements, obtained with different sets of Fourier interspectrum parameters, chosen based on whether the estimator provided smoothly varying, converged RV measurements within observing epochs, and also based on a comparison with the RV measurements shown by \citet{Vandal2020} (see Section \ref{sec:rvmethods} and Appendices \ref{app:interspectrum} and \ref{app:fourierparametersweeps}). Figures \ref{fig:app_mass_hist_allRV} and \ref{fig:app_period_hist_allRV} show marginalized posterior distributions for the masses of the star and planets as well as planetary periods and eccentricities as obtained from this analysis. Table \ref{tab:res_posteriors_RV} shows that over a range of large apodizing edge tapers (\alfa) as well as a range of high-frequency cut-off values (\kmin), the fits to the RV curve after pulsation correction result in RV semi-amplitudes that are consistent with each other for both planets. Although the combination of $\alpha = 0.5$ and \kmin $= 100$ km/s provides a RV curve that requires the smallest value for the added noise term $\sigma_{\rm{jitter}}$, we have adopted the combination of $\alpha = 0.5$ and \kmin $= 200$ km/s as our preferred solution for reasons of comparison, as we find that it better reproduces the shape of the single pulsation pattern shown by \citet{Vandal2020}. However, we acknowledge that their data depend on parameter choices that \citet{Lagrange2019} did not document, and we have no evidence that their measurement of the pulsation signal is the most reliable. It is therefore possible that the combination $\alpha = 0.5$ and \kmin $= 100$ km/s provides a slightly more reliable RV measurement, but our results shown in Table \ref{tab:res_posteriors_RV} imply that the difference does not have a significant impact on the inferred RV semi-amplitudes, hence the planet masses.\\

Figure \ref{fig:res_mass_hist} includes the marginalized posteriors of the masses of the \bpic star as well as the planetary masses of \bpic c and b for this joint fit. Statistics of the marginalized posteriors are also provided in Table \ref{tab:res_posteriors}: The inclusion of the RV data yields a mass of \bpic b of $M_\text{b}$ = \MassBRV, consistent with the astrometric mass we found without RV's. This is in contrast to \cite{Nielsen2020} who found a large decrease in the derived planetary mass of \bpic b when including RV's from \citet{Lagrange2019}, compared to an astrometry-only fit, which already preferred a higher mass. In our analysis, the extended RV baseline now firmly agrees with the astrometric measurement. \\

\begin{table}
  \caption[]{Posteriors for planetary and stellar properties produced from fitting the Gaia DR4 astrometry and the HCI relative astrometry together with the RV time-series. The table includes the best-fit jitter $\sigma_{\text{jitter}}$ used to offset the RV errors. The table shows the results for a variety Fourier interspectrum parameter combinations (k$_\text{min}$, k$_{\text{max}}$ and $\alpha$) to test their influence on the fit, with k$_{\text{max}}$ fixed to 750 km/s. The posteriors are reported as: 50th [16th, 84th] percentile.}
    \label{tab:res_posteriors_RV}
    \centering
     \begin{tabular}{p{0.21\linewidth}ccccc}
        \hline
        \hline
        \noalign{\smallskip}
         &  $K_\text{c}$ (m/s) & $K_\text{b}$ (m/s)  & $\sigma_{\rm{jitter}}$ (m/s) \\
        \noalign{\smallskip}
        \hline
        \noalign{\smallskip}
          $\alpha$ = 0.5 & & & \\ 
          k$_{\rm{min}}$  = 100 km/s & 121 [114, 129] & 87 [84, 90] & 34 [30, 39] \\ \hline
          $\alpha$ = 0.5 &  & & \\ 
          k$_{\rm{min}}$  = 150 km/s & 124  [115, 134] & 86  [83, 90]& 44 [38, 51] \\ \hline 
          $\alpha$ = 0.5 & & & \\ 
          k$_{\rm{min}}$  = 200 km/s & 130 [119, 142] &  86 [82, 89] & 63  [56, 71]\\ \hline
          $\alpha$ = 0.5 & & & \\ 
          k$_{\rm{min}}$  = 300 km/s & 128  [116, 140] & 85  [82, 88] & 73 [65, 82] \\ \hline
          $\alpha$ = 1 & & & \\ 
          k$_{\rm{min}}$  = 100 km/s & 129 [119, 139] & 89 [86, 93] & 53 [47, 60] \\ \hline
          $\alpha$ = 1  &  &   &   \\
          k$_{\rm{min}}$  = 150 km/s  & 128 [117, 139]  &  88 [85, 92]  & 64 [57, 72]\\ \hline
          $\alpha$ = 1 & & & \\ 
          k$_{\rm{min}}$  = 200 km/s & 127 [115, 139] & 87.5 [83.9, 90.9] & 82.1 [73.7, 91.8] 
     \end{tabular}

\end{table}

\begin{figure*}
	\includegraphics[width=\textwidth,trim=2.1cm 0cm 3cm 1cm,clip=true]{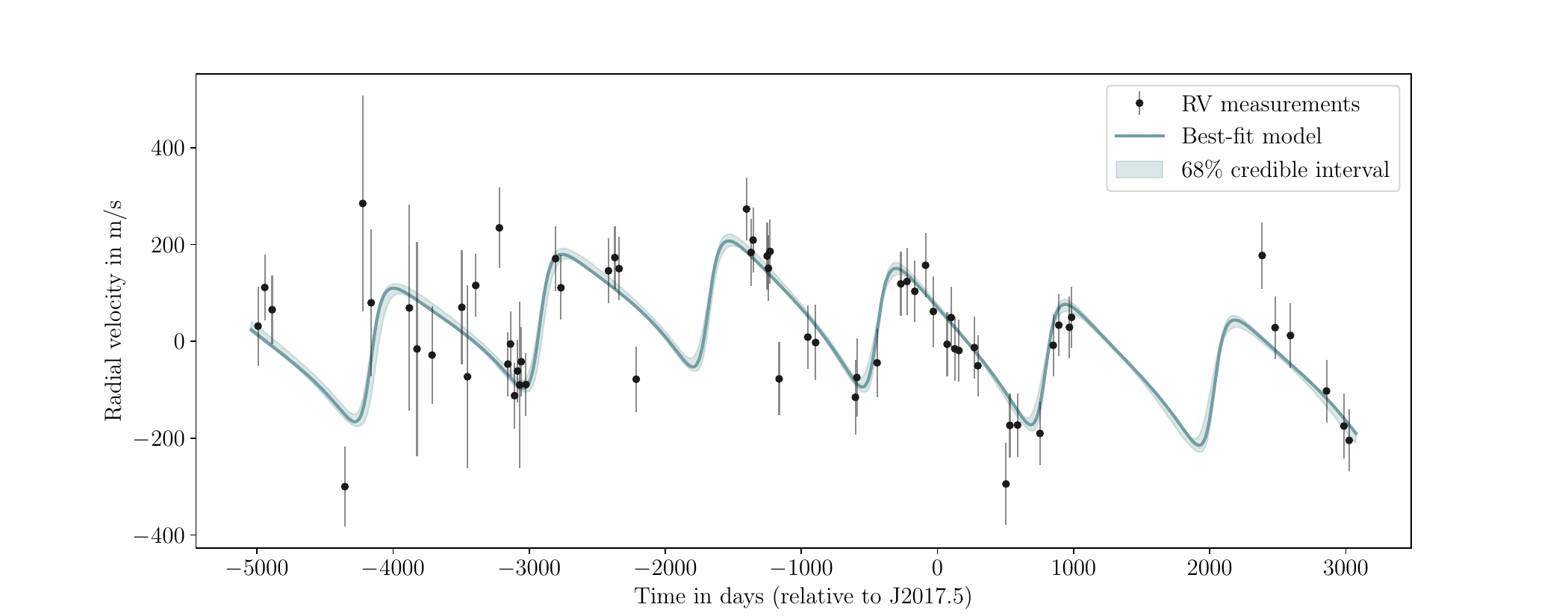}
    \caption{The median fit and 68\% credible posterior interval for the RV measurements of \bpic, obtained using the Fourier interspectrum method and after correction of pulsations (see Section \ref{sec:rvmethods}). The errors are squared addition of the measurement uncertainty and the fitted jitter term ($\sigma_{\rm{jitter}}$). Time is given in days relative to J2017.5, the reference epoch of Gaia DR4. The fit shown here was performed using Gaia DR4 time-series astrometry, Hipparcos IAD, HCI relative astrometry and stellar RVs extracted with Fourier interspectrum parameters k$_{\rm{min}}$ = 200 km/s, k$_{\rm{max}}$ = 750 km/s and $\alpha$ = 0.5. A comparison with RV measurements obtained using a different parameter combination is shown in Fig. \ref{fig:app_RV_two}, while fit results using a spread of parameters is provided in Table \ref{tab:res_posteriors_RV}.}
    \label{fig:res_RV_median}
\end{figure*}

Our measurement of $M_\text{b}$=\MassBRV puts \bpic b near the deuterium-burning limit, usually estimated to lie at $\sim 13$~M$_\text{Jup}$ even though the limit can vary between $\sim 11- 16$~M$_\text{Jup}$ depending on the assumed composition of the planet \citep{Spiegel2011}. Our estimate of the mass lies within this interval with $3\sigma$ confidence, and we conclude that it is not possible to distinguish whether \bpic b should be classified as a brown dwarf or a planet based on its mass alone. An estimate of the planet's metallicity could help constrain at what mass the brown-dwarf limit lies \citep{Spiegel2011}. Even though we find that the masses derived from using different sets of Fourier interspectrum parameters generally agree with each other, small differences in the RV analysis method could change the classification of this body in the future, even if a more precise deuterium-burning limit were established. Figure \ref{fig:app_mass_hist_allRV} shows that the median of the posterior mass of \bpic b is larger than 13~M$_\text{Jup}$ if the parameter combination k$_{\rm{min}}$~=~100~km/s, k$_{\rm{max}}$~=~750~km/s, $\alpha$~=~1.0 is adopted. The classification of \bpic b as a brown dwarf bears relevance because it is a prime candidate for exomoon searches \citep[e.g.][]{Macias2026,Kenworthy2026}, and the status of \bpic b as a planet may affect the status of any future exomoon discoveries. \\ 

In addition to providing a tight constraint on the mass of \bpic b, we also measure the mass of \bpic c to be $M_\text{c}$=\MassCRV, a value largely consistent with previous studies within uncertainties (see Table 4 in \cite{Feng2022} for a summary of the masses of \bpic c reported by previous studies). The marginalized posteriors of the mass of \bpic c are presented in Figure \ref{fig:res_mass_hist} showing that its mass is constrained well and consistently for all three cases presented. As \bpic c completes more than one full orbit during the observational baseline of Gaia DR4, it is well characterized even without the inclusion of Hipparcos IAD. We also conclude that the addition of stellar RV's does not affect the derived planetary mass of \bpic c significantly.\\ 

\begin{figure}
	\includegraphics[width=0.95\columnwidth]{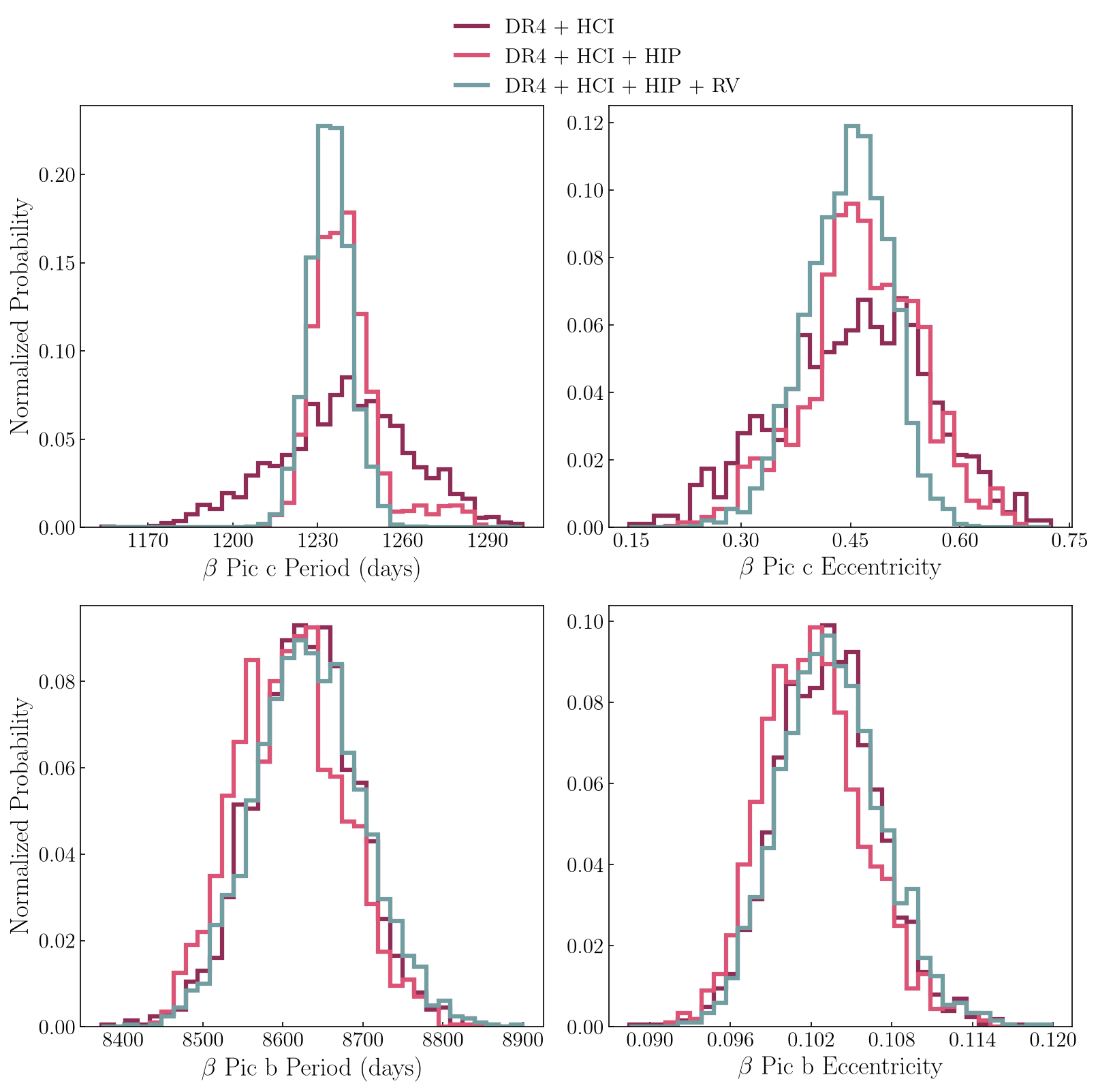}
    \caption{Marginalized posteriors of the period and eccentricity of \bpic c (top panels) and \bpic b (bottom panels). Including the Hipparcos data narrows the posterior distribution of the period and eccentricity of planet c, while the addition of RV data narrows the eccentricity of planet c further.}
    \label{fig:res_period_hist}
\end{figure}

Figure \ref{fig:res_period_hist} shows the marginalized posteriors of the periods and eccentricities of \bpic c and \bpic b. The period of \bpic b is here constrained to be \periodBRV, consistent with the period we derived from astrometric measurements only. Similarly, we find an agreement between the eccentricity of \bpic b found through astrometry and the value derived from a joint analysis including also the stellar RV's, \eccentricityBRV. We measure that \bpic c has an orbital period of \periodCRV and an eccentricity of \eccentricityCRV. After inclusion of the stellar RV time-series, we find an eccentricity for \bpic c that is higher than previously found, $0.27\pm0.07$ \citep{Lagrange2020}, $0.37 \pm 0.12$ \citep{Nowak2020}, $0.206^{+0.074}_{-0.063}$ \citep{Vandal2020}, $0.21^{+0.16}_{-0.09}$ \citep{Brandt2021} and  $0.32^{+0.03}_{-0.02}$ \citep{Lacour2021}. The discrepancy with these measurements is within $2\sigma$, besides for the result of \citet{Nowak2020} (2.5$\sigma$). The main effect of the inclusion of the RV time-series is a slight narrowing of the posterior distribution of the eccentricity, in particular the disfavoring of values towards the high-eccentricity tail. The high eccentricity of \bpic c has been identified as a crucial element in the scattering of planetesimals into the vicinity of the \bpic star \citep{Rodet2024, Beust2024, Jaworska2026} where they are observed as exocomets \citep{Ferlet1987, Kiefer2014}. Our analysis suggests an even more eccentric orbit of this planet, potentially strengthening the proposed exocomet formation channel via mean-motion resonant interactions with \bpic~c \citep{Beust2024, Jaworska2026}.\\

Finally, we constrain the mass of the star to \MassStarRV, which is consistent with most recent measurement values based on astrometry and high-contrast imaging within a $2\sigma$ credible interval \citep{Nielsen2020, Lagrange2020, Vandal2020, Nowak2020, Brandt2021,Feng2022}.\\

We tested the robustness of these results, in particular our measurement of the mass of \bpic b, against choices made in our methodology. We ran fits:
\begin{itemize}
    \item using a different random seed.
    \item using variations of priors on the Hipparcos frame spin relative to Gaia.
    \item testing how the inclusion of \bpic d influences the estimated mass of \bpic b.
    \item using a decoupled value of the RV semi-amplitude $K_p$ to make the RV fit insensitive to planet masses.
    \item using free RV offsets before and after the 2015 fibre link upgrade of HARPS.
    \item including a free linear RV trend.
\end{itemize}

These robustness tests are described and displayed further in Appendix \ref{app:robustness_tests}. We find that our fitting outcomes are generally robust against these test cases, but we find that including planet d in the fits increases the best-fit mass of \bpic b by 0.08-0.19~M$_\text{Jup}$. Further discussion regarding the results obtained when including \bpic d is provided below.\\

\subsection{The effect of planet d} \label{sec:res_planetd}
\citet{Sutlieff2026,Gibbs2026} recently reported the detection of a third gas giant in the system at a position exterior to \bpic b. The mass of this planet is likely significantly smaller than that of \bpic b, but due to its larger orbital distance it may induce an astrometric reflex motion that is significant compared to the effects of \bpic b and c. Depending on the orbital period, the additional curvature may be detectable in the DR4 data. For an estimated period of $\sim 100$ years, the Hipparcos-Gaia baseline of 26 years covers approximately a quarter of its orbit.\\

Using HCI astrometry from \citet{Sutlieff2026} and setting a log-uniform prior on the orbital period out to 150 years and a log-uniform mass prior, we find $M_\text{d} = 2.4^{+1.1}_{-0.8} M_{\rm{Jup}}$ from the astrometry alone and $1.7^{+0.9}_{-0.6} M_{\rm{Jup}}$ with RV included (95\% credible interval 0.7-4.0~M$_{\text{Jup}}$), consistent with the $2.4 \pm 0.6$ ~M$_{\text{Jup}}$ derived from evolutionary models by \citet{Sutlieff2026}. Doubling the prior width on the spin of the Hipparcos frame relative to Gaia, to 0.5 mas/yr, gives $1.8^{+1.1}_{-0.7}$ and $1.7^{+1.2}_{-0.7}$ M$_{\text{Jup}}$. As this estimate rests on the Hipparcos data and their alignment with the Gaia frame, we regard this as a preliminary dynamical constraint on the mass of planet d, rather than a reliable detection of its astrometric signal.\\

\section{Conclusions}
In this study, we used the newly published Gaia DR4 astrometric time-series jointly with HCI relative astrometry, Hipparcos IAD and stellar RV measurements produced using our own re-analysis of HARPS archival high-resolution spectra spanning from 2003 to 2025. We performed three main fits resulting in mutually consistent measurements of orbital parameters and dynamical masses of the planets and the star. We find that including Hipparcos IAD greatly improves the constraints on in particular the estimated mass of \bpic b and the period of \bpic c, due to the increased temporal baseline obtained by the inclusion of this data. Furthermore, we investigated the effects of methodological choices in our RV estimator, and found that they have a weak systematic effect on the posterior distributions obtained. We chose to adopt one RV dataset and provide marginalized posteriors from a joint fit, including this adopted set of RV's. They are listed in Table \ref{tab:res_posteriors} and shown in Figures \ref{fig:res_mass_hist} and \ref{fig:res_period_hist}. Below, we list our main conclusion from this analysis. 

\begin{itemize}
    \item \textbf{Mass of \bpic b:} We find a mass of \bpic b of \MassBRV. This is larger than some previous estimates, with a substantially smaller uncertainty. We conclude that there is a considerable probability that this planet exceeds the deuterium-burning limit, but that this cannot be determined conclusively using mass measurements alone, as the deuterium limit depends on composition \citep{Spiegel2011}. We conclude that it is currently not possible to classify \bpic b a planet or as a brown dwarf with certainty. 
    \item  \textbf{Eccentricity of \bpic c:} We measure the eccentricity of \bpic c as \eccentricityCRV. This value is statistically marginally higher than previously estimated, and this has implications for studies that focus on the dynamical evolution of exocomets which rely on this planet's eccentricity \citep{Beust2024,Jaworska2026}.
    \item \textbf{Orbital parameters:} We constrain the periods, eccentricities, inclinations, longitudes of ascending nodes and arguments of periastra of \bpic b and c to a high precision. 
    \item \textbf{Stellar mass:} We measure the mass of the \bpic star to be \MassStarRV, a value consistent with literature values \citep[e.g.][]{Lacour2021}. 
    \item \textbf{Robustness:} We find that our measurements are robust against the type of data included in our analysis and methodological choices including priors, errors in the Hipparcos frame calibration, and offsets in the RV data. Historically, the mass of \bpic b has been particularly sensitive to inclusion of RV data \citep{Nielsen2020,Gravity2020,Feng2022}, but our analysis including a larger time-baseline is consistent with or without inclusion of stellar radial velocities.
    \item The astrometry data of Gaia DR4 combined with Hipparcos appear to contain a marginal signal of the reflex motion caused by the recently discovered outer planet \bpic d, providing a weak dynamical constraint on the planet's mass, with a 95\% credible upper limit of 4.0 M$_\text{Jup}$.
\end{itemize}

\section*{Acknowledgements}

This work has made use of data from the European Space Agency (ESA) mission
{\it Gaia} (\url{https://www.cosmos.esa.int/gaia}), processed by the {\it Gaia} Data Processing and Analysis Consortium (DPAC, \url{https://www.cosmos.esa.int/web/gaia/dpac/consortium}). Funding for the DPAC has been provided by national institutions, in particular the institutions participating in the {\it Gaia} Multilateral Agreement. This work was supported by the Swiss National Science Foundation (grant 200021-231596), eSSENCE (grant number eSSENCE@LU 9:3), the Swedish National Research Council (project number 2023-05307), and The Royal Physiographic Society. K.J. and B.T. acknowledge financial support from the Märta and Eric Holmberg Endowment. H.J.H., A.S. and A.N. acknowledge financial support from The Fund of the Walter Gyllenberg Foundation. B.T. acknowledges financial support from the Wenner-Gren Foundation (grant number \mbox{FT2025-0009}). A.J. acknowledges support from the Carlsberg Foundation, the Knut and Alice Wallenberg Foundation and the Swedish Research Council. This study made use of \verb|ExoPlanetLab 1.2.0| (Zenodo DOI 10.5281/zenodo.24833481). This work has made use of data from the Hipparcos mission (Credit: ESA), and the Hipparcos interactive data access tool by Floor van Leeuwen, Institute of Astronomy, Cambridge. In this study we have made use of Generative Artificial Intelligence (GAI) in finding, researching and analyzing literature, developing selected analysis functions, debugging code and choosing appropriate technical terminology. We certify that all written text in this manuscript is our own. H.J.H. acknowledges the lasting contributions by Brett M. Morris (Space Telescope Science Institute) in improving his software development practice. H.J.H. dedicates his contribution to this work to the memory of his brother Thjeu Hoeijmakers.

\section*{Data Availability}

 All data used in this study are publicly available. Reduced HARPS data are available in the ESO raw data archive. DR4 time-series astrometry is available via the Gaia ESA Archive. Hipparcos IAD data is available via the, Hipparcos-2 Catalog, accessible using the Hipparcos interactive data access tool by Floor van Leeuwen. High-contrast imaging data were previously published by \citet{Nielsen2020} and \citet{Lacour2021}.

\bibliographystyle{mnras}
\bibliography{biblio}

@ARTICLE{Fitzmaurice2026,
       author = {{Fitzmaurice}, Evan and {Stefansson}, Gudmundur and {Mahadevan}, Suvrath and {Im}, Haedam and {Millholland}, Sarah and {Fernandes}, Rachel B. and {Dattilo}, Anne and {Albrecht}, Simon H. and {Blake}, Cullen H. and {Curtis}, Olivia and et al.},
        title = "{The Closest Super-Eccentric Giant Planet: Dynamical History and Orbital Future of Gaia-3b}",
      journal = {arXiv e-prints},
         year = 2026,
        month = nov,
          eid = {arXiv:2611.14714},
        pages = {arXiv:2611.14714},
          doi = {10.48550/arXiv.2611.14714},
archivePrefix = {arXiv},
       eprint = {2611.14714},
 primaryClass = {astro-ph.EP},
       adsurl = {https://scixplorer.org/abs/2026arXiv261114714F}
}

@ARTICLE{Sozzetti2023,
       author = {{Sozzetti}, A. and {Pinamonti}, M. and {Damasso}, M. and {Desidera}, S. and {Biazzo}, K. and {Bonomo}, A.~S. and {Nardiello}, D. and {Gratton}, R. and {Lanza}, A.~F. and {Malavolta}, L. and et al.},
        title = "{The GAPS Programme at TNG. XLVII. A conundrum resolved: HIP 66074b/Gaia-3b characterised as a massive giant planet on a quasi-face-on and extremely elongated orbit}",
      journal = {\aap},
         year = 2023,
        month = sep,
       volume = {677},
          eid = {L15},
        pages = {L15},
          doi = {10.1051/0004-6361/202347329},
archivePrefix = {arXiv},
       eprint = {2307.08653},
 primaryClass = {astro-ph.EP},
       adsurl = {https://scixplorer.org/abs/2023A&A...677L..15S}
}

@article{Winn2022,
doi = {10.3847/1538-3881/ac9126},
url = {https://doi.org/10.3847/1538-3881/ac9126},
year = {2022},
month = {oct},
publisher = {The American Astronomical Society},
volume = {164},
number = {5},
pages = {196},
author = {Winn, Joshua N.},
title = {Joint Constraints on Exoplanetary Orbits from Gaia DR3 and Doppler Data},
journal = {The Astronomical Journal}
}

@article{Stefansson2025,
doi = {10.3847/1538-3881/ada9e1},
url = {https://doi.org/10.3847/1538-3881/ada9e1},
year = {2025},
month = {feb},
publisher = {The American Astronomical Society},
volume = {169},
number = {2},
pages = {107},
author = {Stefánsson, Gudmundur and Mahadevan, Suvrath and Winn, Joshua N. and Marcussen, Marcus L. and Kanodia, Shubham and Albrecht, Simon and Fitzmaurice, Evan and Mikulskytė, Onė and Cañas, Caleb I. and Espinoza-Retamal, Juan I. and Zwart, Yiri and Krolikowski, Daniel M. and Hotnisky, Andrew and Robertson, Paul and Alvarado-Montes, Jaime A. and Bender, Chad F. and Blake, Cullen H. and Callingham, J. R. and Cochran, William D. and Delamer, Megan and Diddams, Scott A. and Dong, Jiayin and Fernandes, Rachel B. and Giovinazzi, Mark R. and Halverson, Samuel and Libby-Roberts, Jessica and Logsdon, Sarah E. and McElwain, Michael W. and Ninan, Joe P. and Rajagopal, Jayadev and Reji, Varghese and Roy, Arpita and Schwab, Christian and Wright, Jason T.},
title = {Gaia-4b and 5b: Radial Velocity Confirmation of Gaia Astrometric Orbital Solutions Reveal a Massive Planet and a Brown Dwarf Orbiting Low-mass Stars},
journal = {The Astronomical Journal}
}

@ARTICLE{Benedict2002,
       author = {{Benedict}, G.~F. and {McArthur}, B.~E. and {Forveille}, T. and {Delfosse}, X. and {Nelan}, E. and {Butler}, R.~P. and {Spiesman}, W. and {Marcy}, G. and {Goldman}, B. and {Perrier}, C. and et al.},
        title = "{A Mass for the Extrasolar Planet Gliese 876b Determined from Hubble Space Telescope Fine Guidance Sensor 3 Astrometry and High-Precision Radial Velocities}",
      journal = {\apjl},
         year = 2002,
        month = dec,
       volume = {581},
       number = {2},
        pages = {L115-L118},
          doi = {10.1086/346073},
archivePrefix = {arXiv},
       eprint = {astro-ph/0212101},
 primaryClass = {astro-ph},
       adsurl = {https://scixplorer.org/abs/2002ApJ...581L.115B}
}

@article{Brandt2019,
doi = {10.3847/1538-3881/ab04a8},
url = {https://doi.org/10.3847/1538-3881/ab04a8},
year = {2019},
month = {sep},
publisher = {The American Astronomical Society},
volume = {158},
number = {4},
pages = {140},
author = {Brandt, Timothy D. and Dupuy, Trent J. and Bowler, Brendan P.},
title = {Precise Dynamical Masses of Directly Imaged Companions from Relative Astrometry, Radial Velocities, and Hipparcos–Gaia DR2 Accelerations},
journal = {The Astronomical Journal}
}

@article{Rickmann2022,
	author = {{Rickman, E. L.} and {Matthews, E.} and {Ceva, W.} and {Ségransan, D.} and {Brandt, G. M.} and {Zhang, H.} and {Brandt, T. D.} and {Forveille, T.} and {Hagelberg, J.} and {Udry, S.}},
	title = {Precise dynamical masses of new directly imaged companions from combining relative astrometry, radial velocities, and HIPPARCOS-Gaia eDR3 accelerations★★★},
	DOI= "10.1051/0004-6361/202244633",
	url= "https://doi.org/10.1051/0004-6361/202244633",
	journal = {A&A},
	year = 2022,
	volume = 668,
	pages = "A140",
}

@ARTICLE{DR3,
       author = {{Gaia Collaboration} and {Arenou}, F. and {Babusiaux}, C. and {Barstow}, M.~A. and {Faigler}, S. and {Jorissen}, A. and {Kervella}, P. and {Mazeh}, T. and {Mowlavi}, N. and {Panuzzo}, P. and et al.},
        title = "{Gaia Data Release 3. Stellar multiplicity, a teaser for the hidden treasure}",
      journal = {\aap},
         year = 2023,
        month = jun,
       volume = {674},
          eid = {A34},
        pages = {A34},
          doi = {10.1051/0004-6361/202243782},
archivePrefix = {arXiv},
       eprint = {2206.05595},
 primaryClass = {astro-ph.SR},
       adsurl = {https://scixplorer.org/abs/2023A&A...674A..34G}
}

@ARTICLE{Strand1951,
       author = {{Strand}, K. Aa.},
        title = "{The Orbit and Parallax of Procyon.}",
      journal = {\apj},
         year = 1951,
        month = jan,
       volume = {113},
        pages = {1},
          doi = {10.1086/145373},
       adsurl = {https://scixplorer.org/abs/1951ApJ...113....1S}
}

@article{Morbey1975,
doi = {10.1086/129828},
url = {https://doi.org/10.1086/129828},
year = {1975},
month = {oct},
publisher = {The Astronomical Society of the Pacific},
volume = {87},
number = {519},
pages = {689},
author = {Morbey, C. L.},
title = {A SYNTHESIS OF THE SOLUTIONS OF SPECTROSCOPIC AND VISUAL BINARY ORBITS},
journal = {Publications of the Astronomical Society of the Pacific}
}

@ARTICLE{Irwin1992,
       author = {{Irwin}, Alan W. and {Fletcher}, J.~M. and {Yang}, Stephenson L.~S. and {Walker}, G.~A.~H. and {Goodenough}, Cherie},
        title = "{The Orbit and Mass of Procyon}",
      journal = {\pasp},
         year = 1992,
        month = jul,
       volume = {104},
        pages = {489},
          doi = {10.1086/133022},
       adsurl = {https://scixplorer.org/abs/1992PASP..104..489I}
}

@article{Lindegren2018,
	author = {{Lindegren, L.} and {Hernández, J.} and {Bombrun, A.} and {Klioner, S.} and {Bastian, U.} and {Ramos-Lerate, M.} and {de Torres, A.} and {Steidelmüller, H.} and {Stephenson, C.} and {Hobbs, D.} and {Lammers, U.} and {Biermann, M.} and {Geyer, R.} and {Hilger, T.} and {Michalik, D.} and {Stampa, U.} and {McMillan, P.J.} and {Castañeda, J.} and {Clotet, M.} and {Comoretto, G.} and {Davidson, M.} and {Fabricius, C.} and {Gracia, G.} and {Hambly, N.C.} and {Hutton, A.} and {Mora, A.} and {Portell, J.} and {van Leeuwen, F.} and {Abbas, U.} and {Abreu, A.} and {Altmann, M.} and {Andrei, A.} and {Anglada, E.} and {Balaguer-Núñez, L.} and {Barache, C.} and {Becciani, U.} and {Bertone, S.} and {Bianchi, L.} and {Bouquillon, S.} and {Bourda, G.} and {Brüsemeister, T.} and {Bucciarelli, B.} and {Busonero, D.} and {Buzzi, R.} and {Cancelliere, R.} and {Carlucci, T.} and {Charlot, P.} and {Cheek, N.} and {Crosta, M.} and {Crowley, C.} and {de Bruijne, J.} and {de Felice, F.} and {Drimmel, R.} and {Esquej, P.} and {Fienga, A.} and {Fraile, E.} and {Gai, M.} and {Garralda, N.} and {González-Vidal, J.J.} and {Guerra, R.} and {Hauser, M.} and {Hofmann, W.} and {Holl, B.} and {Jordan, S.} and {Lattanzi, M.G.} and {Lenhardt, H.} and {Liao, S.} and {Licata, E.} and {Lister, T.} and {Löffler, W.} and {Marchant, J.} and {Martin-Fleitas, J.-M.} and {Messineo, R.} and {Mignard, F.} and {Morbidelli, R.} and {Poggio, E.} and {Riva, A.} and {Rowell, N.} and {Salguero, E.} and {Sarasso, M.} and {Sciacca, E.} and {Siddiqui, H.} and {Smart, R.L.} and {Spagna, A.} and {Steele, I.} and {Taris, F.} and {Torra, J.} and {van Elteren, A.} and {van Reeven, W.} and {Vecchiato, A.}},
	title = {Gaia Data Release 2 - The astrometric solution},
	DOI= "10.1051/0004-6361/201832727",
	url= "https://doi.org/10.1051/0004-6361/201832727",
	journal = {A&A},
	year = 2018,
	volume = 616,
	pages = "A2",
}

@article{Kiefer2021,
	author = {{Kiefer, F.} and {Hébrard, G.} and {Lecavelier des Etangs, A.} and {Martioli, E.} and {Dalal, S.} and {Vidal-Madjar, A.}},
	title = {Determining the true mass of radial-velocity exoplanets with Gaia - Nine planet candidates in the brown dwarf or stellar regime and 27 confirmed planets★},
	DOI= "10.1051/0004-6361/202039168",
	url= "https://doi.org/10.1051/0004-6361/202039168",
	journal = {A&A},
	year = 2021,
	volume = 645,
	pages = "A7",
}

@INPROCEEDINGS{Wildi2010,
       author = {{Wildi}, Fran{\c{c}}ois and {Pepe}, Francesco and {Chazelas}, Bruno and {Lo Curto}, Gaspare and {Lovis}, Ch.},
        title = "{A Fabry-Perot calibrator of the HARPS radial velocity spectrograph: performance report}",
    booktitle = {Ground-based and Airborne Instrumentation for Astronomy III},
         year = 2010,
       editor = {{McLean}, Ian S. and {Ramsay}, Suzanne K. and {Takami}, Hideki},
       series = {Society of Photo-Optical Instrumentation Engineers (SPIE) Conference Series},
       volume = {7735},
        month = jul,
          eid = {77354X},
        pages = {77354X},
          doi = {10.1117/12.857951},
       adsurl = {https://scixplorer.org/abs/2010SPIE.7735E..4XW}
}

@ARTICLE{Ehrenreich2011,
       author = {{Ehrenreich}, D. and {Lagrange}, A.-M. and {Bouchy}, F. and {Perrier}, C. and {H{\'e}brard}, G. and {Boisse}, I. and {Bonfils}, X. and {Arnold}, L. and {Delfosse}, X. and {Desort}, M. and et al.},
        title = "{SOPHIE velocimetry of Kepler transit candidates. I. Detection of the low-mass white dwarf KOI 74b}",
      journal = {\aap},
         year = 2011,
        month = jan,
       volume = {525},
          eid = {A85},
        pages = {A85},
          doi = {10.1051/0004-6361/201015729},
archivePrefix = {arXiv},
       eprint = {1009.1873},
 primaryClass = {astro-ph.SR},
       adsurl = {https://scixplorer.org/abs/2011A&A...525A..85E}
}

@INPROCEEDINGS{Daban2010,
       author = {{Daban}, Jean-Baptiste and {Gouvret}, Carole and {Guillot}, Tristan and {Agabi}, Abdelkrim and {Crouzet}, Nicolas and {Rivet}, Jean-Pierre and {Mekarnia}, Djamel and {Abe}, Lyu and {Bondoux}, Erick and {Fante{\"\i}-Caujolle}, Yan and et al.},
        title = "{ASTEP 400: a telescope designed for exoplanet transit detection from Dome C, Antarctica}",
    booktitle = {Ground-based and Airborne Telescopes III},
         year = 2010,
       editor = {{Stepp}, Larry M. and {Gilmozzi}, Roberto and {Hall}, Helen J.},
       series = {Society of Photo-Optical Instrumentation Engineers (SPIE) Conference Series},
       volume = {7733},
        month = jul,
          eid = {77334T},
        pages = {77334T},
          doi = {10.1117/12.854946},
       adsurl = {https://scixplorer.org/abs/2010SPIE.7733E..4TD}
}

@article{FM2017,
doi = {10.3847/1538-3881/aa9332},
url = {https://doi.org/10.3847/1538-3881/aa9332},
year = {2017},
month = {nov},
publisher = {The American Astronomical Society},
volume = {154},
number = {6},
pages = {220},
author = {Foreman-Mackey, Daniel and Agol, Eric and Ambikasaran, Sivaram and Angus, Ruth},
title = {Fast and Scalable Gaussian Process Modeling with Applications to Astronomical Time Series},
journal = {The Astronomical Journal}
}

@article{FM2018,
doi = {10.3847/2515-5172/aaaf6c},
url = {https://doi.org/10.3847/2515-5172/aaaf6c},
year = {2018},
month = {feb},
publisher = {The American Astronomical Society},
volume = {2},
number = {1},
pages = {31},
author = {Foreman-Mackey, Daniel},
title = {Scalable Backpropagation for Gaussian Processes using Celerite},
journal = {Research Notes of the AAS}
}

@ARTICLE{Zwintz2019,
       author = {{Zwintz}, K. and {Reese}, D.~R. and {Neiner}, C. and {Pigulski}, A. and {Kuschnig}, R. and {M{\"u}llner}, M. and {Zieba}, S. and {Abe}, L. and {Guillot}, T. and {Handler}, G. and et al.},
        title = "{Revisiting the pulsational characteristics of the exoplanet host star {\ensuremath{\beta}} Pictoris}",
      journal = {\aap},
         year = 2019,
        month = jul,
       volume = {627},
          eid = {A28},
        pages = {A28},
          doi = {10.1051/0004-6361/201834744},
archivePrefix = {arXiv},
       eprint = {1905.12545},
 primaryClass = {astro-ph.SR},
       adsurl = {https://scixplorer.org/abs/2019A&A...627A..28Z}
}

@article{Hoffman2014,
  author  = {Matthew D. Hoffman and Andrew Gelman},
  title   = {The No-U-Turn Sampler: Adaptively Setting Path Lengths in Hamiltonian Monte Carlo},
  journal = {Journal of Machine Learning Research},
  year    = {2014},
  volume  = {15},
  number  = {47},
  pages   = {1593--1623},
  url     = {http://jmlr.org/papers/v15/hoffman14a.html}
}

@misc{Phan2019,
      title={Composable Effects for Flexible and Accelerated Probabilistic Programming in NumPyro}, 
      author={Du Phan and Neeraj Pradhan and Martin Jankowiak},
      year={2019},
      eprint={1912.11554},
      archivePrefix={arXiv},
      primaryClass={stat.ML},
      url={https://arxiv.org/abs/1912.11554}, 
}

@ARTICLE{Baranne1996,
       author = {{Baranne}, A. and {Queloz}, D. and {Mayor}, M. and {Adrianzyk}, G. and {Knispel}, G. and {Kohler}, D. and {Lacroix}, D. and {Meunier}, J.-P. and {Rimbaud}, G. and {Vin}, A.},
        title = "{ELODIE: A spectrograph for accurate radial velocity measurements.}",
      journal = {\aaps},
         year = 1996,
        month = oct,
       volume = {119},
        pages = {373-390},
       adsurl = {https://scixplorer.org/abs/1996A&AS..119..373B}
}

@ARTICLE{Kenworthy2021,
       author = {{Kenworthy}, M.~A. and {Mellon}, S.~N. and {Bailey}, J.~I. and {Stuik}, R. and {Dorval}, P. and {Talens}, G.~J.~J. and {Crawford}, S.~R. and {Mamajek}, E.~E. and {Laginja}, I. and {Ireland}, M. and et al.},
        title = "{The {\ensuremath{\beta}} Pictoris b Hill sphere transit campaign. I. Photometric limits to dust and rings}",
      journal = {\aap},
         year = 2021,
        month = apr,
       volume = {648},
          eid = {A15},
        pages = {A15},
          doi = {10.1051/0004-6361/202040060},
archivePrefix = {arXiv},
       eprint = {2102.05672},
 primaryClass = {astro-ph.EP},
       adsurl = {https://scixplorer.org/abs/2021A&A...648A..15K}
}

@ARTICLE{Pepe2002,
       author = {{Pepe}, F. and {Mayor}, M. and {Galland}, F. and {Naef}, D. and {Queloz}, D. and {Santos}, N.~C. and {Udry}, S. and {Burnet}, M.},
        title = "{The CORALIE survey for southern extra-solar planets VII. Two short-period Saturnian companions to <ASTROBJ>HD 108147</ASTROBJ> and <ASTROBJ>HD 168746</ASTROBJ>}",
      journal = {\aap},
         year = 2002,
        month = jun,
       volume = {388},
        pages = {632-638},
          doi = {10.1051/0004-6361:20020433},
archivePrefix = {arXiv},
       eprint = {astro-ph/0202457},
 primaryClass = {astro-ph},
       adsurl = {https://scixplorer.org/abs/2002A&A...388..632P}
}

@article{Bingham2019,
  author  = {Eli Bingham and Jonathan P. Chen and Martin Jankowiak and Fritz Obermeyer and Neeraj Pradhan and Theofanis Karaletsos and Rohit Singh and Paul Szerlip and Paul Horsfall and Noah D. Goodman},
  title   = {Pyro: Deep Universal Probabilistic Programming},
  journal = {Journal of Machine Learning Research},
  year    = {2019},
  volume  = {20},
  number  = {28},
  pages   = {1--6},
  url     = {http://jmlr.org/papers/v20/18-403.html}
}

@ARTICLE{Mekarnia2017,
       author = {{M{\'e}karnia}, D. and {Chapellier}, E. and {Guillot}, T. and {Abe}, L. and {Agabi}, A. and {De Pra}, Y. and {Schmider}, F.-X. and {Zwintz}, K. and {Stevenson}, K.~B. and {Wang}, J.~J. and et al.},
        title = "{The {\ensuremath{\delta}} Scuti pulsations of {\ensuremath{\beta}} Pictoris as observed by ASTEP from Antarctica}",
      journal = {\aap},
         year = 2017,
        month = dec,
       volume = {608},
          eid = {L6},
        pages = {L6},
          doi = {10.1051/0004-6361/201732121},
archivePrefix = {arXiv},
       eprint = {1711.05604},
 primaryClass = {astro-ph.SR},
       adsurl = {https://scixplorer.org/abs/2017A&A...608L...6M}
}

@ARTICLE{Galland2005,
       author = {{Galland}, F. and {Lagrange}, A.-M. and {Udry}, S. and {Chelli}, A. and {Pepe}, F. and {Queloz}, D. and {Beuzit}, J.-L. and {Mayor}, M.},
        title = "{Extrasolar planets and brown dwarfs around A-F type stars. I. Performances of radial velocity measurements, first analyses of variations}",
      journal = {\aap},
         year = 2005,
        month = nov,
       volume = {443},
       number = {1},
        pages = {337-345},
          doi = {10.1051/0004-6361:20052938},
archivePrefix = {arXiv},
       eprint = {astro-ph/0509111},
 primaryClass = {astro-ph},
       adsurl = {https://scixplorer.org/abs/2005A&A...443..337G}
}

@ARTICLE{CHELLO,
       author = {{Chelli}, A.},
        title = "{Optimizing Doppler estimates for extrasolar planet detection. I. A specific algorithm for shifted spectra}",
      journal = {\aap},
         year = 2000,
        month = jun,
       volume = {358},
        pages = {L59-L62},
       adsurl = {https://scixplorer.org/abs/2000A&A...358L..59C}
}

@article{Kenworthy2026,
    author = {Kenworthy, Matthew A and Landman, Rico and Vanderburg, Andrew and Rodriguez, Joseph E and Birkby, Jayne L and Macias, Isabella and González Picos, Darío and Jenkins, Sydney A and Kleisioti, Elina and Stolker, Tomas and Koutalios, Ioannis},
    title = {Upper limits on exosatellites around β Pictoris b},
    journal = {Monthly Notices of the Royal Astronomical Society},
    volume = {549},
    number = {4},
    pages = {stag1060},
    year = {2026},
    month = {07},
    issn = {0035-8711},
    doi = {10.1093/mnras/stag1060},
    url = {https://doi.org/10.1093/mnras/stag1060},
    eprint = {https://academic.oup.com/mnras/article-pdf/549/4/stag1060/68483100/stag1060.pdf},
}

@ARTICLE{Macias2026,
       author = {{Macias}, Isabella and {Jenkins}, Sydney A. and {Vanderburg}, Andrew},
        title = "{First Astrometric Limits on Binary Planets and Exomoons Orbiting {\ensuremath{\beta}} Pictoris b}",
      journal = {\aj},
         year = 2026,
        month = mar,
       volume = {171},
       number = {3},
          eid = {197},
        pages = {197},
          doi = {10.3847/1538-3881/ae421c},
archivePrefix = {arXiv},
       eprint = {2512.00160},
 primaryClass = {astro-ph.EP},
       adsurl = {https://scixplorer.org/abs/2026AJ....171..197M}
}

@ARTICLE{LoCurto2015,
       author = {{Lo Curto}, G. and {Pepe}, F. and {Avila}, G. and {Boffin}, H. and {Bovay}, S. and {Chazelas}, B. and {Coffinet}, A. and {Fleury}, M. and {Hughes}, I. and {Lovis}, C. and et al.},
        title = "{HARPS Gets New Fibres After 12 Years of Operations}",
      journal = {The Messenger},
         year = 2015,
        month = dec,
       volume = {162},
        pages = {9-15},
       adsurl = {https://scixplorer.org/abs/2015Msngr.162....9L}
}

@article{Gray2006,
  year = {2006},
  month = {jun},
  publisher = {American Astronomical Society},
  volume = {132},
  number = {1},
  pages = {161--170},
  author = {R. O. Gray and C. J. Corbally and R. F. Garrison and M. T. McFadden and E. J. Bubar and C. E. McGahee and A. A. O{\textquotesingle}Donoghue and E. R. Knox},
  title = {Contributions to the Nearby Stars ({NStars}) Project: Spectroscopy of Stars Earlier than M0 within 40 pc--The Southern Sample},
  journal = {The Astronomical Journal},
}

@dataset{Ducati2002,
  author = {{Ducati}, J.~R.},
  title = {{VizieR Online Data Catalog: Stellar Photometry in Johnson's 11-color system (Ducati, 2002)}},
  howpublished = {VizieR On-line Data Catalog: II/237.  Originally published in: Departement of Astronomy, University of Wisconsin, Madison WI 53706 (2002)},
  year = {2002},
  month = aug,
  eid = {II/237},
  adsurl = {https://ui.adsabs.harvard.edu/abs/2002yCat.2237....0D},
}

@article{Crifo1997,
  author = {{Crifo}, F. and {Vidal-Madjar}, A. and {Lallement}, R. and {Ferlet}, R. and {Gerbaldi}, M.},
  title = {{{\ensuremath{\beta}} Pictoris revisited by Hipparcos. Star properties.}},
  journal = {\aap},
  year = {1997},
  month = apr,
  volume = {320},
  pages = {L29-L32},
  adsurl = {https://ui.adsabs.harvard.edu/abs/1997A&A...320L..29C},
}

@article{Aumann1985,
  author = {{Aumann}, H.~H.},
  title = {IRAS observations of matter around nearby stars.},
  journal = {Publications of the Astronomical Society of the Pacific},
  year = {1985},
  month = oct,
  volume = {97},
  pages = {885-891},
  doi = {10.1086/131620},
  adsurl = {https://ui.adsabs.harvard.edu/abs/1985PASP...97..885A},
}

@article{SmithandTerrile1984,
  author = {Bradford A. Smith  and Richard J. Terrile },
  title = {A Circumstellar Disk Around $\beta$ Pictoris},
  journal = {Science},
  volume = {226},
  number = {4681},
  pages = {1421-1424},
  year = {1984},
  doi = {10.1126/science.226.4681.1421},
  eprint = {https://www.science.org/doi/pdf/10.1126/science.226.4681.1421},
}

@inproceedings{Burrows1995,
  author = {{Burrows}, C.~J. and {Krist}, J.~E. and {Stapelfeldt}, K.~R. and {WFPC2 Investigation Definition Team}},
  title = {{HST Observations of the Beta Pictoris Circumstellar Disk}},
  booktitle = {American Astronomical Society Meeting Abstracts},
  year = {1995},
  series = {American Astronomical Society Meeting Abstracts},
  volume = {187},
  month = dec,
  eid = {32.05},
  pages = {32.05},
  adsurl = {https://ui.adsabs.harvard.edu/abs/1995AAS...187.3205B},
}

@ARTICLE{Mouillet1997,
       author = {{Mouillet}, D. and {Larwood}, J.~D. and {Papaloizou}, J.~C.~B. and {Lagrange}, A.~M.},
        title = "{A planet on an inclined orbit as an explanation of the warp in the beta Pictoris disc}",
      journal = {\mnras},
         year = 1997,
        month = dec,
       volume = {292},
       number = {4},
        pages = {896-904},
          doi = {10.1093/mnras/292.4.896},
archivePrefix = {arXiv},
       eprint = {astro-ph/9705100},
 primaryClass = {astro-ph},
       adsurl = {https://scixplorer.org/abs/1997MNRAS.292..896M}
}

@article{Lagrange2009,
  author = {{Lagrange}, A. M. and {Gratadour}, D. and {Chauvin}, G. and {Fusco}, T. and {Ehrenreich}, D. and {Mouillet}, D. and {Rousset}, G. and {Rouan}, D. and {Allard}, F. and {Gendron}, {\'E}. and {Charton}, J. and {Mugnier}, L. and {Rabou}, P. and {Montri}, J. and {Lacombe}, F.},
  title = {{A probable giant planet imaged in the {\ensuremath{\beta}} Pictoris disk. VLT/NaCo deep L'-band imaging}},
  journal = {\aap},
  year = {2009},
  month = jan,
  volume = {493},
  number = {2},
  pages = {L21-L25},
  doi = {10.1051/0004-6361:200811325},
  archiveprefix = {arXiv},
  eprint = {0811.3583},
  primaryclass = {astro-ph},
  adsurl = {https://ui.adsabs.harvard.edu/abs/2009A&A...493L..21L},
}

@article{Lagrange2010,
  year = {2010},
  month = {jul},
  publisher = {American Association for the Advancement of Science ({AAAS})},
  volume = {329},
  number = {5987},
  pages = {57--59},
  author = {A.-M. Lagrange and M. Bonnefoy and G. Chauvin and D. Apai and D. Ehrenreich and A. Boccaletti and D. Gratadour and D. Rouan and D. Mouillet and S. Lacour and M. Kasper},
  title = {A Giant Planet Imaged in the Disk of the Young Star $\beta$ Pictoris},
  journal = {Science},
}

@article{Lacour2021,
  author = {{Lacour}, S. and {Wang}, J.~J. and {Rodet}, L. and {Nowak}, M. and {Shangguan}, J. and {Beust}, H. and {Lagrange}, A. -M. and {Abuter}, R. et al.},
  title = {{The mass of {\ensuremath{\beta}} Pictoris c from {\ensuremath{\beta}} Pictoris b orbital motion}},
  journal = {\aap},
  year = {2021},
  month = oct,
  volume = {654},
  eid = {L2},
  pages = {L2},
  doi = {10.1051/0004-6361/202141889},
  archiveprefix = {arXiv},
  eprint = {2109.10671},
  primaryclass = {astro-ph.EP},
  adsurl = {https://ui.adsabs.harvard.edu/abs/2021A&A...654L...2L},
}

@ARTICLE{Gaia2016,
       author = {{Gaia Collaboration} and {Prusti}, T. and {de Bruijne}, J.~H.~J. and {Brown}, A.~G.~A. and {Vallenari}, A. and {Babusiaux}, C. and {Bailer-Jones}, C.~A.~L. and {Bastian}, U. and {Biermann}, M. and {Evans}, D.~W. and et al.},
        title = "{The Gaia mission}",
      journal = {\aap},
         year = 2016,
        month = nov,
       volume = {595},
          eid = {A1},
        pages = {A1},
          doi = {10.1051/0004-6361/201629272},
archivePrefix = {arXiv},
       eprint = {1609.04153},
 primaryClass = {astro-ph.IM},
       adsurl = {https://scixplorer.org/abs/2016A&A...595A...1G}
}

@ARTICLE{Sahlmann2026,
       author = {{Sahlmann}, J. and {Delisle}, J.-B. and {Holl}, B. and {S{\'e}gransan}, D. and {Sozzetti}, A. and {Pinamonti}, M. and {Barbato}, D. and {Barbieri}, A. and {Cantero}, C. and {Chritin}, M. and et al.},
        title = "{Gaia Data Release 4: Astrometric orbit determination for exoplanet discovery}",
      journal = {arXiv e-prints},
         year = 2026,
        month = dec,
          eid = {arXiv:2612.02820},
        pages = {arXiv:2612.02820},
archivePrefix = {arXiv},
       eprint = {2612.02820},
 primaryClass = {astro-ph.EP},
       adsurl = {https://scixplorer.org/abs/2026arXiv261202820S}
}

@article{Lagrange2019,
  author = {{Lagrange}, A. -M. and {Meunier}, Nad{\`e}ge and {Rubini}, Pascal and {Keppler}, Miriam and {Galland}, Franck and {Chapellier}, Eric and {Michel}, Eric and {Balona}, Luis and {Beust}, Herv{\'e} and {Guillot}, Tristan and {Grandjean}, Antoine and {Borgniet}, Simon and {M{\'e}karnia}, Djamel and {Wilson}, Paul Anthony and {Kiefer}, Flavien and {Bonnefoy}, Mickael and {Lillo-Box}, Jorge and {Pantoja}, Blake and {Jones}, Matias and {Iglesias}, Daniela Paz and {Rodet}, Laetitia and {Diaz}, Matias and {Zapata}, Abner and {Abe}, Lyu and {Schmider}, Fran{\c{c}}ois-Xavier},
  title = {{Evidence for an additional planet in the {\ensuremath{\beta}} Pictoris system}},
  journal = {Nature Astronomy},
  year = {2019},
  month = aug,
  volume = {3},
  pages = {1135-1142},
  doi = {10.1038/s41550-019-0857-1},
  adsurl = {https://ui.adsabs.harvard.edu/abs/2019NatAs...3.1135L},
}

@article{Nowak2020,
  author = {{Nowak}, M. and {Lacour}, S. and {Lagrange}, A. -M. et al.},
  title = {{Direct confirmation of the radial-velocity planet {\ensuremath{\beta}} Pictoris c}},
  journal = {\aap},
  year = {2020},
  month = oct,
  volume = {642},
  eid = {L2},
  pages = {L2},
  doi = {10.1051/0004-6361/202039039},
  archiveprefix = {arXiv},
  eprint = {2010.04442},
  primaryclass = {astro-ph.EP},
  adsurl = {https://ui.adsabs.harvard.edu/abs/2020A&A...642L...2N},
}

@ARTICLE{Lagrange2020,
       author = {{Lagrange}, A.~M. and {Rubini}, P. and {Nowak}, M. and {Lacour}, S. and {Grandjean}, A. and {Boccaletti}, A. and {Langlois}, M. and {Delorme}, P. and {Gratton}, R. and {Wang}, J. and et al.},
        title = "{Unveiling the {\ensuremath{\beta}} Pictoris system, coupling high contrast imaging, interferometric, and radial velocity data}",
      journal = {\aap},
         year = 2020,
        month = oct,
       volume = {642},
          eid = {A18},
        pages = {A18},
          doi = {10.1051/0004-6361/202038823},
       adsurl = {https://scixplorer.org/abs/2020A&A...642A..18L}
}

@misc{Hobbs2026,
      title={ExoPlanetLab: Bayesian orbit fitting of Gaia-DR4 epoch astrometry, radial velocities and relative astrometry}, 
      author={David Hobbs},
      year={2026},
      eprint={2611.13770},
      archivePrefix={arXiv},
      primaryClass={astro-ph.IM},
      url={https://arxiv.org/abs/2611.13770}, 
}

@article{Ferlet1987,
  author = {{Ferlet}, R. and {Hobbs}, L.~M. and {Vidal-Madjar}, A.},
  title = {{The beta Pictoris circumstellar disk. V. Time variations of the Ca II-K line.}},
  journal = {\aap},
  year = {1987},
  month = oct,
  volume = {185},
  pages = {267-270},
  adsurl = {https://ui.adsabs.harvard.edu/abs/1987A&A...185..267F},
}

@article{Kiefer2014,
  author = {{Kiefer}, F. and {Lecavelier des Etangs}, A. and {Boissier}, J. and {Vidal-Madjar}, A. and {Beust}, H. and {Lagrange}, A. -M. and {H{\'e}brard}, G. and {Ferlet}, R.},
  title = {{Two families of exocomets in the {\ensuremath{\beta}} Pictoris system}},
  journal = {\nat},
  year = {2014},
  month = oct,
  volume = {514},
  number = {7523},
  pages = {462-464},
  doi = {10.1038/nature13849},
  adsurl = {https://ui.adsabs.harvard.edu/abs/2014Natur.514..462K},
}

@article{Hoeijmakers2025,
  author = {{Hoeijmakers}, H.~J. and {Jaworska}, K.~P. and {Prinoth}, B.},
  title = {{Exocomets of {\ensuremath{\beta}} Pictoris: I. Exocomet destruction, sodium absorption and disk line variability in 17 years of HARPS observations}},
  journal = {\aap},
  year = {2025},
  month = aug,
  volume = {700},
  eid = {A239},
  pages = {A239},
  doi = {10.1051/0004-6361/202451594},
  archiveprefix = {arXiv},
  eprint = {2505.21625},
  primaryclass = {astro-ph.EP},
  adsurl = {https://ui.adsabs.harvard.edu/abs/2025A&A...700A.239H},
}

@article{Kondo1985,
  author = {{Kondo}, Y. and {Bruhweiler}, F.~C.},
  title = {{IUE observations of beta Pictoris : an IRAS candidate for a proto-planetary system.}},
  journal = {\apjl},
  year = {1985},
  month = apr,
  volume = {291},
  pages = {L1-L5},
  doi = {10.1086/184446},
  adsurl = {https://ui.adsabs.harvard.edu/abs/1985ApJ...291L...1K},
}

@article{Lagrange1987,
  author = {{Lagrange}, A.~M. and {Ferlet}, R. and {Vidal-Madjar}, A.},
  title = {{The beta Pictoris circumstellar disk. IV. Redshifted UV lines.}},
  journal = {\aap},
  year = {1987},
  month = feb,
  volume = {173},
  pages = {289-292},
  adsurl = {https://ui.adsabs.harvard.edu/abs/1987A&A...173..289L},
}

@article{Vidal-Madjar2017,
  author = {{Vidal-Madjar}, A. and {Kiefer}, F. and {Lecavelier des Etangs}, A. and {Bourrier}, V. and {Ehrenreich}, D. and {Ferlet}, R. and {H{\'e}brard}, G. and {Wilson}, P.~A.},
  title = {{Fe I in the {\ensuremath{\beta}} Pictoris circumstellar gas disk. I. Physical properties of the neutral iron gas}},
  journal = {\aap},
  year = {2017},
  month = nov,
  volume = {607},
  eid = {A25},
  pages = {A25},
  doi = {10.1051/0004-6361/201630040},
  archiveprefix = {arXiv},
  eprint = {1709.08170},
  primaryclass = {astro-ph.EP},
  adsurl = {https://ui.adsabs.harvard.edu/abs/2017A&A...607A..25V},
}

@article{Deleuil1993A,
  author = {{Deleuil}, M. and {Gry}, C. and {Lagrange-Henri}, A.-M. and {Vidal-Madjar}, A. and {Beust}, H. and {Ferlet}, R. and {Moos}, H.~W. and {Livengood}, T.~A. and {Ziskin}, D. and {Feldman}, P.~D.},
  title = {{The beta Pictoris circumstellar disk. XV. Highly ionized species near beta Pictoris.}},
  journal = {\aap},
  year = {1993},
  month = jan,
  volume = {267},
  pages = {187-193},
  adsurl = {https://ui.adsabs.harvard.edu/abs/1993A&A...267..187D},
}

@article{Roberge2000,
  author = {{Roberge}, A. and {Feldman}, P.~D. and {Lagrange}, A.~M. and {Vidal-Madjar}, A. and {Ferlet}, R. and {Jolly}, A. and {Lemaire}, J.~L. and {Rostas}, F.},
  title = {{High-Resolution Hubble Space Telescope STIS Spectra of C I and CO in the{\ensuremath{\beta}} Pictoris Circumstellar Disk}},
  journal = {\apj},
  year = {2000},
  month = aug,
  volume = {538},
  number = {2},
  pages = {904-910},
  doi = {10.1086/309157},
  archiveprefix = {arXiv},
  eprint = {astro-ph/0003446},
  primaryclass = {astro-ph},
  adsurl = {https://ui.adsabs.harvard.edu/abs/2000ApJ...538..904R},
}

@unknown{Vrignaud2026,
author = {Vrignaud, Théo and Etangs, Alain},
year = {2026},
month = {04},
pages = {},
title = {Volatile-rich exocomets in the inner $\beta$ Pictoris planetary system},
doi = {10.21203/rs.3.rs-9515646/v1}
}

@article{Zieba2029,
  author = {{Zieba}, S. and {Zwintz}, K. and {Kenworthy}, M.~A. and {Kennedy}, G.~M.},
  title = {{Transiting exocomets detected in broadband light by TESS in the {\ensuremath{\beta}} Pictoris system}},
  journal = {\aap},
  year = {2019},
  month = may,
  volume = {625},
  eid = {L13},
  pages = {L13},
  doi = {10.1051/0004-6361/201935552},
  archiveprefix = {arXiv},
  eprint = {1903.11071},
  primaryclass = {astro-ph.SR},
  adsurl = {https://ui.adsabs.harvard.edu/abs/2019A&A...625L..13Z},
}

@article{Kenworthy2025,
  author = {{Kenworthy}, M.~A. and {de Mooij}, E. and {Brandeker}, A. and {Opitom}, C. and {Kiefer}, F. and {Fitzsimmons}, A.},
  title = {{Upper limits on CN from exocomets transiting {\ensuremath{\beta}} Pictoris}},
  journal = {\aap},
  year = {2025},
  month = jun,
  volume = {698},
  eid = {A10},
  pages = {A10},
  doi = {10.1051/0004-6361/202554073},
  archiveprefix = {arXiv},
  eprint = {2504.14299},
  primaryclass = {astro-ph.EP},
  adsurl = {https://ui.adsabs.harvard.edu/abs/2025A&A...698A..10K},
}

@article{Rodet2024,
  author = {{Rodet}, Laetitia and {Lai}, Dong},
  title = {{Planet-driven scatterings of planetesimals into a star: probability, time-scale, and applications}},
  journal = {\mnras},
  year = {2024},
  month = feb,
  volume = {527},
  number = {4},
  pages = {11664-11684},
  doi = {10.1093/mnras/stad3905},
  archiveprefix = {arXiv},
  eprint = {2308.10326},
  primaryclass = {astro-ph.EP},
  adsurl = {https://ui.adsabs.harvard.edu/abs/2024MNRAS.52711664R},
}

@article{Beust2024,
  author = {{Beust}, H. and {Milli}, J. and {Morbidelli}, A. and {Lacour}, S. and {Lagrange}, A. -M. and {Chauvin}, G. and {Bonnefoy}, M. and {Wang}, J.},
  title = {{Dynamics of the {\ensuremath{\beta}} Pictoris planetary system and its falling evaporating bodies}},
  journal = {\aap},
  year = {2024},
  month = mar,
  volume = {683},
  eid = {A89},
  pages = {A89},
  doi = {10.1051/0004-6361/202348203},
  archiveprefix = {arXiv},
  eprint = {2401.00715},
  primaryclass = {astro-ph.EP},
  adsurl = {https://ui.adsabs.harvard.edu/abs/2024A&A...683A..89B},
}

@article{Jaworska2026,
  author = {{Jaworska}, K.~P. and {Hoeijmakers}, H.~J.},
  title = {{Exocomets of {\ensuremath{\beta}} Pictoris: II. Two dynamical families of exocomets simulated with REBOUND}},
  journal = {\aap},
  year = {2026},
  month = mar,
  volume = {708},
  eid = {A59},
  pages = {A59},
  doi = {10.1051/0004-6361/202556139},
  archiveprefix = {arXiv},
  eprint = {2603.05600},
  primaryclass = {astro-ph.EP},
  adsurl = {https://ui.adsabs.harvard.edu/abs/2026A&A...708A..59J},
}

@ARTICLE{Vandal2020,
       author = {{Vandal}, Thomas and {Rameau}, Julien and {Doyon}, Ren{\'e}},
        title = "{Dynamical Mass Estimates of the {\ensuremath{\beta}} Pictoris Planetary System through Gaussian Process Stellar Activity Modeling}",
      journal = {\aj},
         year = 2020,
        month = nov,
       volume = {160},
       number = {5},
          eid = {243},
        pages = {243},
          doi = {10.3847/1538-3881/abba30},
archivePrefix = {arXiv},
       eprint = {2009.09276},
 primaryClass = {astro-ph.EP},
       adsurl = {https://scixplorer.org/abs/2020AJ....160..243V}
}

@ARTICLE{Perryman2014,
       author = {{Perryman}, Michael and {Hartman}, Joel and {Bakos}, G{\'a}sp{\'a}r {\'A}. and {Lindegren}, Lennart},
        title = "{Astrometric Exoplanet Detection with Gaia}",
      journal = {\apj},
         year = 2014,
        month = dec,
       volume = {797},
       number = {1},
          eid = {14},
        pages = {14},
          doi = {10.1088/0004-637X/797/1/14},
archivePrefix = {arXiv},
       eprint = {1411.1173},
 primaryClass = {astro-ph.EP},
       adsurl = {https://scixplorer.org/abs/2014ApJ...797...14P}
}

@BOOK{vanLeeuwen2007,
       author = {{van Leeuwen}, Floor},
        title = "{Hipparcos, the New Reduction of the Raw Data}",
         year = 2007,
       volume = {350},
          doi = {10.1007/978-1-4020-6342-8},
          series    = {Astrophysics and Space Science Library},
       adsurl = {https://scixplorer.org/abs/2007ASSL..350.....V}
}

@ARTICLE{Andrews2019,
       author = {{Andrews}, Jeff J. and {Breivik}, Katelyn and {Chatterjee}, Sourav},
        title = "{Weighing the Darkness: Astrometric Mass Measurement of Hidden Stellar Companions Using Gaia}",
      journal = {\apj},
         year = 2019,
        month = nov,
       volume = {886},
       number = {1},
          eid = {68},
        pages = {68},
          doi = {10.3847/1538-4357/ab441f},
archivePrefix = {arXiv},
       eprint = {1909.05606},
 primaryClass = {astro-ph.SR},
       adsurl = {https://scixplorer.org/abs/2019ApJ...886...68A}
}

@ARTICLE{Nielsen2020,
       author = {{Nielsen}, Eric L. and {De Rosa}, Robert J. and {Wang}, Jason J. and {Sahlmann}, Johannes and {Kalas}, Paul and {Duch{\^e}ne}, Gaspard and {Rameau}, Julien and {Marley}, Mark S. and {Saumon}, Didier and {Macintosh}, Bruce and et al.},
        title = "{The Gemini Planet Imager Exoplanet Survey: Dynamical Mass of the Exoplanet {\ensuremath{\beta}} Pictoris b from Combined Direct Imaging and Astrometry}",
      journal = {\aj},
         year = 2020,
        month = feb,
       volume = {159},
       number = {2},
          eid = {71},
        pages = {71},
          doi = {10.3847/1538-3881/ab5b92},
archivePrefix = {arXiv},
       eprint = {1911.11273},
 primaryClass = {astro-ph.EP},
       adsurl = {https://scixplorer.org/abs/2020AJ....159...71N}
}

@ARTICLE{Brandt2021,
       author = {{Brandt}, G. Mirek and {Brandt}, Timothy D. and {Dupuy}, Trent J. and {Li}, Yiting and {Michalik}, Daniel},
        title = "{Precise Dynamical Masses and Orbital Fits for {\ensuremath{\beta}} Pic b and {\ensuremath{\beta}} Pic c}",
      journal = {\aj},
         year = 2021,
        month = apr,
       volume = {161},
       number = {4},
          eid = {179},
        pages = {179},
          doi = {10.3847/1538-3881/abdc2e},
archivePrefix = {arXiv},
       eprint = {2011.06215},
 primaryClass = {astro-ph.EP},
       adsurl = {https://scixplorer.org/abs/2021AJ....161..179B}
}

@ARTICLE{Feng2022,
       author = {{Feng}, Fabo and {Butler}, R. Paul and {Vogt}, Steven S. and {Clement}, Matthew S. and {Tinney}, C.~G. and {Cui}, Kaiming and {Aizawa}, Masataka and {Jones}, Hugh R.~A. and {Bailey}, J. and {Burt}, Jennifer and et al.},
        title = "{3D Selection of 167 Substellar Companions to Nearby Stars}",
      journal = {\apjs},
         year = 2022,
        month = sep,
       volume = {262},
       number = {1},
          eid = {21},
        pages = {21},
          doi = {10.3847/1538-4365/ac7e57},
archivePrefix = {arXiv},
       eprint = {2208.12720},
 primaryClass = {astro-ph.EP},
       adsurl = {https://scixplorer.org/abs/2022ApJS..262...21F}
}

@ARTICLE{Snellen2018,
       author = {{Snellen}, I.~A.~G. and {Brown}, A.~G.~A.},
        title = "{The mass of the young planet Beta Pictoris b through the astrometric motion of its host star}",
      journal = {Nature Astronomy},
         year = 2018,
        month = aug,
       volume = {2},
        pages = {883-886},
          doi = {10.1038/s41550-018-0561-6},
archivePrefix = {arXiv},
       eprint = {1808.06257},
 primaryClass = {astro-ph.EP},
       adsurl = {https://scixplorer.org/abs/2018NatAs...2..883S}
}

@ARTICLE{Sutlieff2026,
       author = {{Sutlieff}, Ben J. and {Bonse}, Markus J. and {Christiaens}, Valentin and {Fontanive}, Cl{\'e}mence and {Matthews}, Elisabeth C. and {Parker}, Luke T. and {Pearce}, Tim D. and {Birkby}, Jayne L. and {Biller}, Beth A. and {Dupuy}, Trent J. and et al.},
        title = "{Direct Imaging Discovery of Giant Exoplanet {\ensuremath{\beta}} Pictoris d: A Decade-long Game of Hide-and-seek}",
      journal = {\apjl},
         year = 2026,
        month = jul,
       volume = {1006},
       number = {1},
          eid = {L10},
        pages = {L10},
          doi = {10.3847/2041-8213/ae80a0},
archivePrefix = {arXiv},
       eprint = {2606.23801},
 primaryClass = {astro-ph.EP},
       adsurl = {https://scixplorer.org/abs/2026ApJ..1006L..10S}
}

@ARTICLE{Gibbs2026,
       author = {{Gibbs}, Aidan and {Ruffio}, Jean-Baptiste and {Bidot}, Alexis and {Barman}, Travis S. and {Do {\'O}}, Clarissa R. and {Konopacky}, Quinn M. and {Perrin}, Marshall D. and {Baburaj}, Aneesh and {Dacus}, Beck and {Macintosh}, Bruce and et al.},
        title = "{Discovery of an Exterior Third Planet Orbiting {\ensuremath{\beta}} Pictoris}",
      journal = {\apjl},
         year = 2026,
        month = jul,
       volume = {1006},
       number = {1},
          eid = {L11},
        pages = {L11},
          doi = {10.3847/2041-8213/ae801b},
archivePrefix = {arXiv},
       eprint = {2606.23789},
 primaryClass = {astro-ph.EP},
       adsurl = {https://scixplorer.org/abs/2026ApJ..1006L..11G}
}

@ARTICLE{Torres2026,
       author = {{Torres}, S. and {Gragera-M{\'a}s}, J.~L. and {Mustill}, A.~J. and {Villaver}, E.},
        title = "{The Birth of Minor-Body Populations in the $β$ Pictoris System I: The First 25 Myr}",
      journal = {arXiv e-prints},
         year = 2026,
        month = sep,
          eid = {arXiv:2609.21125},
        pages = {arXiv:2609.21125},
          doi = {10.48550/arXiv.2609.21125},
archivePrefix = {arXiv},
       eprint = {2609.21125},
 primaryClass = {astro-ph.EP},
       adsurl = {https://scixplorer.org/abs/2026arXiv260921125T}
}

@article{Gravity2020,
  author = {{GRAVITY Collaboration} and {Nowak}, M. and {Lacour}, S. and {Molli{\`e}re}, P. and {Wang}, J. and {Charnay}, B. and {van Dishoeck}, E.~F. and {Abuter}, R. and {Amorim}, A. and {Berger}, J.~P. and {Beust}, H. and {Bonnefoy}, M. and {Bonnet}, H. and {Brandner}, W. and {Buron}, A. and {Cantalloube}, F. and {Collin}, C. and {Chapron}, F. and {Cl{\'e}net}, Y. and {Coud{\'e} Du Foresto}, V. and {de Zeeuw}, P.~T. and {Dembet}, R. and {Dexter}, J. and {Duvert}, G. and {Eckart}, A. and {Eisenhauer}, F. and {F{\"o}rster Schreiber}, N.~M. and {F{\'e}dou}, P. and {Garcia Lopez}, R. and {Gao}, F. and {Gendron}, E. and {Genzel}, R. and {Gillessen}, S. and {Hau{\ss}mann}, F. and {Henning}, T. and {Hippler}, S. and {Hubert}, Z. and {Jocou}, L. and {Kervella}, P. and {Lagrange}, A.-M. and {Lapeyr{\`e}re}, V. and {Le Bouquin}, J.-B. and {L{\'e}na}, P. and {Maire}, A.-L. and {Ott}, T. and {Paumard}, T. and {Paladini}, C. and {Perraut}, K. and {Perrin}, G. and {Pueyo}, L. and {Pfuhl}, O. and {Rabien}, S. and {Rau}, C. and {Rodr{\'\i}guez-Coira}, G. and {Rousset}, G. and {Scheithauer}, S. and {Shangguan}, J. and {Straub}, O. and {Straubmeier}, C. and {Sturm}, E. and {Tacconi}, L.~J. and {Vincent}, F. and {Widmann}, F. and {Wieprecht}, E. and {Wiezorrek}, E. and {Woillez}, J. and {Yazici}, S. and {Ziegler}, D.},
  title = {{Peering into the formation history of {\ensuremath{\beta}} Pictoris b with VLTI/GRAVITY long-baseline interferometry}},
  journal = {\aap},
  year = {2020},
  month = jan,
  volume = {633},
  eid = {A110},
  pages = {A110},
  doi = {10.1051/0004-6361/201936898},
  archiveprefix = {arXiv},
  eprint = {1912.04651},
  primaryclass = {astro-ph.EP},
  adsurl = {https://ui.adsabs.harvard.edu/abs/2020A&A...633A.110G},
}

@ARTICLE{GaiaCollaboration2026,
       author = {{Gaia Collaboration} and {Brown}, A.~G.~A. and {Vallenari}, A. and {Sahlmann}, J. and {de Bruijne}, J.~H.~J. and {Prusti}, T. and {Arenou}, F. and {Babusiaux}, C. and {Bakker}, J. and {Barbier}, A. and et al.},
        title = "{Gaia Data Release 4. Content and Properties}",
      journal = {arXiv e-prints},
         year = 2026,
        month = dec,
          eid = {arXiv:2612.06191},
        pages = {arXiv:2612.06191},
          doi = {10.48550/arXiv.2612.06191},
archivePrefix = {arXiv},
       eprint = {2612.06191},
 primaryClass = {astro-ph.IM},
       adsurl = {https://scixplorer.org/abs/2026arXiv261206191G}
}

@book{Green1985,
  place = {Cambridge},
  title = {Spherical astronomy},
  publisher = {Cambridge Univ. Pr},
  author = {Green, Robin M.},
  year = {1985},
}

@ARTICLE{Thiele1883,
       author = {{Thiele}, Thorvald Nicolai},
        title = "{Neue Methode zur Berechung von Doppelsternbahnen}",
      journal = {Astronomische Nachrichten},
         year = 1883,
        month = jan,
       volume = {104},
        pages = {245},
       adsurl = {https://scixplorer.org/abs/1883AN....104..245T}
}

@ARTICLE{vandenBos1926,
       author = {{van den Bos}, W.~H.},
        title = "{Orbital Elements of Binary Stars}",
      journal = {Circular of the Union Observatory Johannesburg},
         year = 1926,
        month = feb,
       volume = {68},
        pages = {352-359},
       adsurl = {https://scixplorer.org/abs/1926CiUO...68..352V}
}

@ARTICLE{Brandt2023,
       author = {{Brandt}, G. Mirek and {Michalik}, Daniel and {Brandt}, Timothy D.},
        title = "{Statistical properties of Hipparcos 2, caveats on its use, and a recalibration of the intermediate astrometric data}",
      journal = {RAS Techniques and Instruments},
         year = 2023,
        month = jan,
       volume = {2},
       number = {1},
        pages = {218-230},
          doi = {10.1093/rasti/rzad011},
       adsurl = {https://scixplorer.org/abs/2023RASTI...2..218B}
}

@ARTICLE{Lagrange2012,
       author = {{Lagrange}, A.-M. and {De Bondt}, K. and {Meunier}, N. and {Sterzik}, M. and {Beust}, H. and {Galland}, F.},
        title = "{Constraints on planets around {\ensuremath{\beta}} Pic with Harps radial velocity data}",
      journal = {\aap},
         year = 2012,
        month = jun,
       volume = {542},
          eid = {A18},
        pages = {A18},
          doi = {10.1051/0004-6361/201117985},
archivePrefix = {arXiv},
       eprint = {1202.2579},
 primaryClass = {astro-ph.SR},
       adsurl = {https://scixplorer.org/abs/2012A&A...542A..18L}
}

@ARTICLE{Koen2003,
       author = {{Koen}, C. and {Balona}, L.~A. and {Khadaroo}, K. and {Lane}, I. and {Prinsloo}, A. and {Smith}, B. and {Laney}, C.~D.},
        title = "{Pulsations in {\ensuremath{\beta}} Pictoris}",
      journal = {\mnras},
         year = 2003,
        month = oct,
       volume = {344},
       number = {4},
        pages = {1250-1256},
          doi = {10.1046/j.1365-8711.2003.06912.x},
       adsurl = {https://scixplorer.org/abs/2003MNRAS.344.1250K}
}

@ARTICLE{Virtanen2020,
  author  = {Virtanen, Pauli and Gommers, Ralf and Oliphant, Travis E. and
            Haberland, Matt and Reddy, Tyler and Cournapeau, David and
            Burovski, Evgeni and Peterson, Pearu and Weckesser, Warren and
            Bright, Jonathan and {van der Walt}, St{\'e}fan J. and
            Brett, Matthew and Wilson, Joshua and Millman, K. Jarrod and
            Mayorov, Nikolay and Nelson, Andrew R. J. and Jones, Eric and
            Kern, Robert and Larson, Eric and Carey, C J and
            Polat, {\.I}lhan and Feng, Yu and Moore, Eric W. and
            {VanderPlas}, Jake and Laxalde, Denis and Perktold, Josef and
            Cimrman, Robert and Henriksen, Ian and Quintero, E. A. and
            Harris, Charles R. and Archibald, Anne M. and
            Ribeiro, Ant{\^o}nio H. and Pedregosa, Fabian and
            {van Mulbregt}, Paul and {SciPy 1.0 Contributors}},
  title   = {{{SciPy} 1.0: Fundamental Algorithms for Scientific
            Computing in Python}},
  journal = {Nature Methods},
  year    = {2020},
  volume  = {17},
  pages   = {261--272},
  adsurl  = {https://rdcu.be/b08Wh},
  doi     = {10.1038/s41592-019-0686-2},
}

@Article{harris2020,
 title         = {Array programming with {NumPy}},
 author        = {Charles R. Harris and K. Jarrod Millman and St{\'{e}}fan J.
                 van der Walt and Ralf Gommers and Pauli Virtanen and David
                 Cournapeau and Eric Wieser and Julian Taylor and Sebastian
                 Berg and Nathaniel J. Smith and Robert Kern and Matti Picus
                 and Stephan Hoyer and Marten H. van Kerkwijk and Matthew
                 Brett and Allan Haldane and Jaime Fern{\'{a}}ndez del
                 R{\'{i}}o and Mark Wiebe and Pearu Peterson and Pierre
                 G{\'{e}}rard-Marchant and Kevin Sheppard and Tyler Reddy and
                 Warren Weckesser and Hameer Abbasi and Christoph Gohlke and
                 Travis E. Oliphant},
 year          = {2020},
 month         = sep,
 journal       = {Nature},
 volume        = {585},
 number        = {7825},
 pages         = {357--362},
 doi           = {10.1038/s41586-020-2649-2},
 publisher     = {Springer Science and Business Media {LLC}},
 url           = {https://doi.org/10.1038/s41586-020-2649-2}
}

@article{astropy2013,
        Adsurl = {https://adsabs.harvard.edu/abs/2013A%26A...558A..33A},
        Archiveprefix = {arXiv},
        Author = {{Astropy Collaboration} and {Robitaille}, T.~P. and {Tollerud}, E.~J. and {Greenfield}, P. and {Droettboom}, M. and {Bray}, E. and {Aldcroft}, T. and {Davis}, M. and {Ginsburg}, A. and {Price-Whelan}, A.~M. and {Kerzendorf}, W.~E. and {Conley}, A. and {Crighton}, N. and {Barbary}, K. and {Muna}, D. and {Ferguson}, H. and {Grollier}, F. and {Parikh}, M.~M. and {Nair}, P.~H. and {Unther}, H.~M. and {Deil}, C. and {Woillez}, J. and {Conseil}, S. and {Kramer}, R. and {Turner}, J.~E.~H. and {Singer}, L. and {Fox}, R. and {Weaver}, B.~A. and {Zabalza}, V. and {Edwards}, Z.~I. and {Azalee Bostroem}, K. and {Burke}, D.~J. and {Casey}, A.~R. and {Crawford}, S.~M. and {Dencheva}, N. and {Ely}, J. and {Jenness}, T. and {Labrie}, K. and {Lim}, P.~L. and {Pierfederici}, F. and {Pontzen}, A. and {Ptak}, A. and {Refsdal}, B. and {Servillat}, M. and {Streicher}, O.},
        Doi = {10.1051/0004-6361/201322068},
        Eid = {A33},
        Eprint = {1307.6212},
        Journal = {\aap},
        Month = oct,
        Pages = {A33},
        Primaryclass = {astro-ph.IM},
        Title = {{Astropy: A community Python package for astronomy}},
        Volume = 558,
        Year = 2013}

@ARTICLE{astropy2018,
               author = {{Astropy Collaboration} and {Price-Whelan}, A.~M. and
                 {Sip{\H{o}}cz}, B.~M. and {G{\"u}nther}, H.~M. and {Lim}, P.~L. and
                 {Crawford}, S.~M. and {Conseil}, S. and {Shupe}, D.~L. and
                 {Craig}, M.~W. and {Dencheva}, N. and {Ginsburg}, A. and {Vand
                erPlas}, J.~T. and {Bradley}, L.~D. and {P{\'e}rez-Su{\'a}rez}, D. and
                 {de Val-Borro}, M. and {Aldcroft}, T.~L. and {Cruz}, K.~L. and
                 {Robitaille}, T.~P. and {Tollerud}, E.~J. and {Ardelean}, C. and
                 {Babej}, T. and {Bach}, Y.~P. and {Bachetti}, M. and {Bakanov}, A.~V. and
                 {Bamford}, S.~P. and {Barentsen}, G. and {Barmby}, P. and
                 {Baumbach}, A. and {Berry}, K.~L. and {Biscani}, F. and {Boquien}, M. and
                 {Bostroem}, K.~A. and {Bouma}, L.~G. and {Brammer}, G.~B. and
                 {Bray}, E.~M. and {Breytenbach}, H. and {Buddelmeijer}, H. and
                 {Burke}, D.~J. and {Calderone}, G. and {Cano Rodr{\'\i}guez}, J.~L. and
                 {Cara}, M. and {Cardoso}, J.~V.~M. and {Cheedella}, S. and {Copin}, Y. and
                 {Corrales}, L. and {Crichton}, D. and {D'Avella}, D. and {Deil}, C. and
                 {Depagne}, {\'E}. and {Dietrich}, J.~P. and {Donath}, A. and
                 {Droettboom}, M. and {Earl}, N. and {Erben}, T. and {Fabbro}, S. and
                 {Ferreira}, L.~A. and {Finethy}, T. and {Fox}, R.~T. and
                 {Garrison}, L.~H. and {Gibbons}, S.~L.~J. and {Goldstein}, D.~A. and
                 {Gommers}, R. and {Greco}, J.~P. and {Greenfield}, P. and
                 {Groener}, A.~M. and {Grollier}, F. and {Hagen}, A. and {Hirst}, P. and
                 {Homeier}, D. and {Horton}, A.~J. and {Hosseinzadeh}, G. and {Hu}, L. and
                 {Hunkeler}, J.~S. and {Ivezi{\'c}}, {\v{Z}}. and {Jain}, A. and
                 {Jenness}, T. and {Kanarek}, G. and {Kendrew}, S. and {Kern}, N.~S. and
                 {Kerzendorf}, W.~E. and {Khvalko}, A. and {King}, J. and {Kirkby}, D. and
                 {Kulkarni}, A.~M. and {Kumar}, A. and {Lee}, A. and {Lenz}, D. and
                 {Littlefair}, S.~P. and {Ma}, Z. and {Macleod}, D.~M. and
                 {Mastropietro}, M. and {McCully}, C. and {Montagnac}, S. and
                 {Morris}, B.~M. and {Mueller}, M. and {Mumford}, S.~J. and {Muna}, D. and
                 {Murphy}, N.~A. and {Nelson}, S. and {Nguyen}, G.~H. and
                 {Ninan}, J.~P. and {N{\"o}the}, M. and {Ogaz}, S. and {Oh}, S. and
                 {Parejko}, J.~K. and {Parley}, N. and {Pascual}, S. and {Patil}, R. and
                 {Patil}, A.~A. and {Plunkett}, A.~L. and {Prochaska}, J.~X. and
                 {Rastogi}, T. and {Reddy Janga}, V. and {Sabater}, J. and
                 {Sakurikar}, P. and {Seifert}, M. and {Sherbert}, L.~E. and
                 {Sherwood-Taylor}, H. and {Shih}, A.~Y. and {Sick}, J. and
                 {Silbiger}, M.~T. and {Singanamalla}, S. and {Singer}, L.~P. and
                 {Sladen}, P.~H. and {Sooley}, K.~A. and {Sornarajah}, S. and
                 {Streicher}, O. and {Teuben}, P. and {Thomas}, S.~W. and
                 {Tremblay}, G.~R. and {Turner}, J.~E.~H. and {Terr{\'o}n}, V. and
                 {van Kerkwijk}, M.~H. and {de la Vega}, A. and {Watkins}, L.~L. and
                 {Weaver}, B.~A. and {Whitmore}, J.~B. and {Woillez}, J. and
                 {Zabalza}, V. and {Astropy Contributors}},
                title = "{The Astropy Project: Building an Open-science Project and Status of the v2.0 Core Package}",
              journal = {\aj},
                 year = 2018,
                month = sep,
               volume = {156},
               number = {3},
                  eid = {123},
                pages = {123},
                  doi = {10.3847/1538-3881/aabc4f},
        archivePrefix = {arXiv},
               eprint = {1801.02634},
         primaryClass = {astro-ph.IM},
               adsurl = {https://ui.adsabs.harvard.edu/abs/2018AJ....156..123A}
        }

@ARTICLE{astropy2022,
               author = {{Astropy Collaboration} and {Price-Whelan}, Adrian M. and {Lim}, Pey Lian and {Earl}, Nicholas and {Starkman}, Nathaniel and {Bradley}, Larry and {Shupe}, David L. and {Patil}, Aarya A. and {Corrales}, Lia and {Brasseur}, C.~E. and {N{"o}the}, Maximilian and {Donath}, Axel and {Tollerud}, Erik and {Morris}, Brett M. and {Ginsburg}, Adam and {Vaher}, Eero and {Weaver}, Benjamin A. and {Tocknell}, James and {Jamieson}, William and {van Kerkwijk}, Marten H. and {Robitaille}, Thomas P. and {Merry}, Bruce and {Bachetti}, Matteo and {G{"u}nther}, H. Moritz and {Aldcroft}, Thomas L. and {Alvarado-Montes}, Jaime A. and {Archibald}, Anne M. and {B{'o}di}, Attila and {Bapat}, Shreyas and {Barentsen}, Geert and {Baz{'a}n}, Juanjo and {Biswas}, Manish and {Boquien}, M{'e}d{'e}ric and {Burke}, D.~J. and {Cara}, Daria and {Cara}, Mihai and {Conroy}, Kyle E. and {Conseil}, Simon and {Craig}, Matthew W. and {Cross}, Robert M. and {Cruz}, Kelle L. and {D'Eugenio}, Francesco and {Dencheva}, Nadia and {Devillepoix}, Hadrien A.~R. and {Dietrich}, J{"o}rg P. and {Eigenbrot}, Arthur Davis and {Erben}, Thomas and {Ferreira}, Leonardo and {Foreman-Mackey}, Daniel and {Fox}, Ryan and {Freij}, Nabil and {Garg}, Suyog and {Geda}, Robel and {Glattly}, Lauren and {Gondhalekar}, Yash and {Gordon}, Karl D. and {Grant}, David and {Greenfield}, Perry and {Groener}, Austen M. and {Guest}, Steve and {Gurovich}, Sebastian and {Handberg}, Rasmus and {Hart}, Akeem and {Hatfield-Dodds}, Zac and {Homeier}, Derek and {Hosseinzadeh}, Griffin and {Jenness}, Tim and {Jones}, Craig K. and {Joseph}, Prajwel and {Kalmbach}, J. Bryce and {Karamehmetoglu}, Emir and {Ka{l}uszy{'n}ski}, Miko{l}aj and {Kelley}, Michael S.~P. and {Kern}, Nicholas and {Kerzendorf}, Wolfgang E. and {Koch}, Eric W. and {Kulumani}, Shankar and {Lee}, Antony and {Ly}, Chun and {Ma}, Zhiyuan and {MacBride}, Conor and {Maljaars}, Jakob M. and {Muna}, Demitri and {Murphy}, N.~A. and {Norman}, Henrik and {O'Steen}, Richard and {Oman}, Kyle A. and {Pacifici}, Camilla and {Pascual}, Sergio and {Pascual-Granado}, J. and {Patil}, Rohit R. and {Perren}, Gabriel I. and {Pickering}, Timothy E. and {Rastogi}, Tanuj and {Roulston}, Benjamin R. and {Ryan}, Daniel F. and {Rykoff}, Eli S. and {Sabater}, Jose and {Sakurikar}, Parikshit and {Salgado}, Jes{'u}s and {Sanghi}, Aniket and {Saunders}, Nicholas and {Savchenko}, Volodymyr and {Schwardt}, Ludwig and {Seifert-Eckert}, Michael and {Shih}, Albert Y. and {Jain}, Anany Shrey and {Shukla}, Gyanendra and {Sick}, Jonathan and {Simpson}, Chris and {Singanamalla}, Sudheesh and {Singer}, Leo P. and {Singhal}, Jaladh and {Sinha}, Manodeep and {Sip{H{o}}cz}, Brigitta M. and {Spitler}, Lee R. and {Stansby}, David and {Streicher}, Ole and {{{S}}umak}, Jani and {Swinbank}, John D. and {Taranu}, Dan S. and {Tewary}, Nikita and {Tremblay}, Grant R. and {Val-Borro}, Miguel de and {Van Kooten}, Samuel J. and {Vasovi{'c}}, Zlatan and {Verma}, Shresth and {de Miranda Cardoso}, Jos{'e} Vin{'i}cius and {Williams}, Peter K.~G. and {Wilson}, Tom J. and {Winkel}, Benjamin and {Wood-Vasey}, W.~M. and {Xue}, Rui and {Yoachim}, Peter and {Zhang}, Chen and {Zonca}, Andrea and {Astropy Project Contributors}},
                title = "{The Astropy Project: Sustaining and Growing a Community-oriented Open-source Project and the Latest Major Release (v5.0) of the Core Package}",
              journal = {\apj},
                 year = 2022,
                month = aug,
               volume = {935},
               number = {2},
                  eid = {167},
                pages = {167},
                  doi = {10.3847/1538-4357/ac7c74},
        archivePrefix = {arXiv},
               eprint = {2206.14220},
         primaryClass = {astro-ph.IM},
               adsurl = {https://ui.adsabs.harvard.edu/abs/2022ApJ...935..167A}
        }

@ARTICLE{Black1982,
       author = {{Black}, D.~C. and {Scargle}, J.~D.},
        title = "{On the detection of other planetary systems by astrometric techniques.}",
      journal = {\apj},
         year = 1982,
        month = dec,
       volume = {263},
        pages = {854-869},
          doi = {10.1086/160555},
       adsurl = {https://scixplorer.org/abs/1982ApJ...263..854B}
}

@article{Sozzetti2005,
doi = {10.1086/444487},
url = {https://doi.org/10.1086/444487},
year = {2005},
month = {sep},
publisher = {The University of Chicago Press},
volume = {117},
number = {836},
pages = {1021},
author = {Sozzetti, Alessandro},
title = {Astrometric Methods and Instrumentation to Identify and Characterize Extrasolar Planets: A Review},
journal = {Publications of the Astronomical Society of the Pacific}
}

@ARTICLE{Brandt2021b,
       author = {{Brandt}, Timothy D.},
        title = "{The Hipparcos-Gaia Catalog of Accelerations: Gaia EDR3 Edition}",
      journal = {\apjs},
         year = 2021,
        month = jun,
       volume = {254},
       number = {2},
          eid = {42},
        pages = {42},
          doi = {10.3847/1538-4365/abf93c},
archivePrefix = {arXiv},
       eprint = {2105.11662},
 primaryClass = {astro-ph.GA},
       adsurl = {https://scixplorer.org/abs/2021ApJS..254...42B}
}

@ARTICLE{Kovalevsky1997,
       author = {{Kovalevsky}, J. and {Lindegren}, L. and {Perryman}, M.~A.~C. and {Hemenway}, P.~D. and {Johnston}, K.~J. and {Kislyuk}, V.~S. and {Lestrade}, J.~F. and {Morrison}, L.~V. and {Platais}, I. and {R{\"o}ser}, S. and et al.},
        title = "{The HIPPARCOS catalogue as a realisation of the extragalactic reference system}",
      journal = {\aap},
         year = 1997,
        month = jul,
       volume = {323},
        pages = {620-633},
       adsurl = {https://scixplorer.org/abs/1997A&A...323..620K}
}

@ARTICLE{Leclerc2023,
       author = {{Leclerc}, A. and {Babusiaux}, C. and {Arenou}, F. and {van Leeuwen}, F. and {Bonnefoy}, M. and {Delfosse}, X. and {Forveille}, T. and {Le Bouquin}, J.-B. and {Rodet}, L.},
        title = "{Combining HIPPARCOS and Gaia data for the study of binaries: The BINARYS tool}",
      journal = {\aap},
         year = 2023,
        month = apr,
       volume = {672},
          eid = {A82},
        pages = {A82},
          doi = {10.1051/0004-6361/202244144},
archivePrefix = {arXiv},
       eprint = {2209.04210},
 primaryClass = {astro-ph.SR},
       adsurl = {https://scixplorer.org/abs/2023A&A...672A..82L}
}

@ARTICLE{Sozzetti2026,
       author = {{Gaia Collaboration} and {Sozzetti}, A. and {Pinamonti}, M. and {Abbas}, U. and {Babusiaux}, C. and {Binnenfeld}, A. and {Damerdji}, Y. and {Gosset}, E. and {Hodgkin}, S.~T. and {Arenou}, F. and et al.},
        title = "{Gaia Data Release 4: The Exoplanet Candidate Catalogue}",
      journal = {arXiv e-prints},
         year = 2026,
        month = dec,
          eid = {arXiv:2612.15775},
        pages = {arXiv:2612.15775},
          doi = {10.48550/arXiv.2612.15775},
archivePrefix = {arXiv},
       eprint = {2612.15775},
 primaryClass = {astro-ph.EP},
       adsurl = {https://scixplorer.org/abs/2026arXiv261215775G}
}

@ARTICLE{GaiaCollaboration2023,
       author = {{Gaia Collaboration} and {Vallenari}, A. and {Brown}, A.~G.~A. and {Prusti}, T. and {de Bruijne}, J.~H.~J. and {Arenou}, F. and {Babusiaux}, C. and {Biermann}, M. and {Creevey}, O.~L. and {Ducourant}, C. and et al.},
        title = "{Gaia Data Release 3. Summary of the content and survey properties}",
      journal = {\aap},
         year = 2023,
        month = jun,
       volume = {674},
          eid = {A1},
        pages = {A1},
          doi = {10.1051/0004-6361/202243940},
archivePrefix = {arXiv},
       eprint = {2208.00211},
 primaryClass = {astro-ph.GA},
       adsurl = {https://scixplorer.org/abs/2023A&A...674A...1G}
}

@ARTICLE{Spiegel2011,
       author = {{Spiegel}, David S. and {Burrows}, Adam and {Milsom}, John A.},
        title = "{The Deuterium-burning Mass Limit for Brown Dwarfs and Giant Planets}",
      journal = {\apj},
         year = 2011,
        month = jan,
       volume = {727},
       number = {1},
          eid = {57},
        pages = {57},
          doi = {10.1088/0004-637X/727/1/57},
archivePrefix = {arXiv},
       eprint = {1008.5150},
 primaryClass = {astro-ph.EP},
       adsurl = {https://scixplorer.org/abs/2011ApJ...727...57S}
}

\appendix

\section{Application of the Fourier interspectrum method}\label{app:interspectrum}
We seek to reproduce the analysis method used by \citet{Lagrange2019} and \citet{Lagrange2020}, rooted in the proprietary code presented by \citet{Galland2005}. \citet{Lagrange2019} describes a series of processing steps applied to individual spectral orders of HARPS. Earlier work using the same code \citep{Ehrenreich2011} also suggests that an order-by-order approach is used, and that orders should be selected based on their information content (density of stellar lines) and presence of features unrelated to the star (principally telluric lines). We therefore proceed to implement this method on an order-by-order basis, seeking to minimize the complex phase delay for each order using a pseudo-$\chi^2$ statistic similar to \citep{CHELLO}, and adding the results of the individual orders to obtain a global RV estimate per spectrum. In the rest of this section, all statements about our treatment of spectra should be understood as being applied to the individual orders of each observed spectrum.\\

The discrete Fourier transform assumes a periodic boundary condition. Mismatches between a left and a right order edge would cause sharp jumps that require a wide range of modes to represent, contaminating the entire Fourier spectrum (spectral leakage). The spectrally smooth blaze function is represented by a range of powerful low-frequency Fourier modes, unrelated to the RV information-content of the spectrum. To mitigate both effects, each spectrum needs to be blaze-corrected, followed by an additional continuum-correction to mitigate variations in the color or the blaze, and this follows \citet{Lagrange2019}. We perform blaze correction by building a master blaze profile for each order. The reduced data products do not include blaze profiles, but we derive these by interpolating and dividing the stitched 1D spectra out of each blazed 2D order. Because the 1D spectra have a smooth continuum with the same spectral lines as the blazed 2D orders, for each exposure this results in an approximation of the blaze continuum, with all stellar spectral lines removed. We averaged all these profiles to create a master blaze profile for each order. Because the 1D spectrum has a wide-band spectral shape, the resulting blaze-corrected orders are not flat. We therefore characterize the continuum envelope of the spectra by selecting the 95\% percentile flux in 6 bins across each blaze-correction residual and fit a polynomial of degree two. We average all of these fits to obtain a master continuum correction for each order. Because both the master blaze and the master continuum fit are the same for all exposures, they do not introduce artificial time-dependence in the results, although small spectrum-to-spectrum continuum differences may remain, that will be addressed below. The blaze and continuum correction procedure for a single exposure is illustrated in Fig. \ref{fig:blaze_envelope}.\\

\begin{figure}
	\includegraphics[width=0.95\columnwidth]{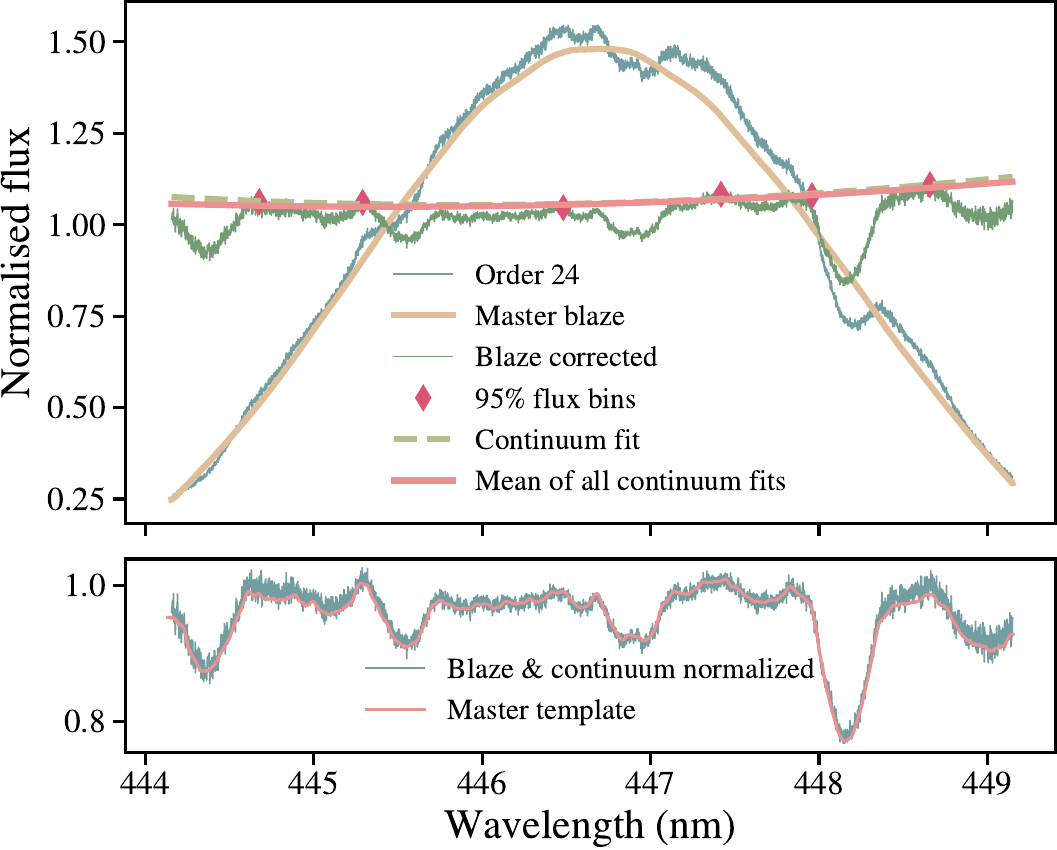}
    \caption{Construction of a master blaze, continuum and template. Stellar lines overlap with the edges of this spectral order, causing a discontinuity, motivating our use of a Tukey apodization window (see Fig. \ref{fig:apodization}).}
    \label{fig:blaze_envelope}
\end{figure}

\subsection{Template construction}
To construct a template spectrum, we interpolate all blaze and continuum normalized spectra on a logarithmic wavelength coordinate, $x=c\ln\lambda$, such that a Doppler shift corresponds to a translation $\Delta x$ in velocity space that is equal at all wavelengths. $\Delta x$ is chosen such that there exist twice as many interpolates in the template than in the number of pixels in the order -- i.e. and oversampling factor of two. The oversampled spectra are averaged, and the result is approximated by a cubic spline, ensuring a smooth derivative and a continuous second derivative.\\

Before implementing the Fourier interspectrum method we experimented with template matching in wavelength-space and noticed that for many observing nights, the measured radial velocity sequence carried a drift consistent with the changing BERV, despite the fact that all spectra were BERV corrected at the start of the analysis. The effect was observed equally in shorter and longer-wavelength orders, ruling out telluric lines as a cause, and appeared independent of lunar phase or solar elevation below the horizon, ruling out scattered light contamination that carries the solar spectrum. The majority of all spectra were taken with fibre B fed by the wavelength calibration source, while a minority of 1430 spectra were taken with fibre B kept unilluminated (DARK), and 222 with fibre B on the sky background (SKY). We found that the influence of the BERV diminished when constructing templates composed only of spectra with fibre b on DARK, suggesting contamination of the science fiber by the adjacent traces of the wavelength calibration source (cross-order contamination), the ThAr lines prior to 2011, or the Fabry-Perot after \citep{Wildi2010}. We therefore constructed a template by selecting only spectra that have fibre B on DARK or on SKY (1652 in total). A master template is illustrated along with the blaze/continuum-corrected order in Fig. \ref{fig:blaze_envelope}.\\

\begin{figure}
	\includegraphics[width=\columnwidth]{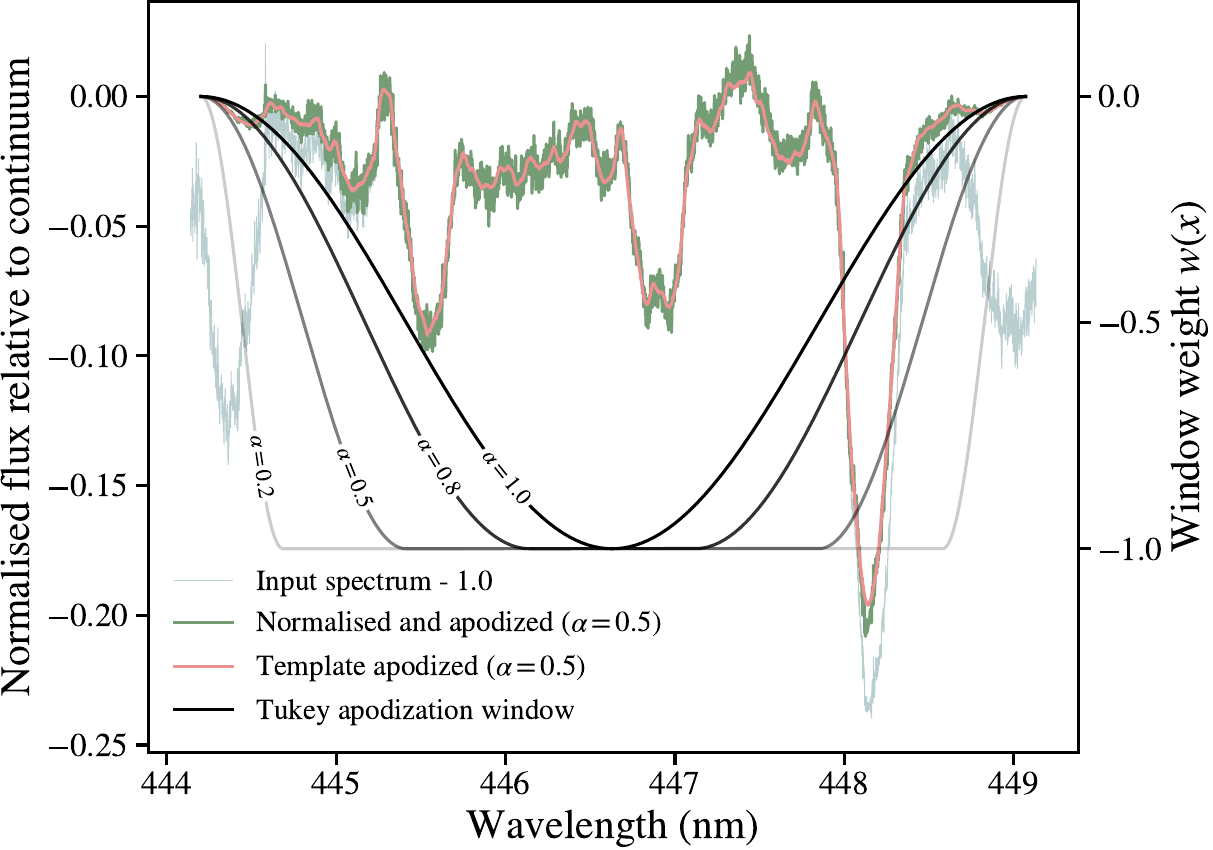}
    \caption{Edge-clipping and apodization of a single exposure and the template for a Tukey window width of $\alpha = 0.5$. Tukey windows with various widths are shown for comparison.}
    \label{fig:apodization}
\end{figure}

\subsection{Pre-processing of HARPS spectra}
To proceed with the Fourier interspectrum method, we interpolated each observed spectrum onto the logarithmic equally spaced wavelength grid of the template. We then corrected continuum differences between the spectra and the template by fitting a low-order multiplicative Chebyshev polynomial using inverse-variance weighted least squares. Both the observed spectrum and its uncertainties were divided by the fitted polynomial. A similar continuum matching step is also described by \citet{Lagrange2019}.  We then excluded a fixed number of pixels at either end of the order to remove edge regions where low-order polynomial fits perform worst, and to ensure that the order is fully contained by the template wavelength range when Doppler shifted. We subtracted unity, placing the spectral continuum at zero. Even though the continuum was flattened by dividing out the master blaze, the master continuum and the Chebyshev polynomial, significant discontinuities can still exist at the order edges whenever stellar spectral lines fall on an order edge, which happens in many orders because of the strong rotational broadening. We therefore multiplied both the spectrum and the template by an identical Tukey window that apodizes the order, fully suppressing edge discontinuities (see Fig. \ref{fig:apodization}). The Tukey window has a single parameter \alfa that defines the window width and the effective sharpness of the edge taper (see Fig. \ref{fig:apodization}). For small values of \alfa, most of the order is unaffected but the taper is steeper, potentially causing more high frequency leakage. For larger values of \alfa the window is smoother, resulting in less leakage but potentially more Fourier power concentrated at larger scales, as well as down-weighting of parts of spectral orders with high SNR (affecting formal sensitivity). We vary the value \alfa in our analysis to assess how it affects the retrieved radial velocities. A priori, we expect that smoother tapers (larger $\alpha$) are advantageous (for $\alpha = 1.0$ the window corresponds to the Hann function that is commonly used in discrete Fourier transform analyses). Moreover, multiplication with a rigid window alters the shape of the spectrum relative to the template, meaning that for large relative shifts, goodness-of-fit statistics may become biased, and smaller values of \alfa result in steeper gradients that small shifts would sense more strongly. As we show below, small values of \alfa indeed decrease sensitivity in injection-recovery tests by up to 14\%.\\

We restricted the analysis to orders with significantly deep stellar absorption lines and insignificant telluric contamination. In addition, we avoid the blue-est seven orders due to low signal-to-noise ratio \citet[][observes a strong increase in RV scatter below 400 nm for ELODIE]{CHELLO} as well as the presence of the Ca H\&K lines that are contaminated by variable exocomet absorption lines and disk lines \citep{Ferlet1987}. The orders thus selected for this analysis are 8 -- 38 (up to and including), 42 --  46, 49 -- 51, 59 -- 61 and 69.\\

\subsection{The Fourier interspectrum method}
Following the notation of \citet{Galland2005}, the observed, blaze/continuum-corrected spectra and the master template are denoted as  $S(x)$ and $S_r(x)$, respectively. We compute their complex Fourier interspectrum,

\begin{equation}
\widehat I(f)=\widehat S_r(f)\widehat S^{*}(f),
\end{equation}

where the asterisk denotes complex conjugation. If an observed spectrum differs from the reference only by a Doppler displacement $\Delta x$, then the interspectrum reduces to

\begin{equation}
\widehat I(f)= e^{2\pi i f\Delta x}| \widehat S_r(f)|^2,
\end{equation}

\begin{figure}
	\includegraphics[width=\columnwidth]{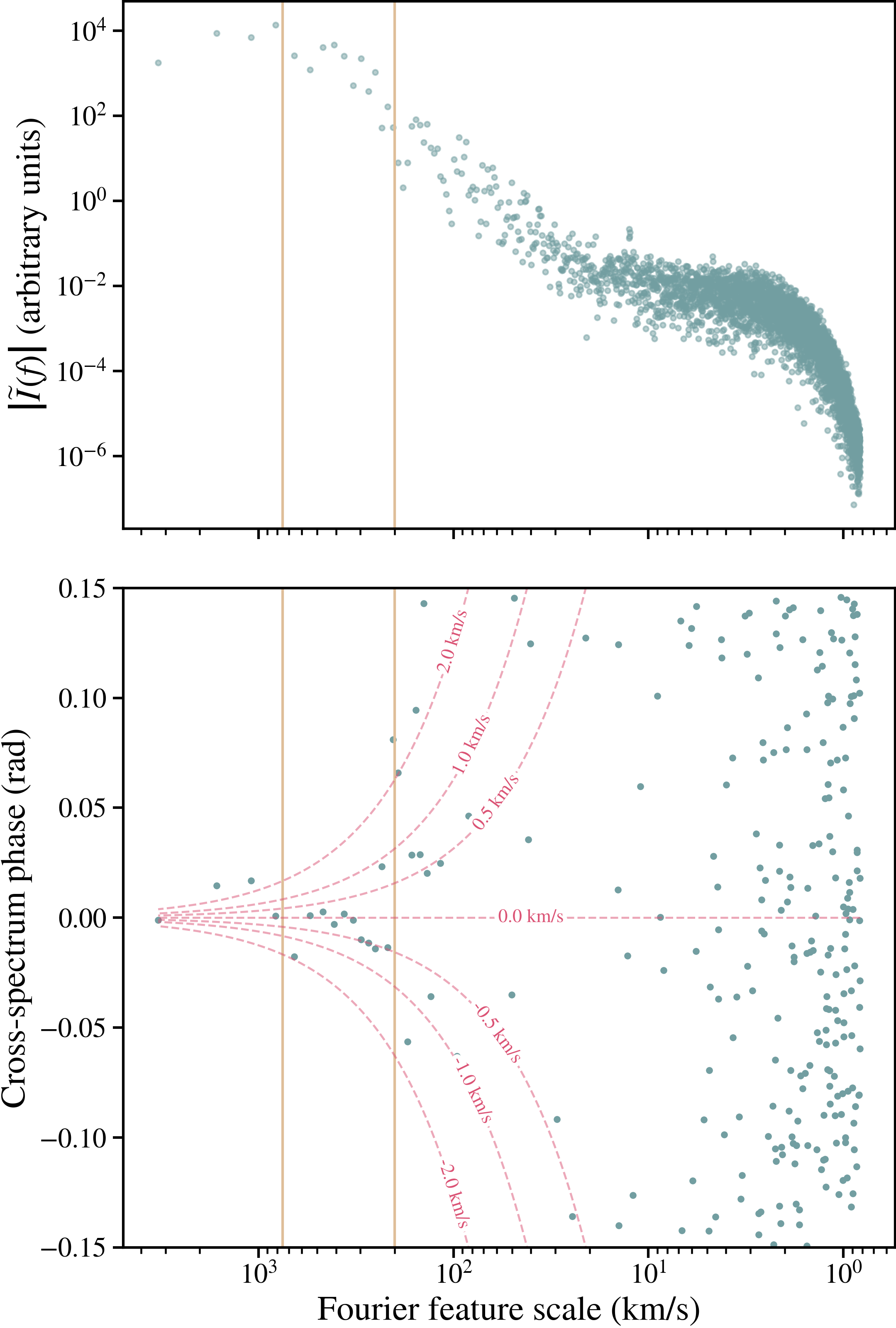}
    \caption{The discrete Fourier interspectrum of the spectrum and the template shown in Fig. \ref{fig:apodization} (top panel) as well as the phase of each Fourier mode (bottom panel). Vertical lines indicate the typical range of feature scales within which we minimize the imaginary part by phase-shifting ($k_{\rm{min}} = 200$ km/s and $k_{\rm{max}} = 750$ km/s), while Fourier modes exterior to this region are discarded. The complex phase of a Fourier mode is related to the radial velocity shift as indicated by the labeled dashed red lines. In this example, Fourier modes at feature scales of a few times $10^2$ to $10^3$ km/s are seen to cluster at phases consistent with negative radial velocities of a few times 100 m/s. This clustering constitutes the RV measurement. Note that this example is computed for only one order of one exposure individually, and the RV constraint is consequently poor. The RV estimate becomes robust by summing the $\chi^2(\delta)$ of many spectral orders.}
    \label{fig:interspectrum}
\end{figure}

a displacement resulting in a phase shift of the interspectrum as per the Fourier shift theorem. An example of the interspectrum $\widehat I(f)$ as well as its complex phase, are shown in Fig. \ref{fig:interspectrum}.\\

For a range of trial displacements $\delta$, we remove the corresponding phase shift by multiplying the interspectrum by $e^{-2\pi i f\delta}$. When the trial displacement equals the true displacement ($\delta = \Delta x$), the complex phase of the interspectrum tends to zero and the interspectrum becomes purely real. Consequently, we can estimate the radial velocity shift between a spectrum and the master template by minimizing the weighted squared imaginary component of the phase-corrected interspectrum, using the following weighted least-squares objective (equivalent to Eq. 3 in \citet{CHELLO}),

\begin{equation}
\chi^2(\delta)=\sum_{j\in\mathcal K}\frac{\operatorname{Im}\left(\widehat I(f_j)\exp(-2\pi i f_j\delta)\right)^2}{\sigma_{I,j}^2},
\end{equation}

where $\mathcal{K}$ denotes a selected range of Fourier modes. Following \citet{Galland2005}, we reject all modes below a threshold $k_{\rm{min}}$ and above a threshold $k_{\rm{max}}$, suppressing noise at feature scales larger and smaller than the stellar spectral lines that carry the RV information. The choice of $k_{\rm{min}}$ and $k_{\rm{max}}$ is not documented by \citet{Lagrange2019}, and in this study we assess how these parameters affect the resulting RV measurements.\\

The least-squares statistic weighs modes by the variance of the imaginary part of the interspectrum, $\sigma_{I,j}^2$. Correctly propagating photon noise through the Fourier transform operation is complicated, as continuum correction, interpolation and apodization all create covariance between Fourier modes. \citet{CHELLO} proceeds by assuming that the noise is dominated by photon noise and finds an expression for the variance as a function of the total photon counts of the spectrum and the template. We simplify this further by noting that because the template is constructed from more than 1000 spectra, its photon noise is negligible. Therefore, all variance in the interspectrum $\widehat I(f)=\widehat S_r(f)\widehat S^{*}(f)$ stems from the variance in $S^{*}(f)$. Under the assumption of normally distributed independent noise with zero mean, the variance of $\widehat S^{*}(f)$ is equal for all modes:

\begin{equation}
    \operatorname{Var}\left( \widehat S^{*}(f) \right) = \operatorname{Var}\left( \widehat S(f) \right) = \sum_n w_n^2 \sigma_n^2,
\end{equation}

where $w_n$ describes the Tukey window function. Further assuming that the noise is circular, the real and imaginary parts carry half the variance: 

\begin{equation}
    \operatorname{Var}\left( \operatorname{Im}\left( \widehat S(f) \right) \right) = \frac{1}{2}\sum_n w_n^2 \sigma_n^2.
\end{equation}

Finally, because $ \operatorname{Var}\left(aX\right) = a^2 \operatorname{Var}\left(X\right)$, the variance of the imaginary part of the interspectrum becomes: 

\begin{equation}
    \sigma_{I,j}^2 = \operatorname{Var}\left( \operatorname{Im} \widehat I(f) \right) = \frac{1}{2}  \left|\widehat S_r(f)\right|^2 \sum_n w_n^2 \sigma_n^2.
\end{equation}

This expression is a simplification of Eq. 4 of \citet{CHELLO} that retains noise terms of both the spectrum and the template. This can be seen by recognising that:

\begin{itemize}
    \item $\widehat S_r(f) = K_r p_k$, with $p_k$ the Fourier transformed normalized spectral shape of the template and the spectrum \citet[$W = |p_k|^2$ in the notation of][]{CHELLO}.
    \item The assumption that the photon count of the template is much greater than any individual spectrum implies $K_r \gg K$. 
    \item The assumption of photon noise implies that the photon count $K = \sum_n  \sigma_n^2$, but we weigh our uncertainties by the window function $w_n$.
\end{itemize}

Both our expression and that of \citet{CHELLO} assume circular complex noise (the source of the term $1/2$) and neglect covariance between Fourier modes. In effect, the purpose of the weighting term $\sigma_{I,j}^2$ is to weigh the $\chi^2$ statistic by the total photon count of the order, allowing the $\chi^2$ of different orders to be added. Neglecting covariance between Fourier modes is not expected to introduce systematic RV biases to first order (we show this via injection recovery tests below), although it invalidates uncertainties derived from the curvature of the objective function. We therefore determine the RV uncertainties via Monte Carlo simulations that propagate assumed photon noise through the complete interspectrum RV estimation process, as was also done in Section 3.1 of \citep{Galland2005}. This is detailed further below, after first demonstrating that the best-RV estimator is functional under injection-recovery tests, and exploring appropriate parameter values for \kmin, \kmax and \alfa. As becomes clear below and also in the results (Section \ref{sec:results}), these parameters may be consequential for the final RV time-series.\\

\subsection{Injection-recovery and noise calibration}

We sum all spectra in the time-series, creating an extremely high-signal-to-noise measurement of the flux variation across all wavelengths (including blaze profile and stellar spectral lines). We determined the relative signal-to-noise ratio at each wavelength, as the square-root of this average spectrum. This reveals the ratio between the uncertainty at wavelength $\lambda_i$ versus wavelength $\lambda_i$, within an order as well as between orders. We evaluated the master template (which is  a cubic spline) on the wavelength axis of each order, effectively creating a noise-free model of the blaze/continuum corrected spectra. We then defined a reference order (nr 25 with central wavelength 450 nm) and assigned this order a median signal-to-noise ratio. This sets the uncertainty at every pixel in the modeled spectrum, providing us with a mode of a spectrum with normally distributed noise at all wavelengths, perfectly matching the shape of the template.\\

We chose a mean SNR of order 25 of 200, shifted the model spectrum to a range of $\pm$ 1 km/s and applied the Fourier interspectrum RV estimator to recover the injected velocities. The result is shown in Fig. \ref{fig:Injection_recovery}, for various values of \alfa, \kmin and \kmax. For all combinations of \kmin and \kmax, the estimator is unbiased. However, for small values of \alfa (no or steep apodisation), the estimator may under-estimate the true RV shift by up to 14\%.\\

\begin{figure}
	\includegraphics[width=\columnwidth]{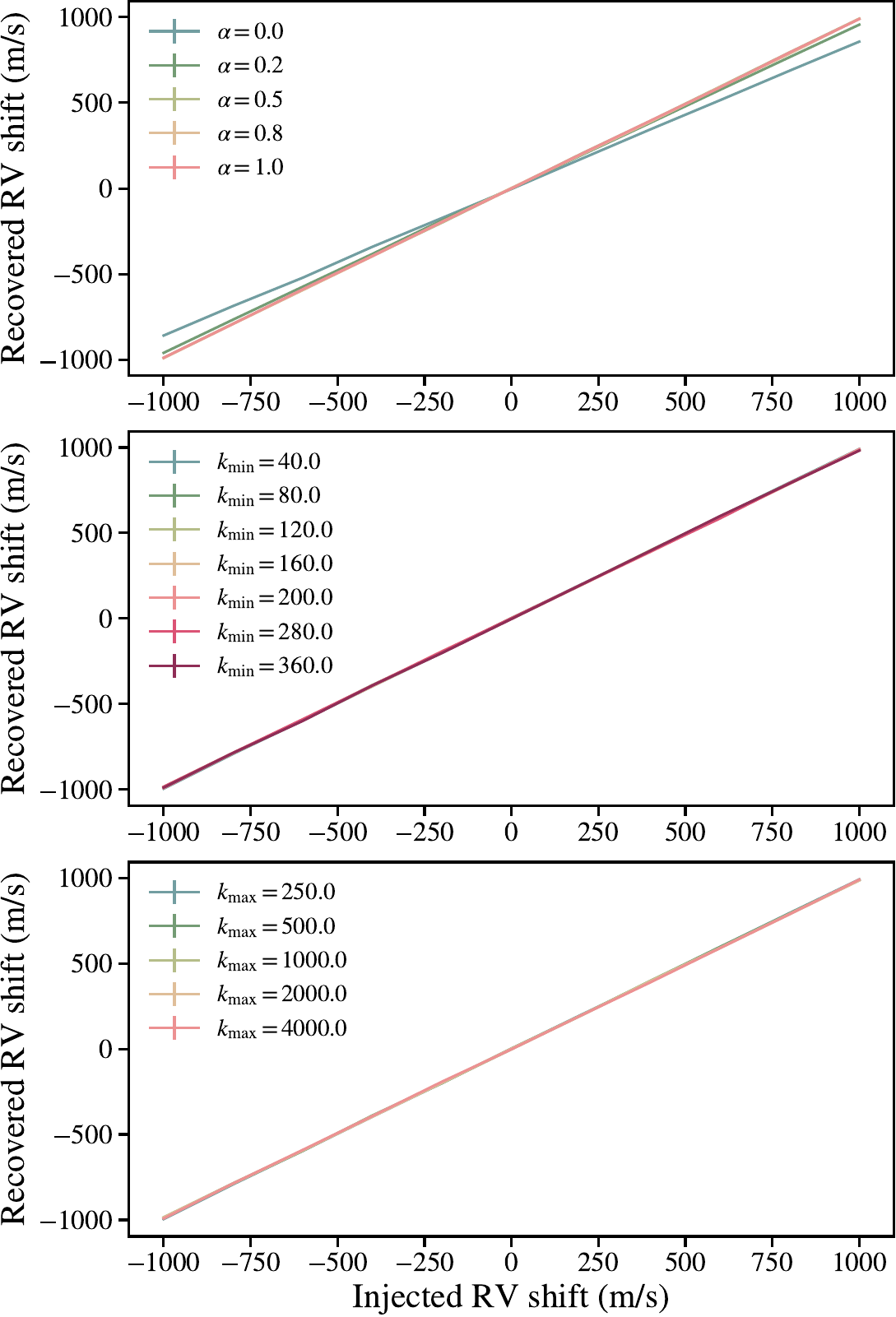}
    \caption{Injection-recovery tests for variations of the parameters \alfa, \kmin and \kmax of the Fourier interspectrum estimator. For the variation in \alfa (top panel), \kmin is fixed to 100 km/s and \kmax to 1000 km/s. For the variation in \kmin (middle panel), \alfa is fixed to 0.5 and \kmax to 1000 km/s. For the variation in \kmax (bottom panel), \alfa is fixed to 0.5 and \kmin is fixed to 100 km/s. For most parameter combinations, the estimator is unbiased, although steep edge tapers (low \alfa) can result in RV under-estimates of up to 14\%.}
    \label{fig:Injection_recovery}
\end{figure}

Subsequently, we applied the Fourier interspectrum RV estimator to the model spectrum for a range of different SNR levels, each time drawing 200 unique noise distributions, similar to the method used by \citet{Lagrange2019}. For each value of the SNR, we thus obtained 200 RV measurements scattered around the injected radial velocity, providing a measurement of the standard deviation of the RV shift caused by the photon noise of the input spectrum. For each observed spectrum in the time-series, we then measured the median SNR in order 25, allowing each spectrum to be assigned an RV uncertainty. We carried out this SNR calibration for a range of values for \alfa, \kmin and \kmax (see Figs. \ref{fig:snr_calib_kmax}, \ref{fig:snr_calib_kmin} and \ref{fig:snr_calib_alpha}).\\

\begin{figure*}
	\includegraphics[width=\textwidth]{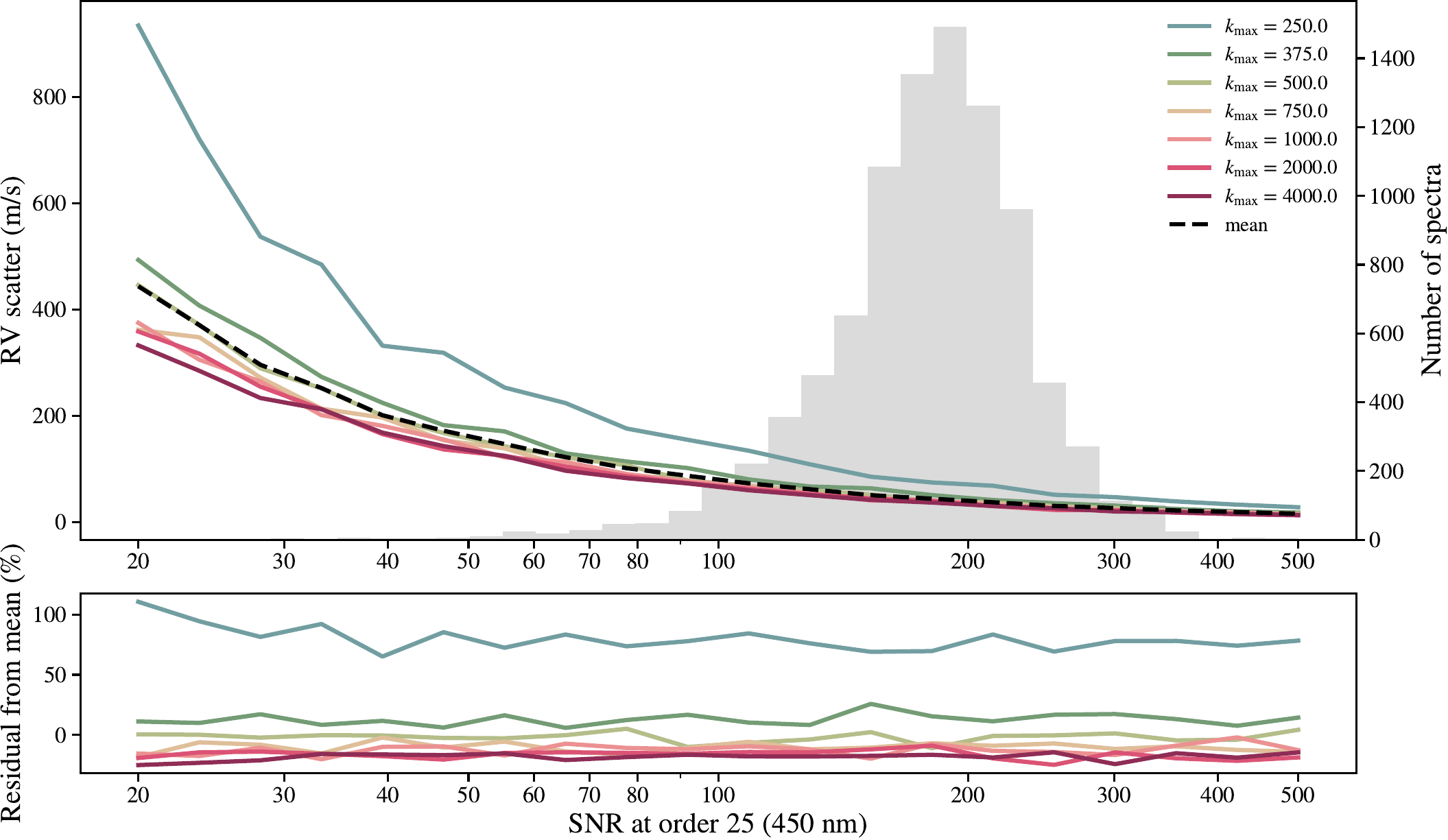}
    \caption{RV scatter realized for a range of signal-to-noise ratios of the model spectrum as normalized to the SNR in order 25, as a function of the maximum feature scale \kmax. The distribution of SNR ratio's of the entire HARPS dataset is shown in gray, indicating that we typically expect to realize exposure-to-exposure photon-noise uncertainties better than 100 m/s. We interpret the increased scatter for smaller values of \kmax as evidence that significant RV information is contained in Fourier modes at scales greater than 250 km/s. The uncertainty converges for \kmax $\sim 750$ km/s, which implies that most RV information is contained up to Fourier modes at that scale. While varying \kmax, \alfa is fixed to 0.5 and \kmin to 100 km/s.}
    \label{fig:snr_calib_kmax}
\end{figure*}

\begin{figure}
	\includegraphics[width=\columnwidth]{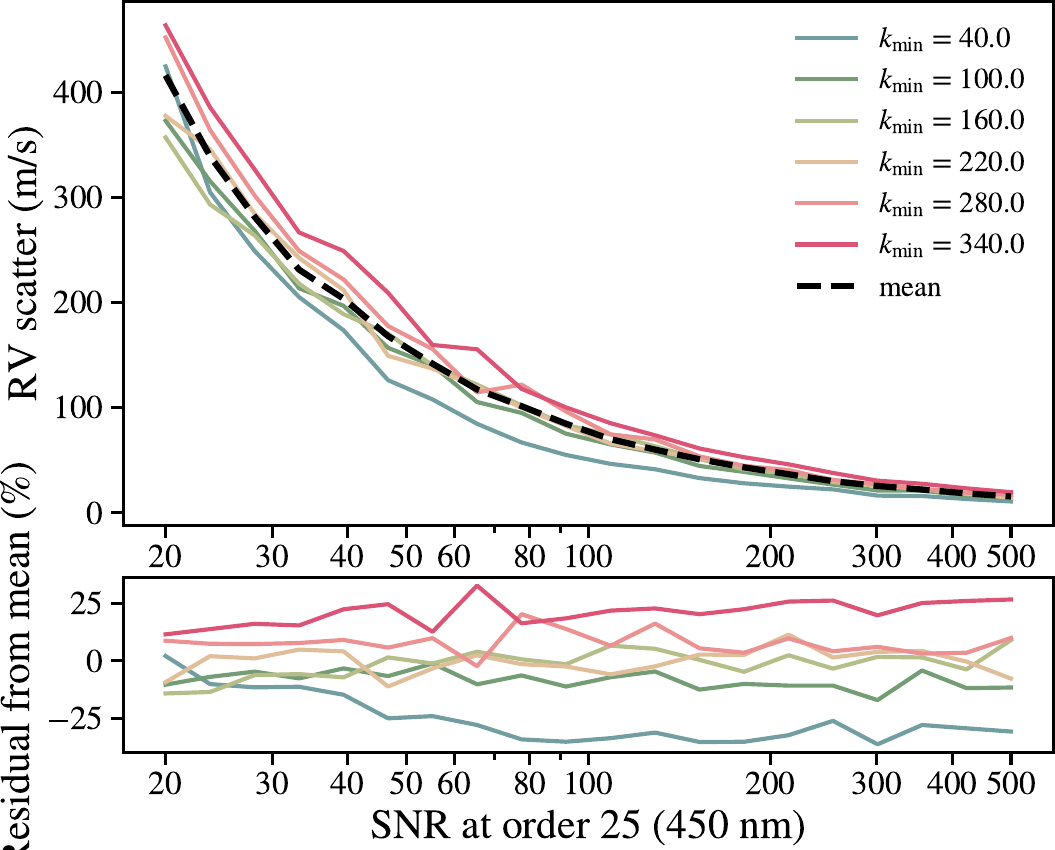}
    \caption{Same as Fig. \ref{fig:snr_calib_kmax}, for varying \kmin. An increase in the minimum cutoff progressively removes relevant RV information. While varying \kmin, \alfa is fixed to 0.5 and \kmax to 1000 km/s.}
    \label{fig:snr_calib_kmin}
\end{figure}

\begin{figure}
	\includegraphics[width=\columnwidth]{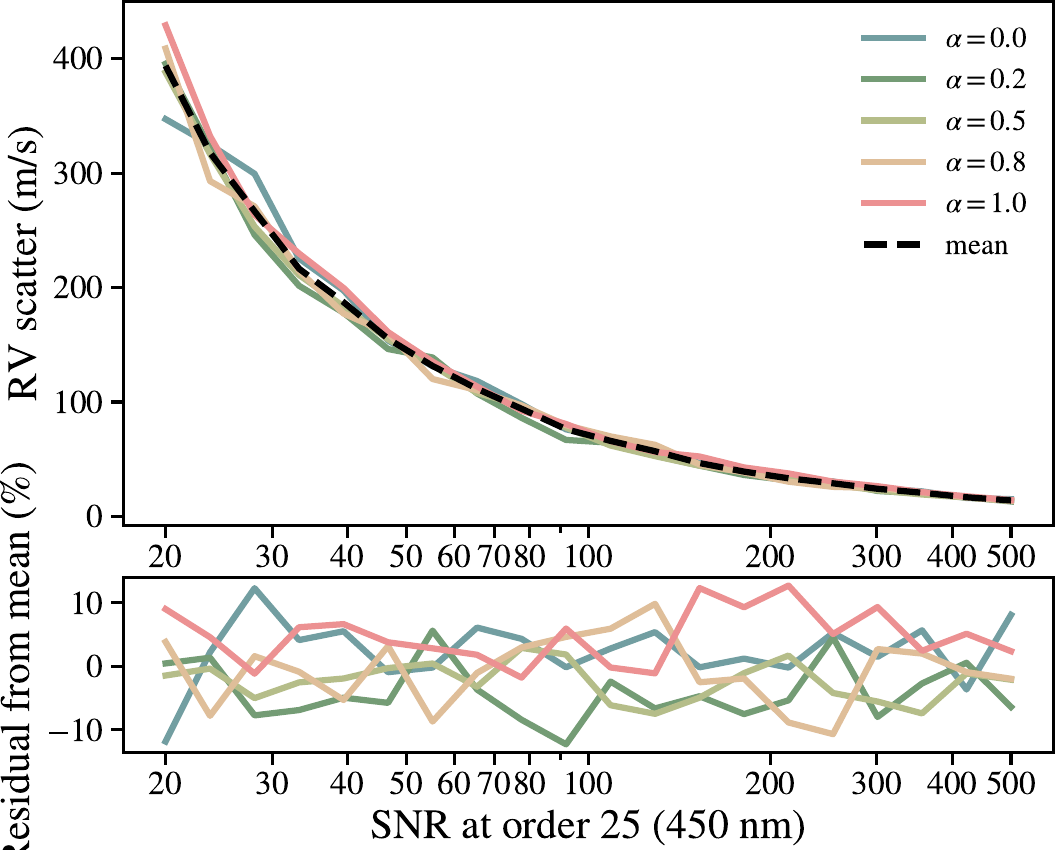}
    \caption{Same as Fig. \ref{fig:snr_calib_kmax}, for varying \alfa. \alfa does not significantly impact the theoretical precision of the RV estimator, meaning that SNR ratio is not useful a motivator for the choice of \alfa in this method. While varying \alfa, \kmax is fixed 1000 km/s and \kmin to 100 km/s.}
    \label{fig:snr_calib_alpha}
\end{figure}

Finally, we tested the RV estimator by injecting a long-period sinusoidal signal into the data with a period and phase consistent with the expected orbit of \betapic b, for a range of values of the RV semi-amplitude $K_p$. We find that the injected signal is accurately retrieved over a range of shifts greater than the expected value of $K_p$ of \betapic b, ruling out biases of the method against relatively large shifts, or biases induced by structures in the real data (see Fig. \ref{fig:injection_Kp}).

\begin{figure}
	\includegraphics[width=\columnwidth]{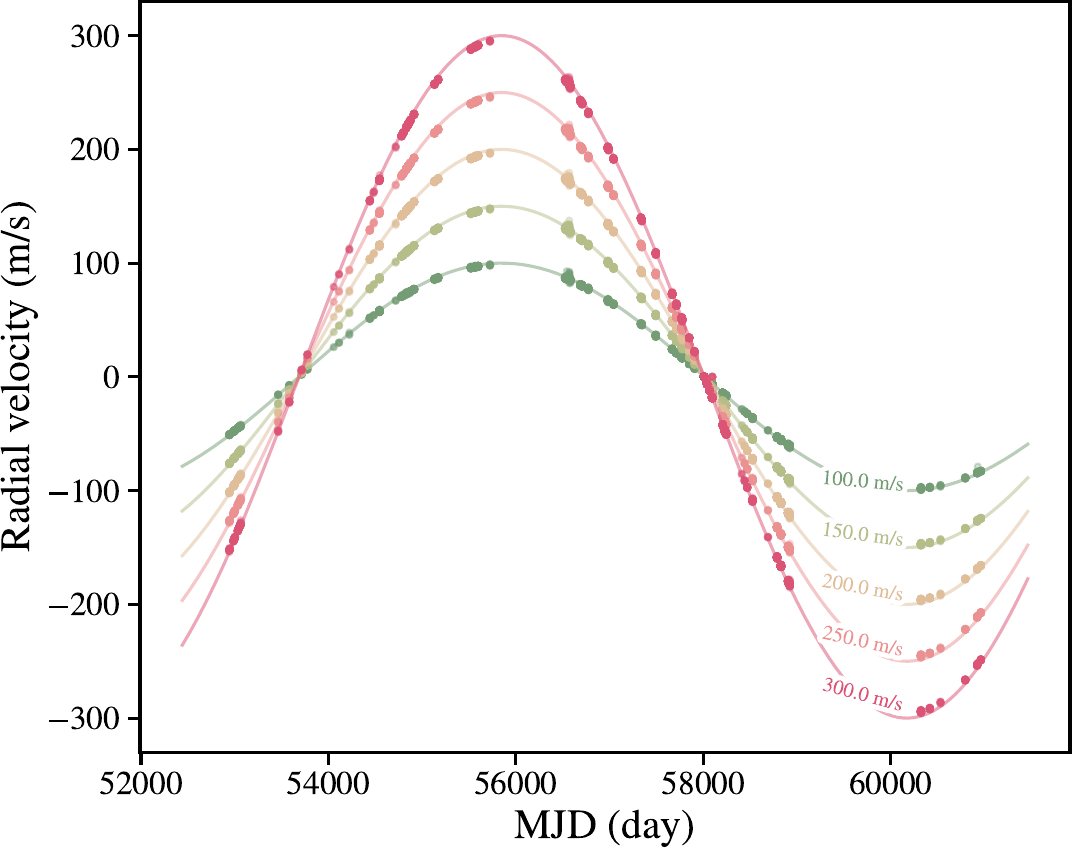}
    \caption{Injection-recovery test using a Keplerian signal corresponding to the expected long-period signal of \betapic b, matching its period and phase, for a range of semi-amplitudes from 100 m/s to 300 m/s (coloured lines). The signal is injected into the dataset by Doppler-shifting the wavelength axis of each spectrum, and compared to the RV obtained for the same spectra without shift. This test uses values of 150 km/s, 750 km/s and 1.0 for the Fourier interspectrum parameters \kmin, \kmax and \alfa. The median relative discrepancy between the injected model and the measured RVs is $1.2\%$.}
    \label{fig:injection_Kp}
\end{figure}

\section{Pulsation-correction}\label{app:GP}

\begin{figure}
	\includegraphics[width=\columnwidth]{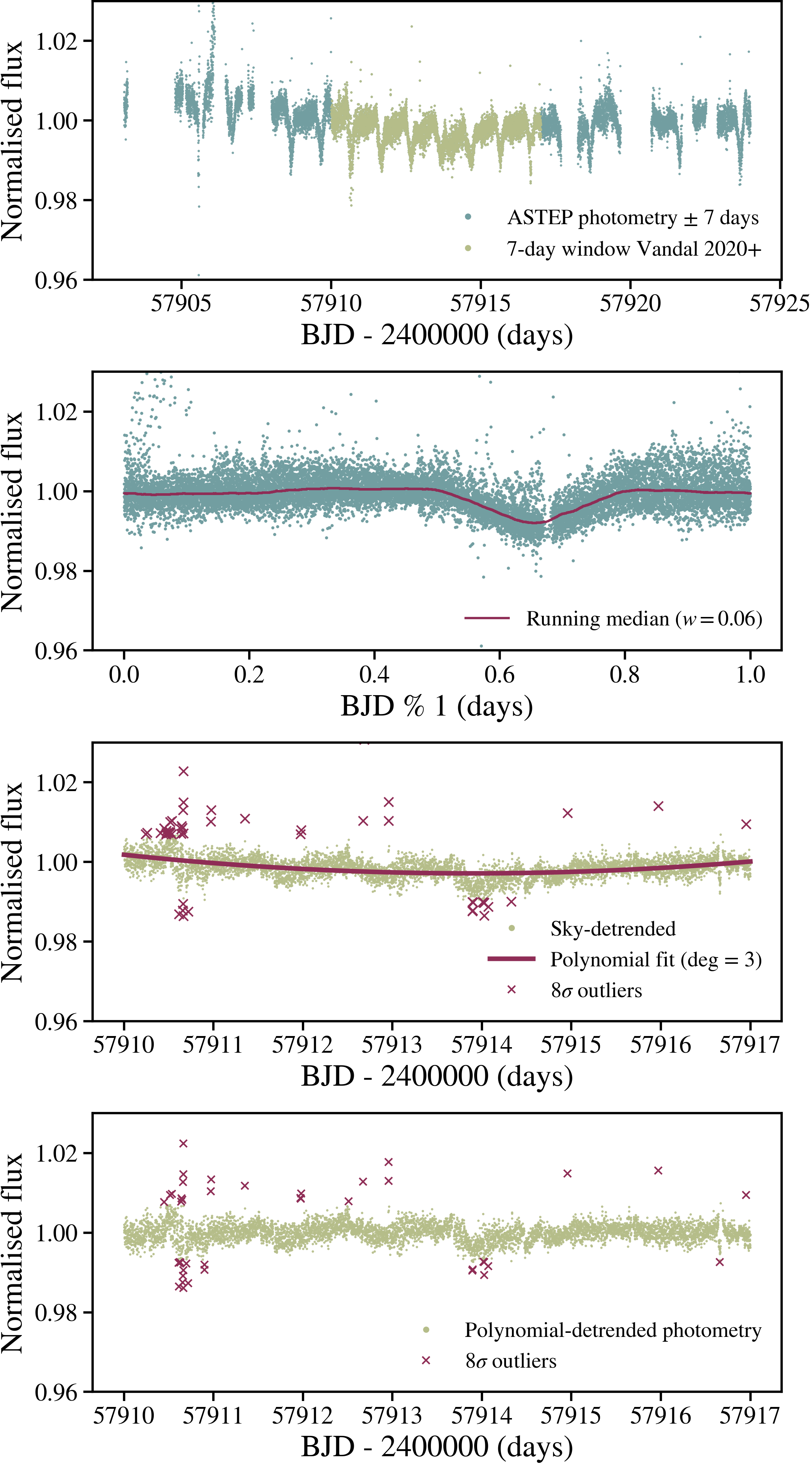}
    \caption{Processing steps of the ASTEP photometry. Top panel: Light-curve as obtained from \citet{Kenworthy2025}, selected in a window $\pm 7$ days surrounding the interval studied by \citet{Vandal2020}. Second panel: Phase-folding to the solar day reveals strong correlation, caused by an increase in the sky background near highest solar elevation. A running-median filter is applied to decorrelate the photometry. Third panel: Residual after sky-background detrending, with $8\sigma$ outlier rejection and a polynomial fit of degree 3 to remove additional slow continuum variation. Fourth panel: Final detrended light-curve after a repeated $8\sigma$ outlier rejection step.}
    \label{fig:ASTEP}
\end{figure}

We retrieved the photometric time-series from the public data repository accompanying \citet{Kenworthy2021}. This data contains 106500 measurements obtained hetereogeneously over the BJD range 2457828.03 to 2458022.32 (March 16 until September 26, 2017). From this series, \citet{Vandal2020} selected a 7-day range from  BJD 2457910 to BJD 2457917 of near continuous observations, to train the GP. They report that this time-range contains 6358 points, but the photometric time series we accessed contained 6702 measurements, 6687 of which have a positive quality flag, implying that additional quality or outlier cuts were applied that were not documented by \citet{Mekarnia2017} or \citet{Vandal2020}. We observed that precisely 6358 datapoints remained when rejecting all points further than 5$\sigma$ from the median flux, although we consider it likely that \citet{Vandal2020} must have carried out additional pre-processing steps because the time-series contains significant diurnal variability. We proceeded with our own processing of the time-series as follows, illustrated in Fig. \ref{fig:ASTEP}.\\

\begin{figure}
	\includegraphics[width=\columnwidth]{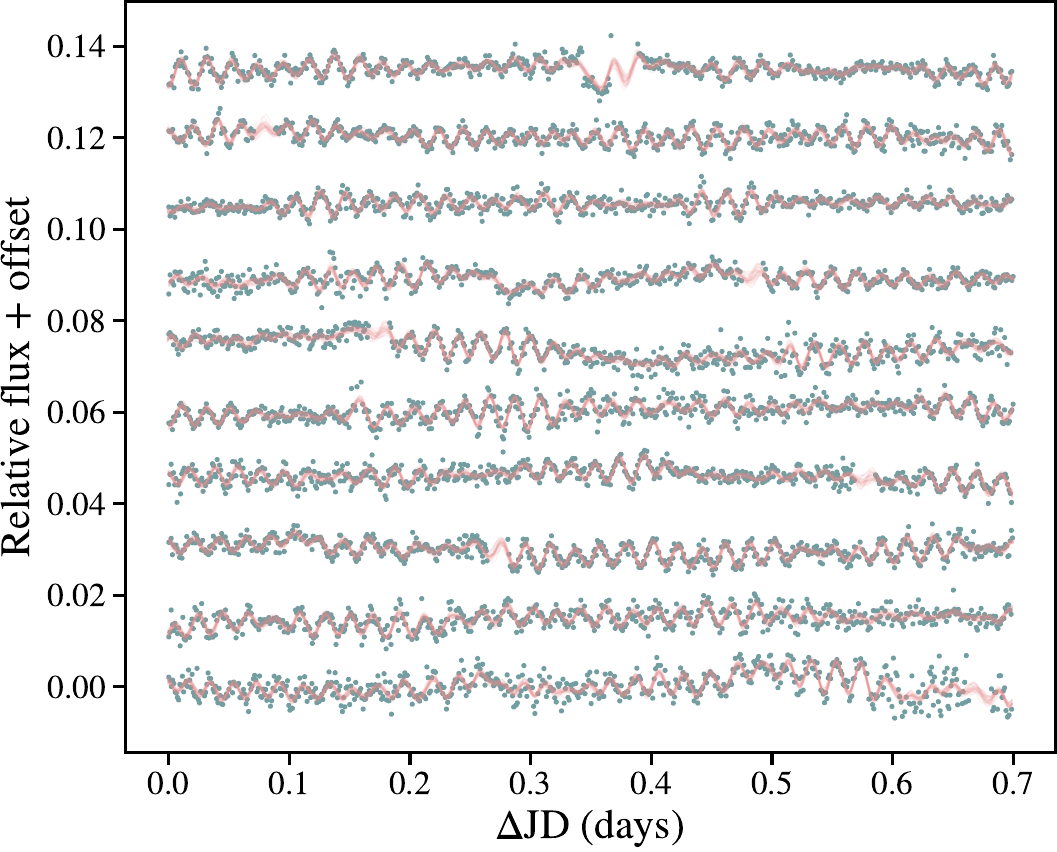}
    \caption{The entire de-trended photometric time-series in the 7-day window of \citet{Vandal2020}, sliced and offset for clarity. This dataproduct (without slicing) is the input of our GP fitting function, and the posterior distribution of GP models is shown in red. Several regions of slow variability not corrected by our polynomial detrending are successfully captured by the slow SHO component.}
    \label{fig:ASTEP_sliced}
\end{figure}

We selected all ASTEP measurements from 7 days before to 7 days after the window selected by \citet{Vandal2020}, from BJD 2457903 to BJD 2457924, including 15113 points with a positive quality flag. We phase-folded the data to the solar day, revealing a clear correlation with the flux of the sky background. We characterized this dependence using a running-median filter with a width of 0.06 days evaluated over 1000 steps and interpolated this profile onto the timestamps of the photometry. We then focused on the central 7-day window corresponding to that of \citet{Vandal2020} and fitted a degree-3 polynomial while rejecting values more than $8\sigma$ away from the median, to remove a slowly varying continuum. We repeated the $8\sigma$ clip, resulting in our final photometric data product that contains 6428 values. This light-curve is shown in Fig. \ref{fig:ASTEP_sliced} in a style similar to Fig. 1 of \citet{Vandal2020}. We estimated the uncertainty per measurement to be 512 ppm from the standard deviation of successive flux differences (divided by $\sqrt{2}$), assuming independent Gaussian measurement errors. The GP fit (see below) indicates that this uncertainty significantly under-estimates the real variability.\\

\begin{figure}
	\includegraphics[width=\columnwidth]{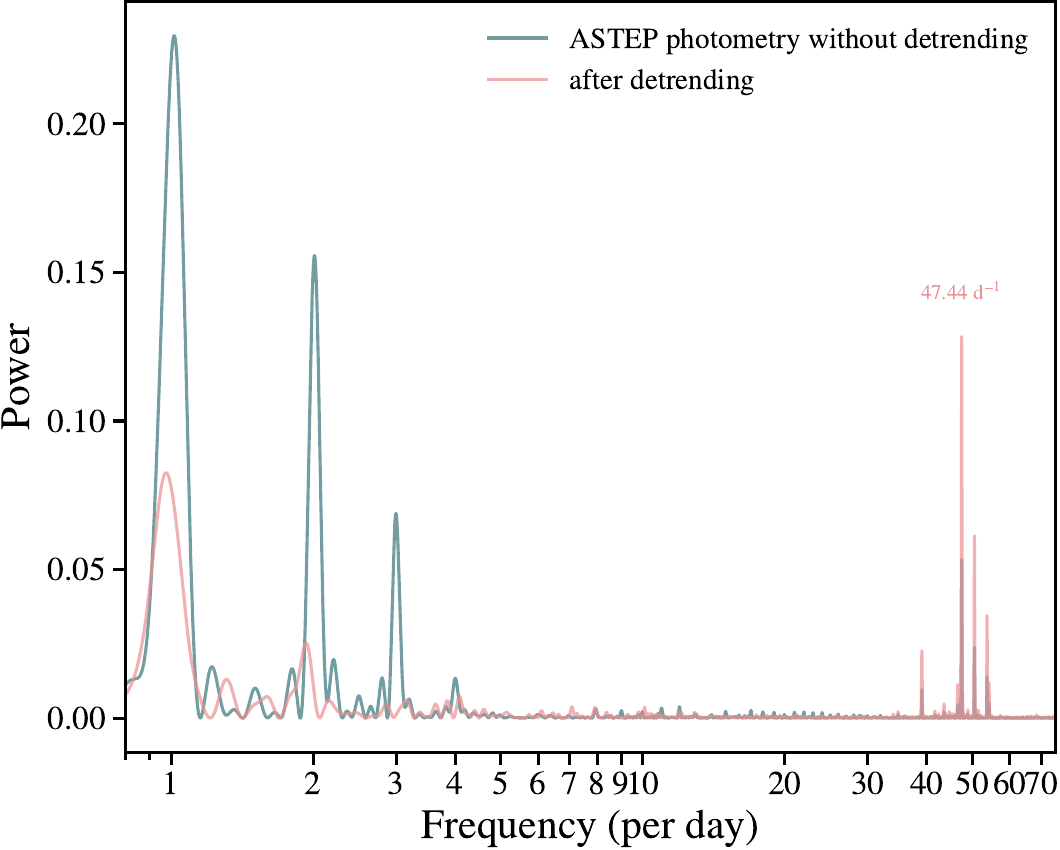}
    \caption{Lomb-Scargle periodogram of the ASTEP photometry before and after our detrending process. The strongest p-mode at $47.44\ \rm{d}^{-1}$ is indicated. The detrending steps have strongly reduced the diurnal variability.}
    \label{fig:ASTEP_powerspectrum}
\end{figure}

A Lomb-Scargle periodogram of the lightcurve before and after our detrending steps is shown in Fig. \ref{fig:ASTEP_powerspectrum}. The strongest p-mode has a frequency of $47.44\ \rm{d}^{-1}$, practically identical to the frequency of $47.43\ \rm{d}^{-1}$ reported by \citet{Mekarnia2017}. Several lower-frequency modes are clearly detected near $7\ \rm{d}^{-1}$, $8\ \rm{d}^{-1}$ and $10\ \rm{d}^{-1}$, and possibly $3 $ to $ 4\ \rm{d}^{-1}$, consistent with similar frequencies observed in the radial velocity data that \citet{Lagrange2019} proposed could be interpreted as $\gamma$ Dor g-modes. It is important however to note that this time-series, as well as the individual RV time-series are relatively short, while much longer photometric time-series analyzed by \citet{Zwintz2019} revealed no conclusive evidence for g-modes down to a photometric limit of 36 ppm. We therefore conclude that these signals are unlikely to be related to the star.\\

We proceeded to model the detrended photometry using a GP with a stochastically driven, damped simple harmonic oscillator (SHO) covariance kernel following \citep{Vandal2020}, with the aim to reproduce their hyperparameter posterior distributions. We implemented the model using the \verb|celerite2| package \citep{FM2017,FM2018}. As in \citet{Vandal2020}, the oscillatory SHO kernel has three free hyperparameters: the characteristic frequency $\omega_0$, the dimensionless quality factor $Q$ and the power spectrum density normalization $S_0$, and we refer to their work for further details. However, we found that despite our polynomial detrending, a single-component GP remained sensitive to long-period residual variations that were not detrended. Lacking information regarding the detrending process followed by \citet{Vandal2020}, we introduced a second SHO component with a fixed quality factor of $Q=0.25$,  representing an overdamped, non-oscillatory process to account for the residual low-frequency. This kernel adds two more free parameters: the standard deviation $\sigma_{\mathrm{slow}}$, which controls the amplitude of the residual low-frequency variations, and its characteristic frequency $\omega_{0,\mathrm{slow}}$. Finally, we include a free white-noise parameter \(\sigma_{\mathrm{jitter}}\) to account for uncorrelated photometric scatter not captured by the two GP components. All free parameters were sampled in logarithmic space, with posterior distributions inferred using the No-U-Turn Sampler (NUTS) \citep{Hoffman2014}, implemented in `Numpyro` \citep{Phan2019,Bingham2019}. The posterior distributions are shown in Fig. \ref{fig:ASTEP_GP_posterior}\\

\begin{figure}
	\includegraphics[width=\columnwidth]{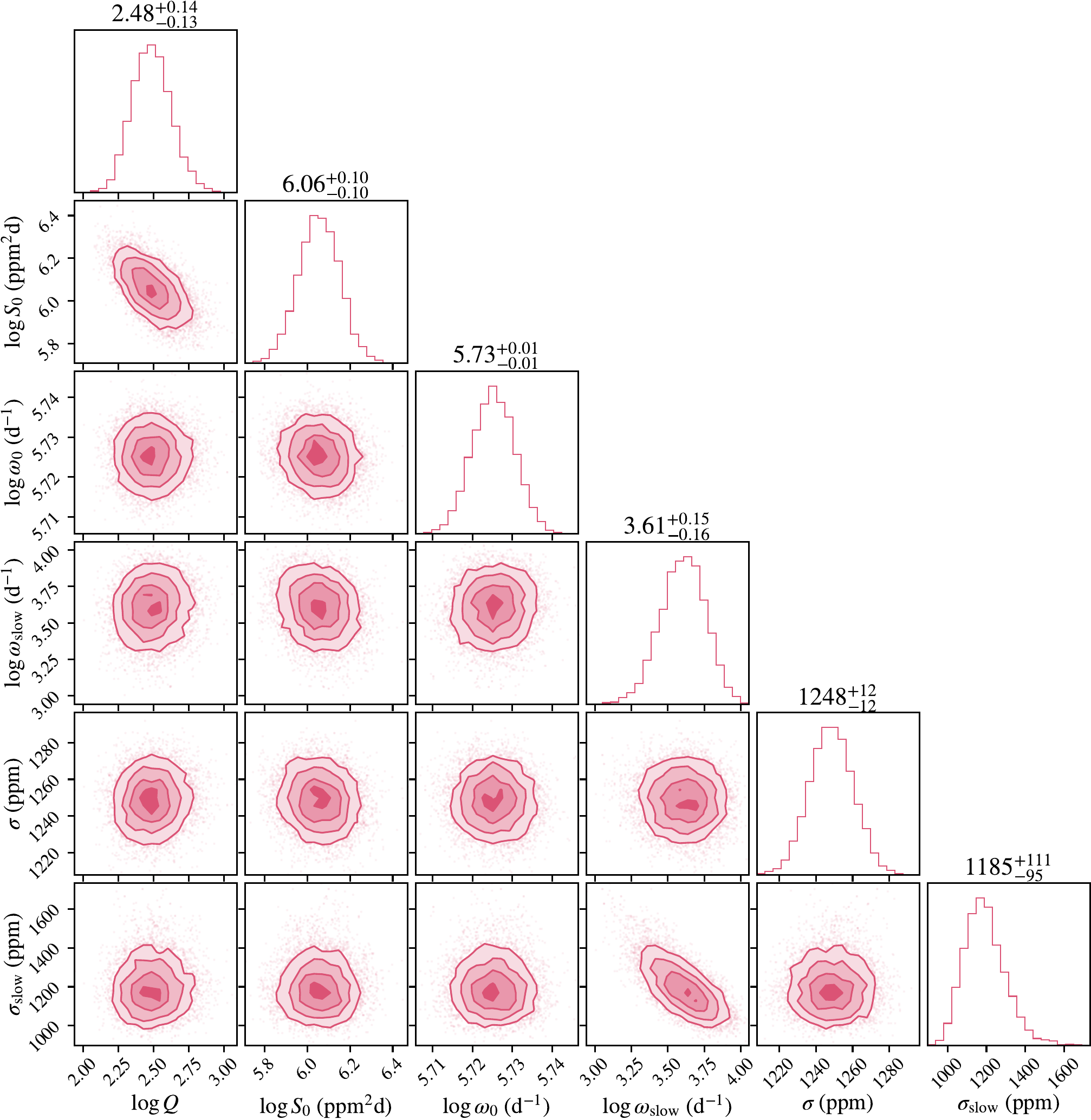}
    \caption{Posterior distributions of the GP hyperparameters and noise terms as fit to the ASTEP photometry. To be compared with Fig. 3 of \citet{Vandal2020}.}
    \label{fig:ASTEP_GP_posterior}
\end{figure}

To transfer the GP hyperparameters from the photometric constraints to the RV analysis, we approximated the joint posterior distribution of $\ln Q$ and $\ln\omega_0)$ using a two-dimensional Gaussian kernel density estimate (KDE). The pulsation amplitude $S_0$ remained independently fitted to the RV data, because the photometric and RV pulsation amplitudes are not interchangeable.\\

As in \citet{Lagrange2019,Vandal2020,Lagrange2020}, the pulsation correction algorithm is applied to groupings of spectra, combining several nights of observations where possible, or spectra taken in individual nights if those were taken in isolation. Our groups are shown in Tables \ref{tab:groups} and \ref{tab:groups2}.

\begin{table}
\caption[]{Groups used to fit the GP, defined equivalently to those used by \citet{Vandal2020}.}
\label{tab:groups}
\centering
 \begin{tabular}{llllll}
\hline
\hline
\noalign{\smallskip}
\# & From (MJD) & To (MJD) & Timespan (d) & Year & $N_{\rm{spectra}}$ \\
\noalign{\smallskip}
\hline
\noalign{\smallskip}
0 & 52940.38 & 52948.37 & 8.0 & 2003 & 46 \\
1 & 52984.01 & 53002.36 & 18.35 & 2003 & 91 \\
2 & 53031.03 & 53066.17 & 35.14 & 2004 & 116 \\
3 & 53774.14 & 53777.14 & 3.0 & 2006 & 8 \\
4 & 54056.32 & 54056.32 & 0.0 & 2006 & 2 \\
5 & 54112.07 & 54113.09 & 1.02 & 2007 & 4 \\
6 & 54439.28 & 54444.21 & 4.94 & 2007 & 22 \\
7 & 54479.11 & 54487.11 & 7.99 & 2008 & 6 \\
8 & 54542.02 & 54546.07 & 4.06 & 2008 & 172 \\
9 & 54780.19 & 54780.24 & 0.05 & 2008 & 35 \\
10 & 54799.17 & 54799.25 & 0.08 & 2008 & 65 \\
11 & 54829.12 & 54829.21 & 0.09 & 2008 & 73 \\
12 & 54847.11 & 54853.17 & 6.06 & 2009 & 130 \\
13 & 54913.0 & 54913.09 & 0.09 & 2009 & 61 \\
14 & 55131.22 & 55131.38 & 0.16 & 2009 & 54 \\
15 & 55170.17 & 55170.23 & 0.06 & 2009 & 55 \\
16 & 55519.25 & 55519.34 & 0.08 & 2010 & 60 \\
17 & 55565.13 & 55567.25 & 2.12 & 2011 & 131 \\
18 & 55597.08 & 55597.17 & 0.08 & 2011 & 66 \\
19 & 56564.21 & 56569.34 & 5.13 & 2013 & 80 \\
20 & 56580.27 & 56583.39 & 3.12 & 2013 & 91 \\
21 & 56685.17 & 56685.23 & 0.06 & 2014 & 43 \\
22 & 56694.04 & 56694.09 & 0.05 & 2014 & 40 \\
23 & 56706.03 & 56707.14 & 1.11 & 2014 & 100 \\
24 & 56980.32 & 56988.24 & 7.92 & 2014 & 165 \\
25 & 57344.23 & 57344.26 & 0.03 & 2015 & 50 \\
26 & 57666.3 & 57668.3 & 2.0 & 2016 & 140 \\
27 & 57711.2 & 57713.39 & 2.19 & 2016 & 190 \\
28 & 57768.02 & 57774.34 & 6.32 & 2017 & 820 \\
29 & 57848.97 & 57849.06 & 0.09 & 2017 & 55 \\
30 & 58007.24 & 58007.41 & 0.18 & 2017 & 203 \\
31 & 58035.16 & 58039.41 & 4.24 & 2017 & 779 \\
32 & 58064.21 & 58064.31 & 0.1 & 2017 & 147 \\
33 & 58093.01 & 58095.39 & 2.38 & 2017 & 850 \\
34 & 58205.98 & 58208.15 & 2.17 & 2018 & 436 \\
35 & 58225.97 & 58244.04 & 18.07 & 2018 & 909 \\
\end{tabular}
\end{table}

\begin{table}
\caption[]{Same as Table \ref{tab:groups} for groups added in this study, including many from prior to 2019 that did not appear in \citet{Vandal2020}.}
\label{tab:groups2}
\centering
 \begin{tabular}{llllll}
\hline
\hline
\noalign{\smallskip}
\# & From (MJD) & To (MJD) & Timespan (d) & Year & $N_{\rm{spectra}}$ \\
\noalign{\smallskip}
\hline
\noalign{\smallskip}
36 & 53581.37 & 53583.43 & 2.06 & 2005 & 12 \\
37 & 53712.18 & 53715.1 & 2.91 & 2005 & 8 \\
38 & 54222.97 & 54222.98 & 0.0 & 2007 & 4 \\
39 & 54717.38 & 54717.39 & 0.0 & 2008 & 4 \\
40 & 54865.18 & 54868.23 & 3.05 & 2009 & 16 \\
41 & 54878.08 & 54878.15 & 0.07 & 2009 & 33 \\
42 & 55722.94 & 55722.95 & 0.01 & 2011 & 10 \\
43 & 56524.31 & 56543.36 & 19.05 & 2013 & 183 \\
44 & 56772.97 & 56773.03 & 0.06 & 2014 & 56 \\
45 & 57040.09 & 57043.27 & 3.18 & 2015 & 60 \\
46 & 57333.36 & 57333.38 & 0.03 & 2015 & 50 \\
47 & 57492.0 & 57494.0 & 2.01 & 2016 & 90 \\
48 & 57904.94 & 57906.97 & 2.03 & 2017 & 37 \\
49 & 58440.18 & 58440.19 & 0.01 & 2018 & 8 \\
50 & 58467.23 & 58469.23 & 2.0 & 2018 & 23 \\
51 & 58525.02 & 58525.17 & 0.14 & 2019 & 200 \\
52 & 58689.44 & 58689.45 & 0.01 & 2019 & 6 \\
53 & 58786.11 & 58789.13 & 3.02 & 2019 & 208 \\
54 & 58826.3 & 58829.34 & 3.04 & 2019 & 761 \\
55 & 58904.02 & 58909.07 & 5.05 & 2020 & 398 \\
56 & 58921.0 & 58923.17 & 2.17 & 2020 & 597 \\
57 & 60322.07 & 60322.14 & 0.07 & 2024 & 75 \\
58 & 60416.97 & 60417.1 & 0.13 & 2024 & 36 \\
59 & 60530.41 & 60530.44 & 0.03 & 2024 & 8 \\
60 & 60794.95 & 60795.05 & 0.1 & 2025 & 27 \\
61 & 60921.3 & 60928.41 & 7.11 & 2025 & 44 \\
62 & 60961.3 & 60961.37 & 0.07 & 2025 & 35 \\
\end{tabular}
\end{table}

\begin{table}
\caption[]{Radial velocity measurements for each group listed in Table \ref{tab:groups}, and plotted in Fig. \ref{fig:res_RV_median}. The Fourier interspectrum parameters used are \kmin = 200 km/s, \kmax = 750 km/s and \alfa = 0.5.}
\label{tab:RVs_1}
\centering
 \begin{tabular}{lllll}
\hline
\hline
\noalign{\smallskip}
\# & MJD & RV (m/s) & $\sigma+$ & $\sigma-$ \\
\noalign{\smallskip}
\hline
\noalign{\smallskip}
0 & 52944.35 & -37.7 & 52.32 & 51.48 \\
1 & 52993.88 & 42.06 & 24.26 & 23.63 \\
2 & 53048.06 & -3.89 & 31.23 & 32.02 \\
3 & 53775.63 & 10.33 & 134.01 & 141.94 \\
4 & 54056.32 & -0.32 & 215.96 & 190.56 \\
5 & 54112.58 & -84.91 & 213.88 & 210.21 \\
6 & 54441.6 & 0.97 & 98.17 & 100.05 \\
7 & 54483.1 & -142.26 & 179.0 & 178.41 \\
8 & 54544.0 & 46.24 & 14.93 & 14.45 \\
9 & 54780.21 & -116.27 & 19.86 & 20.04 \\
10 & 54799.21 & -74.79 & 22.98 & 23.41 \\
11 & 54829.16 & -181.48 & 25.21 & 24.54 \\
12 & 54850.83 & -130.63 & 16.74 & 16.63 \\
13 & 54913.04 & -158.43 & 15.67 & 15.31 \\
14 & 55131.3 & 101.61 & 21.67 & 22.51 \\
15 & 55170.2 & 41.45 & 19.96 & 20.65 \\
16 & 55519.29 & 76.43 & 24.02 & 23.6 \\
17 & 55566.2 & 103.79 & 12.19 & 12.36 \\
18 & 55597.13 & 80.92 & 18.45 & 17.66 \\
19 & 56567.61 & 114.4 & 27.32 & 28.54 \\
20 & 56581.68 & 139.88 & 22.19 & 21.48 \\
21 & 56685.2 & 107.16 & 28.01 & 28.3 \\
22 & 56694.07 & 81.56 & 24.69 & 25.11 \\
23 & 56706.58 & 116.29 & 22.15 & 22.11 \\
24 & 56983.69 & -60.53 & 18.0 & 18.59 \\
25 & 57344.25 & -143.89 & 51.0 & 51.56 \\
26 & 57667.44 & 49.53 & 19.37 & 19.21 \\
27 & 57712.26 & 54.36 & 28.41 & 27.98 \\
28 & 57770.21 & 34.09 & 7.16 & 6.97 \\
29 & 57849.02 & 87.87 & 20.42 & 19.87 \\
30 & 58007.33 & -75.31 & 19.54 & 19.39 \\
31 & 58036.99 & -20.15 & 6.55 & 6.67 \\
32 & 58064.27 & -84.7 & 20.65 & 20.1 \\
33 & 58094.19 & -88.26 & 9.27 & 9.63 \\
34 & 58207.18 & -82.03 & 8.82 & 8.68 \\
35 & 58233.32 & -119.65 & 6.24 & 6.04 \\
\end{tabular}
\end{table}

\begin{table}
\caption[]{Same as Table \ref{tab:RVs_1} for the groups shown in Table \ref{tab:groups2}.}
\label{tab:RVs_2}
\centering
 \begin{tabular}{lllll}
\hline
\hline
\noalign{\smallskip}
\# & MJD & RV (m/s) & $\sigma+$ & $\sigma-$ \\
\noalign{\smallskip}
\hline
\noalign{\smallskip}
36 & 53582.39 & -433.63 & 48.17 & 66.28 \\
37 & 53713.64 & 231.31 & 149.35 & 164.61 \\
38 & 54222.97 & -40.9 & 80.56 & 76.28 \\
39 & 54717.39 & 354.46 & 49.88 & 53.84 \\
40 & 54866.68 & -170.06 & 144.35 & 163.47 \\
41 & 54878.11 & -62.33 & 32.31 & 31.63 \\
42 & 55722.95 & -139.55 & 24.77 & 21.63 \\
43 & 56533.52 & 199.12 & 17.22 & 16.41 \\
44 & 56773.0 & -88.34 & 43.13 & 42.05 \\
45 & 57041.32 & -49.53 & 47.11 & 45.81 \\
46 & 57333.37 & -165.31 & 52.35 & 62.33 \\
47 & 57492.89 & -90.52 & 33.79 & 33.35 \\
48 & 57906.14 & 44.9 & 39.87 & 39.52 \\
49 & 58440.19 & -340.61 & 64.98 & 61.49 \\
50 & 58468.26 & -202.0 & 24.63 & 23.39 \\
51 & 58525.1 & -196.43 & 18.59 & 19.23 \\
52 & 58689.44 & -212.72 & 16.2 & 14.7 \\
53 & 58786.84 & -56.51 & 11.31 & 11.2 \\
54 & 58828.13 & -11.81 & 7.44 & 7.19 \\
55 & 58906.25 & -15.63 & 10.81 & 11.04 \\
56 & 58922.08 & 12.05 & 9.19 & 8.73 \\
57 & 60322.1 & 61.78 & 28.47 & 29.28 \\
58 & 60417.03 & -55.6 & 16.9 & 17.14 \\
59 & 60530.42 & -66.48 & 21.73 & 20.5 \\
60 & 60795.0 & -97.9 & 16.17 & 16.11 \\
61 & 60922.96 & -247.18 & 23.53 & 23.23 \\
62 & 60961.34 & -246.58 & 14.73 & 14.17 \\
\end{tabular}
\end{table}

\section{Comparison of astrometric posteriors of Beta Pictoris c}\label{app:Hipparcos_planetc}
Figure \ref{fig:res_Corner_c_hip} shows the posterior distributions of the orbital parameters and mass of \bpic c. The results from a fit which included Gaia DR4 time-series astrometry and HCI relative astrometry from \cite{Nielsen2020} and \cite{Lacour2021} are shown in green. The results from a second fit which additionally included Hipparcos IAD are shown in purple. We also performed joint fits which included stellar RV's, these results are described in Section \ref{sec:res_RV}.  \\ 

We find that the inclusion of the Hipaprcos IAD places a better constraint on the period of \bpic c. Other parameters are not strongly affected by the addition of Hipparcos data. We note that it was possible to reliably measure the mass of \bpic c from just the Gaia DR4 and HCI data due to the period of this planet being shorter than the DR4 baseline. This is in contrast to \bpic b, where we found its mass measurement to benefit significantly from the added Hipparcos temporal baseline. \\

The posteriors of the stellar mass as calculated from the HCI measurements of \bpic c are shown in Figure \ref{fig:res_Corner_c_hip}. As discussed in Section \ref{sec:res_hipparcos} this measurement is less reliable and provides a significantly higher uncertainty on the stellar mass as can be seen comparing Figures \ref{fig:res_Corner_b_hip} and \ref{fig:res_Corner_c_hip}. We therefore opted to adopt the stellar mass derived from the HCI measurements of \bpic b to derive the mass of \bpic via the astrometric reflex. These values are presented as marginalized posteriors in Table \ref{tab:res_posteriors} and in Figure \ref{fig:res_mass_hist}.\\

We conclude that most orbital parameters of planet c are in line with previously measured values \citep{Lagrange2019,Lagrange2020, Brandt2021, Lacour2021}, with the eccentricity being a marginal exception at the 1.5 to $2\sigma$ level. We discuss this in Section \ref{sec:res_RV}. \\ 

\begin{figure*}
	\includegraphics[width=0.8
    \paperwidth]{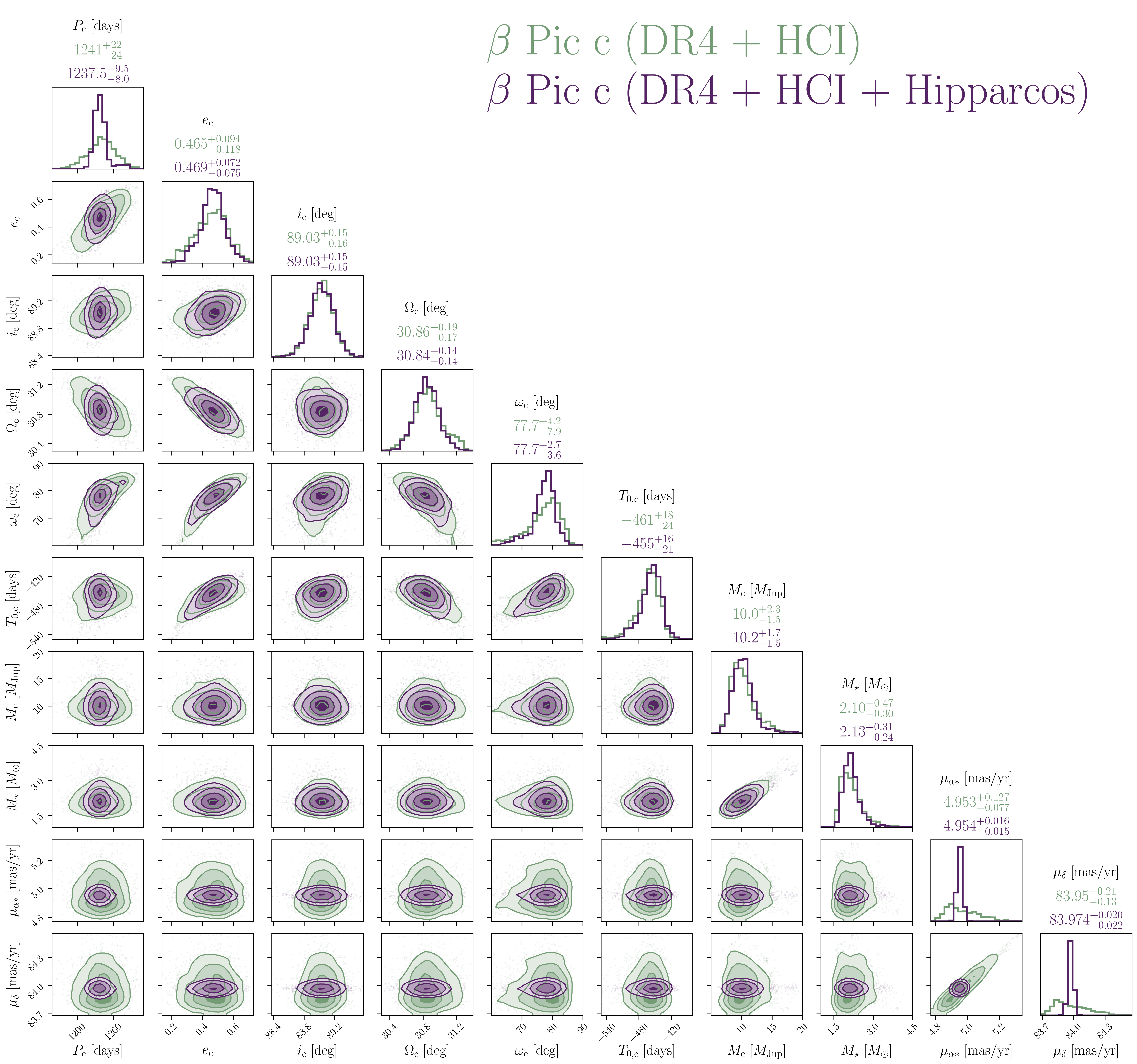}
    \caption{Posteriors constraining the orbit and mass estimations of \bpic c through fitting of the Gaia DR4 astrometric time-series and HCI relative astrometry, shown in green. In purple shown are the posteriors obtained from a second fit which combined Gaia DR4, HCI and additionally also Hipparcos IAD. Note that the masses of the planet and the star are astrometric masses, estimated from the astrometry alone, not including any RVs. }
    \label{fig:res_Corner_c_hip}
\end{figure*}

\section{Evaluating Fourier interspectrum parameter choices}\label{app:fourierparametersweeps}
To arrive at a choice for setting \kmin, \kmax and \alfa, we compare the recovered pulsation patterns in a number of groups. From the injection-recovery tests, we already know that low values of \alfa may bias the result, and we expect that significant apodization is indeed beneficial from a theoretical point of view (see Appendix \ref{app:interspectrum}). Because \kmin and \kmax are frequency cutoff parameters, we expect that there should exist a choice of \kmin and \kmax that is high respectively low enough to reject Fourier modes that carry systematic noise; meaning that there should be convergence beyond respectively up to a certain value. A priori, we expected that values of \kmin of 10 to 100 might be appropriate, given that the stellar equatorial rotation velocity is 124 km/s \citep{Koen2003}. However, our SNR calibration tests indicated that a value of \kmax down to 250 km/s significantly suppressed the available sensitivity to RV shifts (see Fig. \ref{fig:snr_calib_kmax}). We further required smoothness of the RV variation in densely sampled groups, as well as a qualitative reproduction\footnote{we did not have access to the numerical values of these measurements and had to estimate correspondence by visual comparison} of the pulsations shown in previous work by \citet{Vandal2020}. Figures \ref{fig:sweep_kmax}, \ref{fig:sweep_kmin} and \ref{fig:sweep_alpha} show how the recovered pulsation signals are affected by variations in choices of these parameters. From this we conclude that there is convergence for \kmin $\gtrsim 150$ km/s, \kmax $\lesssim$ 750 km/s (with \kmax $> 1000$ km/s causing bias in some groups, e.g. \#31). The pulsation signals are not strongly sensitive to \alfa, but we established earlier that \alfa $\lesssim 0.2$ causes bias in injection-recovery tests, and indeed, in some groups (e.g. \#27 in Fig. \ref{fig:sweep_alpha}) some bias is observed. We adopt the parameter combination \kmin = 200 km/s, \kmax = 750 km/s and \alfa = 0.5 as our preferred combination, as these satisfy the above limits while also producing excellent agreement when comparing group \%15 to that of \citet{Vandal2020} (see our Fig. \ref{fig:Pulsation} and their Fig. 5). However we note that when fitting the RV time-series (see Table \ref{tab:res_posteriors_RV}, a value of \kmin = 100 km/s produces a substantially lower value for the jitter term $\sigma_{\rm{jitter}}$, and this may indicate that \kmin = 100 could be a more reliable choice, although we do not adopt it here.\\

We have tested how the choice of Fourier interspectrum parameters influence the inferred best-fit parameters when fitting jointly with the RV data. In particular, we have focused on the effect on the stellar and planetary masses as well as the periods and eccentricities of planets b and c, as these strongly affect the shape of the RV time-series. We performed a suite of joint fits using a variation of Fourier interspectrum parameters, leading to the results shown in Table \ref{tab:res_posteriors_RV} in the main text. We show an example difference between two sets of RV's in Figure \ref{fig:app_RV_two}. \\ 

The marginalized posteriors of the stellar and planetary masses are shown in Figure \ref{fig:app_mass_hist_allRV}. These results show that the choice of Fourier interspectrum parameters does not affect the derived masses significantly, however there are differences. The mass of \bpic b is measured to be higher than $13$~M$_\text{Jup}$ when using \kmin=100, \kmax=750 and \alfa=1, as shown in the right-most panel of Figure \ref{fig:app_mass_hist_allRV}, pushing the planet further towards the brown dwarf regime. We show the marginalized posteriors of the periods and eccentricities of \bpic c and b in Figure \ref{fig:app_period_hist_allRV} and conclude that the choice of Fourier interspectrum parameters does not have a significant effect on their measured values. 

\begin{figure*}
	\includegraphics[width=0.85\textwidth]{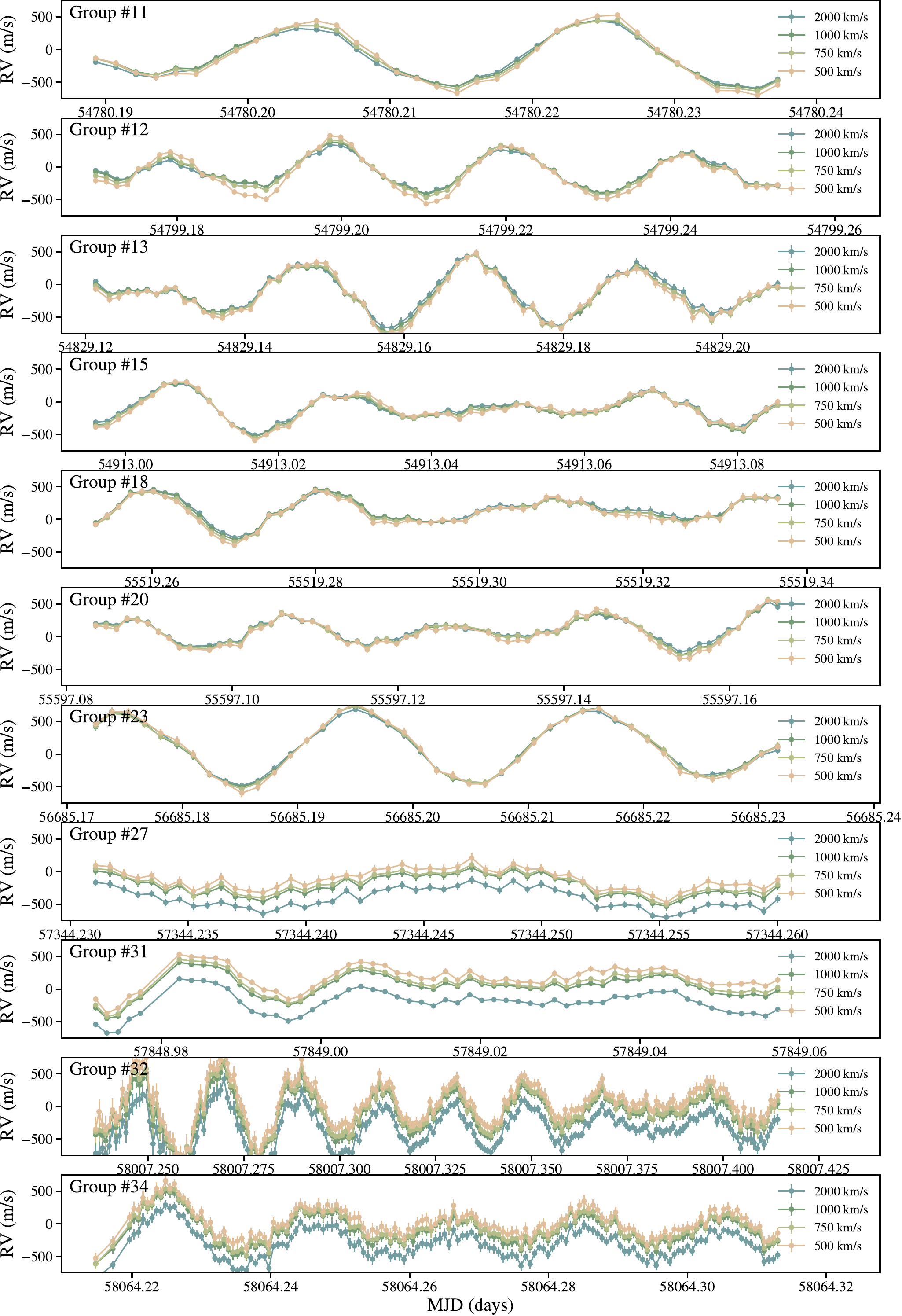}
    \caption{RV measurements in a set of example groups, varying the value of \kmax, with \kmin fixed to 100 km/s and \alfa to 0.5. The RV measurements converge for a value of 1000 km/s or smaller. Larger values lead to biases on the order of 100 m/s in some groups (e.g. $\#27$, $\#31$ and $\#34$).}
    \label{fig:sweep_kmax}
\end{figure*}

\begin{figure*}
	\includegraphics[width=0.85\textwidth]{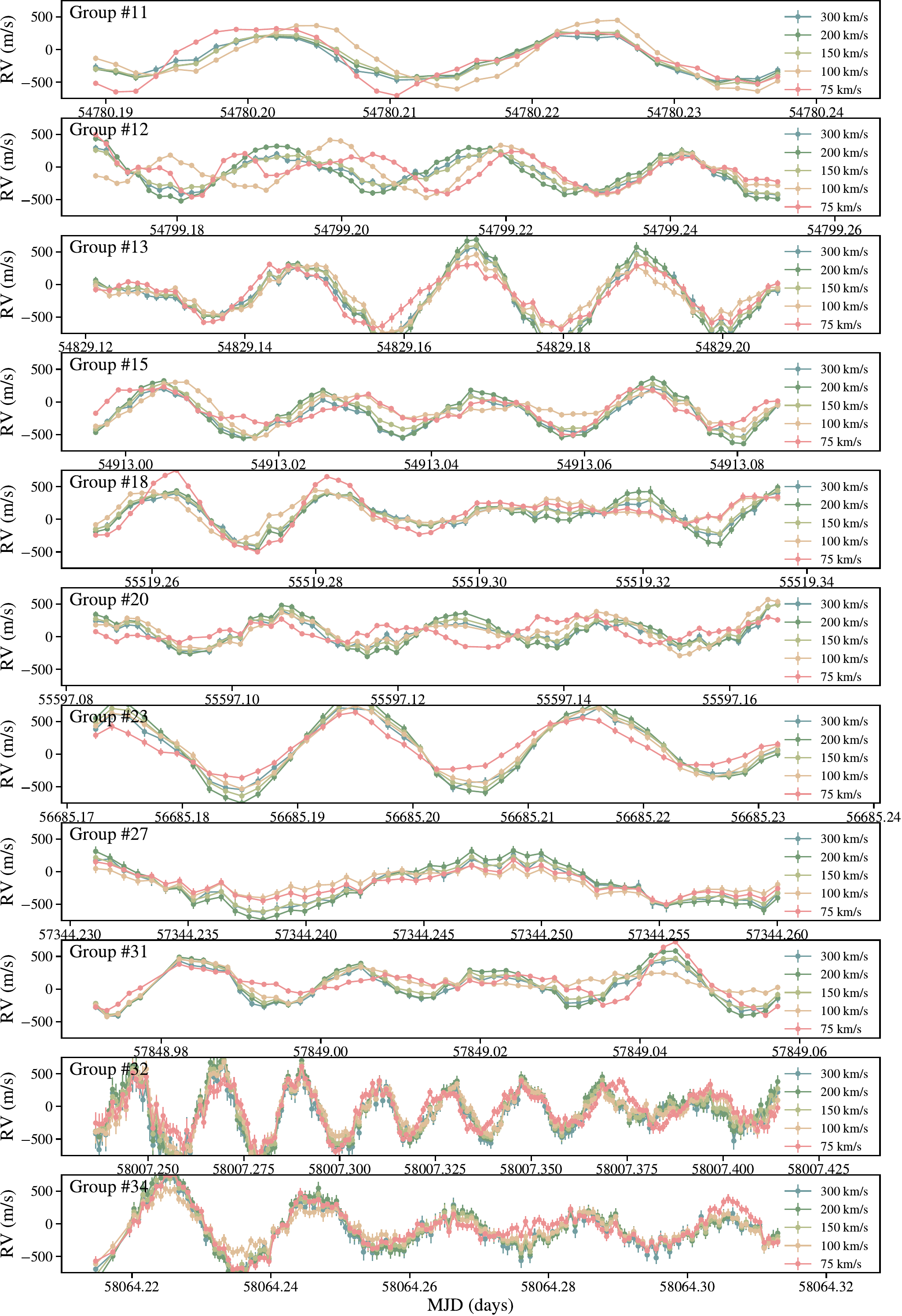}
    \caption{RV measurements in a set of example groups, varying the value of \kmin, with \kmax fixed to 750 km/s and \alfa to 0.5. The RV measurements converge for a value of 150 km/s or higher. Smaller values can lead to qualitative changes in how the estimator senses the pulsation signal (e.g. groups $\#11$ \& $\#12$).}
    \label{fig:sweep_kmin}
\end{figure*}

\begin{figure*}
	\includegraphics[width=0.85\textwidth]{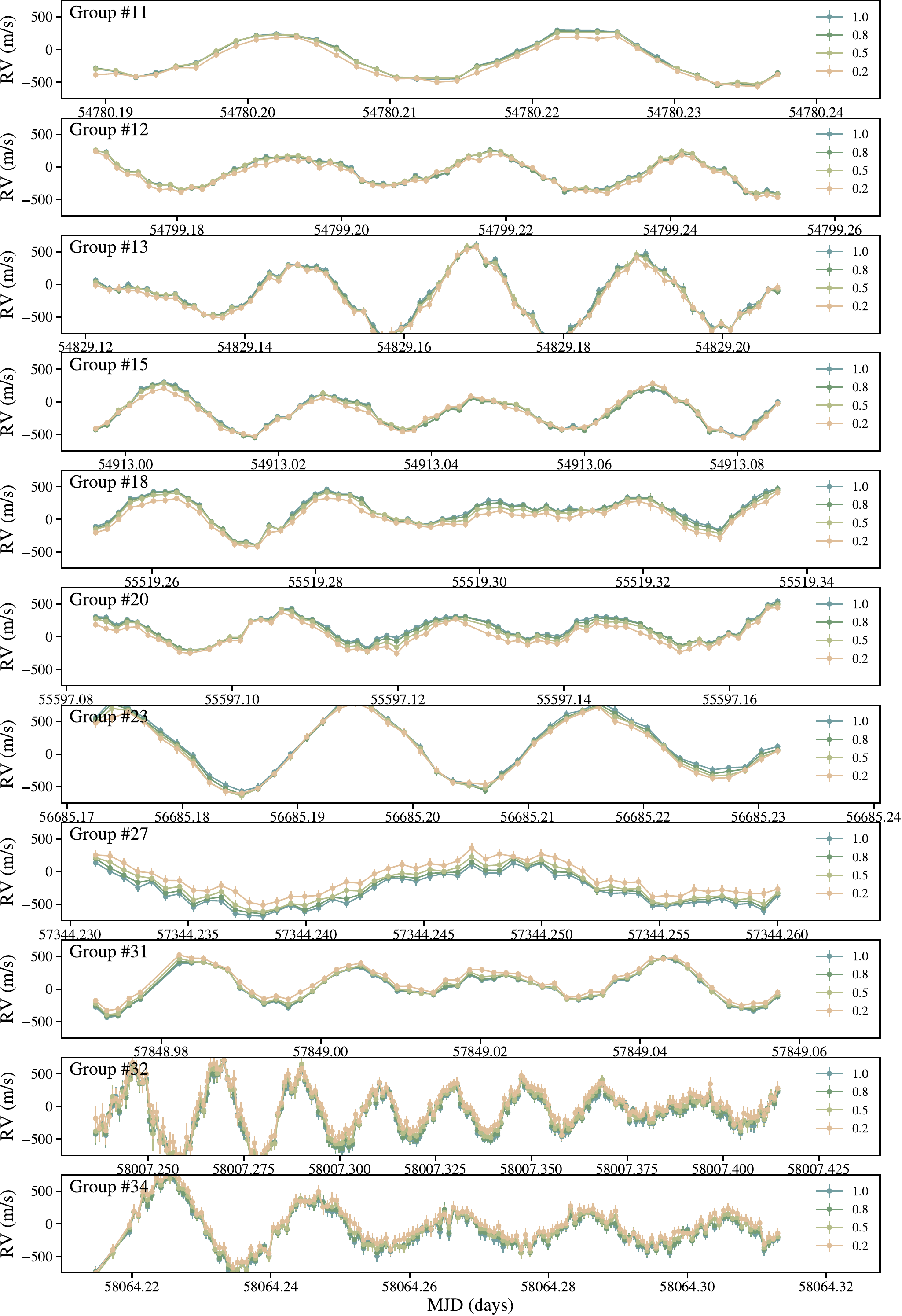}
    \caption{RV measurements in a set of example groups, varying the value of \alfa, with \kmin fixed to 100 km/s and \kmax to 750 km/s. The RV estimator is general insensitive for \alfa equal to 0.5 or greater, while a value of 0.2 leads to biases of a few tens of m/s in some cases (e.g. group $\#27$).}
    \label{fig:sweep_alpha}
\end{figure*}

\begin{figure*}
	\includegraphics[width=0.85\paperwidth]{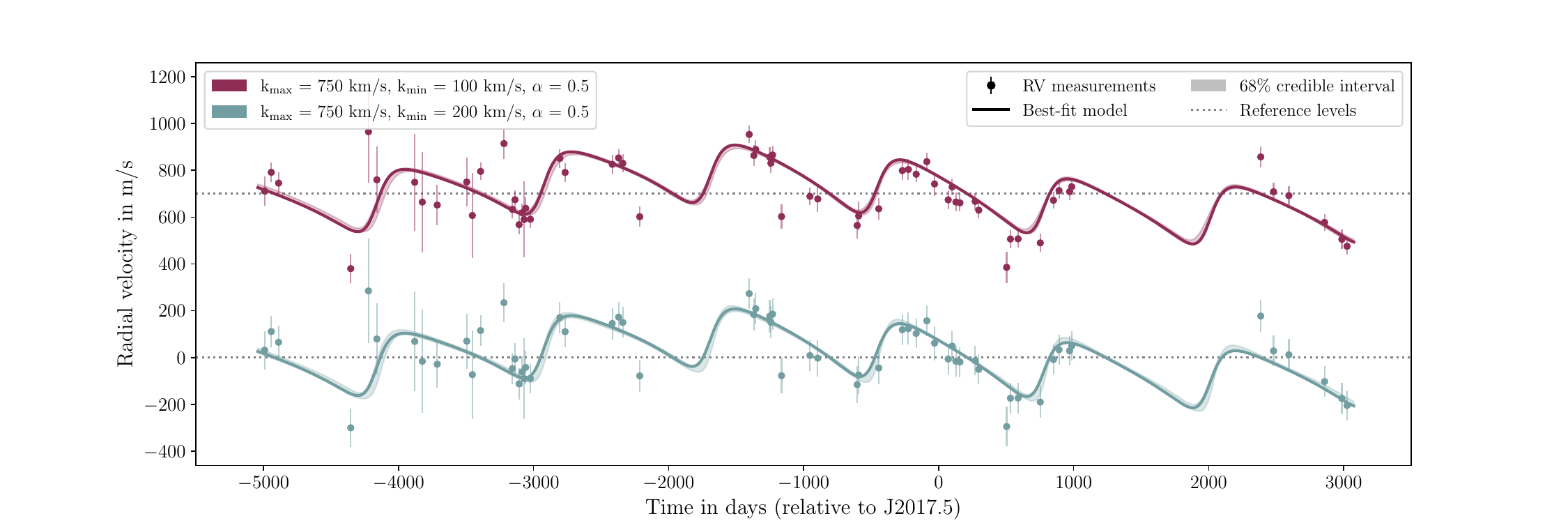}
    \caption{Similar to Fig. \ref{fig:res_RV_median}. These fits compare the results obtained with Fourier interspectrum parameters: k$_{\rm{min}}$ = 100 km/s , k$_{\rm{max}}$ = 750 km/s , $\alpha$ = 0.5 (red) and k$_{\rm{min}}$ = 200 km/s , k$_{\rm{max}}$ = 750 km/s , $\alpha$ = 0.5 (green). Note that for the purpose of visualization, an artificial offset was added to the k$_{\rm{min}}$ = 100 km/s (red) RV set, the zero-reference level is indicated with a dotted line. }
    \label{fig:app_RV_two}
\end{figure*}

\begin{figure*}
	\includegraphics[width=0.95\textwidth]{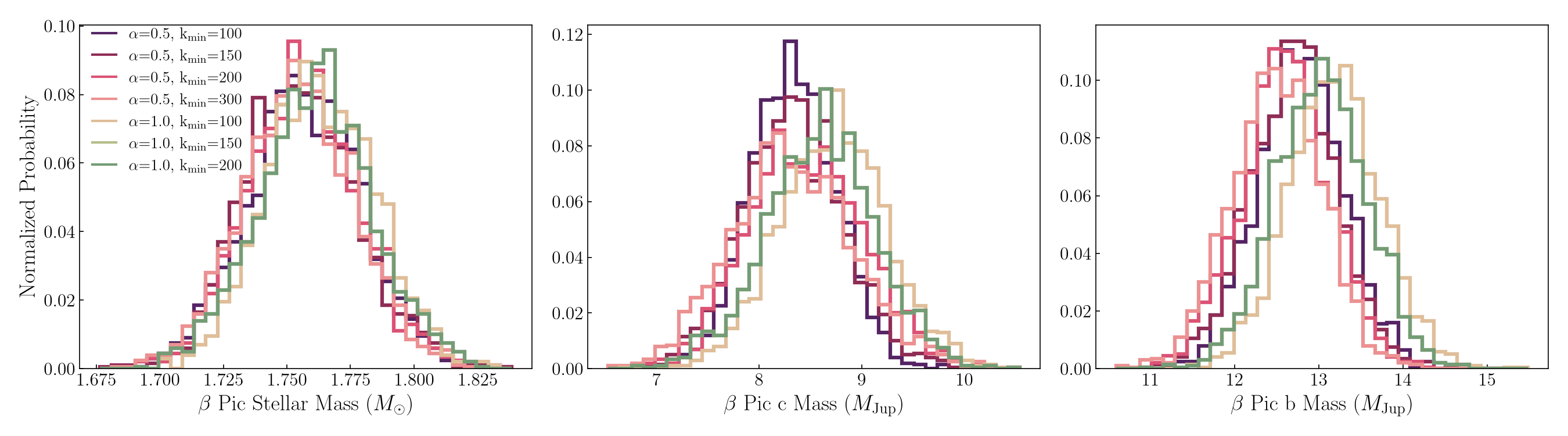}
    \caption{Marginalized posterior distributions of the stellar mass of \bpic and the planetary masses of \bpic c and \bpic b, shown for different set of RV measurements included in the fitting procedure. The different RV sets were produced using different sets of Fourier interspectrum parameters. All results shown here used k$_\text{max}$ = 750 km/s. Note that the unit is km/s for values presented for \kmin in the figure legend. }
    \label{fig:app_mass_hist_allRV}
\end{figure*}

\begin{figure}
	\includegraphics[width=0.95\columnwidth]{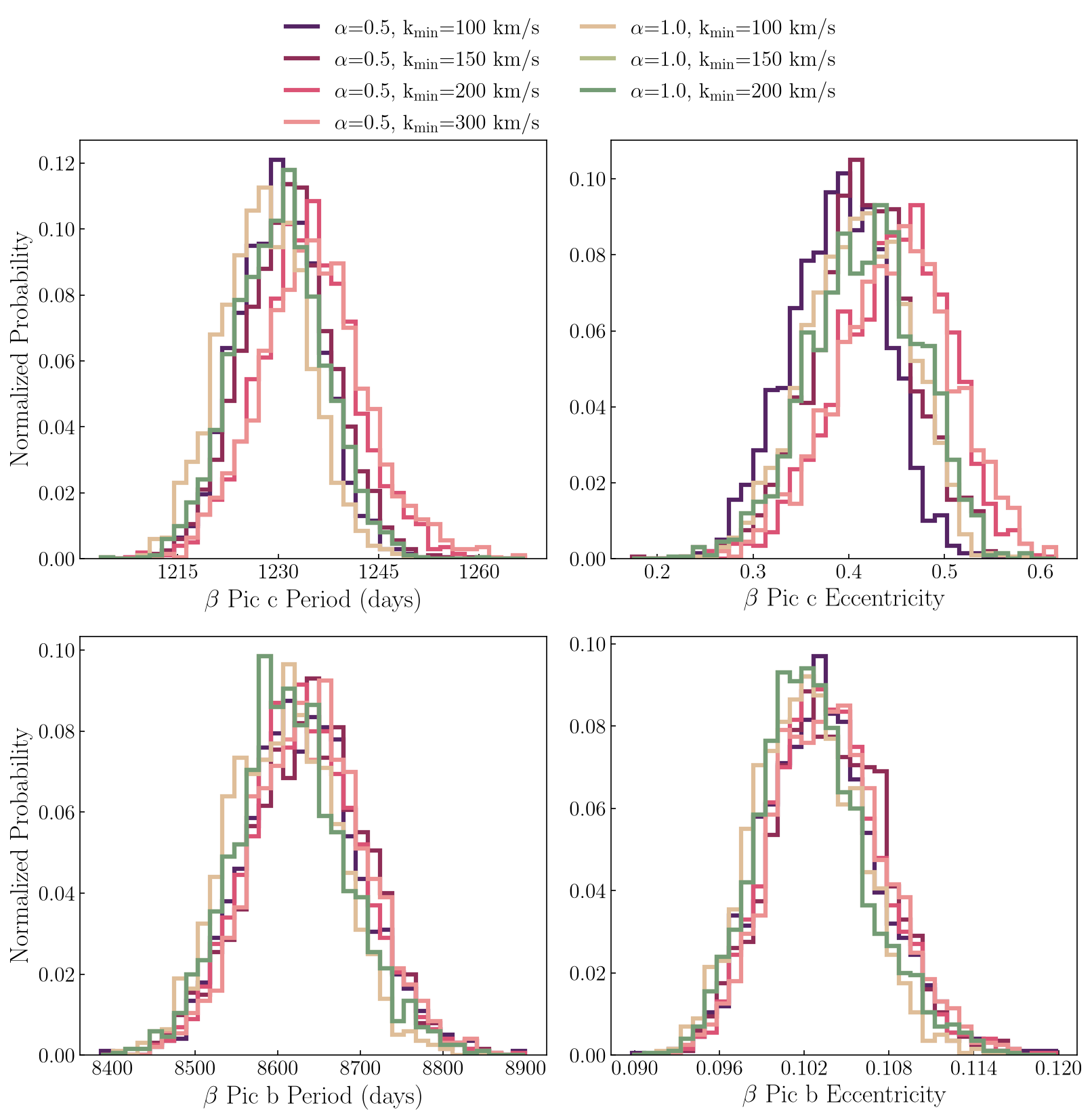}
    \caption{Marginalized posterior distributions of the planetary periods and eccentricities of \bpic c (top row) and \bpic b(bottom row), shown for different set of RV measurements included in the fitting procedure. The different RV sets were produced using different sets of Fourier interspectrum parameters. All results shown here used k$_\text{max}$ = 750 km/s.}
    \label{fig:app_period_hist_allRV}
\end{figure}

\section{Robustness tests}\label{app:robustness_tests}
\begin{table*}
\caption{Masses of $\beta$\,Pic b, c and d for different data and model choices. We report medians with 16 and 84 percent intervals. The calculation of $M_\text{c}$ uses the total mass derived from the orbit of planet b. $M_\text{d}$ is dynamical derived with a log-uniform prior. Below we report the posterior probability that $M_\text{b} > 13\,M_{\rm Jup}$ ( Prob.). $K_\text{b}$ is computed from the astrometric orbit, except in the row where it is fitted independently. Each indented row modifies the unindented fit above it as stated. We test the influence of the prior on spin, the residual rotation of the Hipparcos reference frame relative to Gaia, with a default prior of 0.25\,mas\,yr$^{-1}$ per axis \citep{Kovalevsky1997}.}
\label{tab:robustness}
\centering
\renewcommand{\arraystretch}{1.35}
\begin{tabular}{lccccc}
\hline\hline
Fit & $M_\text{b}$ ($M_{\rm Jup}$) & Prob. & $M_\text{c}$ ($M_{\rm Jup}$) & $K_\text{b}$ (m\,s$^{-1}$) & $M_\text{d}$ ($M_{\rm Jup}$) \\
\hline
DR4 + HCI + Hipparcos & $12.68^{+0.55}_{-0.60}$ & 0.28 & $8.33^{+0.72}_{-0.65}$ & -- & -- \\
\quad + planet d & $12.87^{+0.60}_{-0.59}$ & 0.42 & $8.28^{+0.71}_{-0.64}$ & -- & $2.35^{+1.09}_{-0.84}$ \\
\quad + planet d, spin prior 0.5\,mas\,yr$^{-1}$ & $12.85^{+0.61}_{-0.59}$ & 0.39 & $8.16^{+0.75}_{-0.66}$ & -- & $1.77^{+1.09}_{-0.65}$ \\
DR4 + HCI + Hipparcos + RV (reference) & $12.63^{+0.55}_{-0.53}$ & 0.25 & $8.45^{+0.58}_{-0.55}$ & $85.8^{+3.5}_{-3.5}$ & -- \\
\quad other random seed & $12.64^{+0.53}_{-0.54}$ & 0.25 & $8.44^{+0.59}_{-0.54}$ & $85.9^{+3.4}_{-3.6}$ & -- \\
\quad $K$ independent of astrometry & $12.75^{+0.54}_{-0.61}$ & 0.31 & $8.32^{+0.68}_{-0.66}$ & $78.6^{+14.9}_{-16.1}$ & -- \\
\quad Hipparcos spin fixed at 0 & $12.66^{+0.52}_{-0.53}$ & 0.26 & $8.31^{+0.55}_{-0.53}$ & $85.8^{+3.3}_{-3.4}$ & -- \\
\quad spin prior 0.125\,mas\,yr$^{-1}$ & $12.69^{+0.51}_{-0.54}$ & 0.27 & $8.39^{+0.53}_{-0.52}$ & $86.0^{+3.4}_{-3.4}$ & -- \\
\quad separate $\gamma$ before/after 2015 & $12.39^{+0.57}_{-0.55}$ & 0.15 & $8.54^{+0.55}_{-0.52}$ & $84.2^{+3.6}_{-3.6}$ & -- \\
\quad linear RV trend & $12.60^{+0.55}_{-0.54}$ & 0.23 & $8.45^{+0.55}_{-0.55}$ & $85.6^{+3.4}_{-3.6}$ & -- \\
\quad + planet d & $12.76^{+0.54}_{-0.58}$ & 0.33 & $8.40^{+0.57}_{-0.55}$ & $86.5^{+3.7}_{-3.7}$ & $1.72^{+0.91}_{-0.58}$ \\
\quad + planet d, spin prior 0.5\,mas\,yr$^{-1}$ & $12.71^{+0.55}_{-0.56}$ & 0.30 & $8.41^{+0.50}_{-0.50}$ & $86.3^{+3.6}_{-3.7}$ & $1.70^{+1.21}_{-0.65}$ \\
\quad + planet d, without its 2014 position & $12.71^{+0.57}_{-0.52}$ & 0.32 & $8.46^{+0.55}_{-0.63}$ & $86.3^{+3.7}_{-3.5}$ & $1.72^{+1.18}_{-0.72}$ \\
\quad + planet d, period limit 300\,yr & $12.81^{+0.60}_{-0.55}$ & 0.37 & $8.48^{+0.60}_{-0.62}$ & $86.9^{+3.9}_{-3.7}$ & $1.57^{+0.79}_{-0.55}$ \\
\hline
\end{tabular}
\end{table*}

Table~\ref{tab:robustness} lists the planetary masses of \bpic b, c and d for different data and model
choices. Two runs with different random seeds give the same posteriors to within 0.01 M$_\mathrm{Jup}$. Due to the Hipparcos reference frame being aligned with the ICRS only to 0.6\,mas in position and 0.25\,mas\,yr$^{-1}$ per axis in rotation \citep{Kovalevsky1997}, we fit a residual rotation (spin) of the Hipparcos frame relative to Gaia, with a prior of this width. Fixing the spin at zero, or halving its prior width, changes $M_\text{b}$ by at most 0.06\,$M_\mathrm{Jup}$. With the RV semi-amplitudes fitted independently instead of computed from the astrometric orbit, we find $K_\text{b} = 79 \pm 15$\,m\,s$^{-1}$, consistent with the $86 \pm 3.5$\,m\,s$^{-1}$ implied by the astrometry. Allowing a zero-point offset at the 2015 HARPS fibre upgrade gives an offset (the zero point after the upgrade minus that before it) of $-32^{+19}_{-18}$\,m\,s$^{-1}$, $1.7\sigma$ from zero, and lowers $M_\text{b}$ by 0.24\,$M_\mathrm{Jup}$. A linear RV trend, $-2.0^{+1.7}_{-1.8}$\,m\,s$^{-1}$\,yr$^{-1}$, leaves $M_\text{b}$ unchanged. Including planet d raises $M_\text{b}$ by 0.08--0.19 M$_\mathrm{Jup}$. Over all these choices, $M_\text{b}$ lies between 12.4 and 12.9~M$_\mathrm{Jup}$, and the probability that it exceeds 13~M$_\mathrm{Jup}$ lies between 0.15
and 0.42.

\bsp	
\label{lastpage}
\end{document}